\documentclass[11pt,a4paper]{article}

\usepackage[symbol]{footmisc}

\usepackage{jheppub}

\usepackage{slashed}
\usepackage{diagbox}
\usepackage{subfigure}
\usepackage{amsmath}
\usepackage{dutchcal}
\usepackage{mathrsfs}
\usepackage{amssymb}
\usepackage{bbm}

\usepackage{amsthm}
\usepackage{amsfonts}
\usepackage{dsfont}
\usepackage{amssymb, bm}
\usepackage{array}
\usepackage{booktabs}
\usepackage{overpic}

\def\II{\hbox{{1}\kern-.25em\hbox{l}}}

\newcommand{\beq}{\begin{equation}}
\newcommand{\eeq}{\end{equation}}
\newcommand{\bal}{\begin{align}}
\newcommand{\eal}{\end{align}}

\makeatletter
\newcommand{\newparallel}{\mathrel{\mathpalette\new@parallel\relax}}
\newcommand{\new@parallel}[2]{%
  \begingroup
  \sbox\z@{$#1T$}
  \resizebox{!}{\ht\z@}{\raisebox{\depth}{$\m@th#1/\mkern-5mu/$}}%
  \endgroup
}
\makeatother

\allowdisplaybreaks

\newcounter{MBQ}

\title{A Unified Operator Analysis for Gluon Distributions in LaMET with Renormalization-Group Improvement}

\author[a]{Zhi-Fu Deng,}

\author[b]{Zhuoyi Pang,}

\author[a]{Wen-Jie Song,}

\author[c]{Jia-Lu Zhang,}

\author[a,d]{and Jian-Hui Zhang}

\subheader{
\begin{flushright}
\end{flushright}
}

\affiliation[a]{School of Science and Engineering, The Chinese University of Hong Kong (Shenzhen), Longgang, Shenzhen, Guangdong, 518172, P.R. China}
\affiliation[b]{National Centre for Nuclear Research, NCBJ, 02-093 Warsaw, Poland}
\affiliation[c]{Tsung-Dao Lee Institute and School of Physics and Astronomy,
Shanghai Jiao Tong University, Shanghai 201210, China}
\affiliation[d]{South China Center for Particle and Nuclear Physics, Southern Center for Nuclear-Science Theory (SCNT), Institute of Modern Physics, Chinese Academy of Sciences, Huizhou 516000, China}

\emailAdd{dengzhifu@cuhk.edu.cn}

\emailAdd{pangzhuoyi@cuhk.edu.cn} 

\emailAdd{wenjiesong1@link.cuhk.edu.cn} 

\emailAdd{elpsycongr00@sjtu.edu.cn} 

\emailAdd{zhangjianhui@cuhk.edu.cn}

\abstract{
We perform a unified analysis of gluon distribution functions in the framework of large-momentum effective theory (LaMET), retaining the fully open Lorentz-index structure of the gluon operators. We present the next-to-leading order (NLO) matching kernels for all gluon operator combinations proposed in the literature for the unpolarized, helicity, and transversity distributions. Each channel is obtained through an appropriate tensor projection of the general open-index result. The calculations are carried out in both coordinate and momentum space under the ratio and hybrid schemes, and we find consistency between the coordinate and momentum space results upon Fourier transform. We further perform renormalization-group resummation (RGR) for the gluon and flavor-singlet quark distributions, which couple in the unpolarized and helicity channels. Together, these results provide a unified and systematic framework for extracting gluon PDFs from lattice QCD at NLO accuracy.
}


\begin{document}

\maketitle

\section{Introduction}
\label{SEC:Introduction}

Parton distribution functions (PDFs) encode the longitudinal partonic structure of
hadrons and are indispensable inputs for high-energy scattering
phenomenology. Different polarization projections of the quark and gluon correlators probe complementary aspects of hadron structure. For example, in the gluon sector, the unpolarized distribution describes the longitudinal momentum distribution of gluons, whereas the helicity
distribution measures the difference between gluons with helicity aligned and anti-aligned with the longitudinal polarization of the parent hadron. The symmetric, traceless transverse projection defines the gluon transversity distribution, which is nonzero only for targets
with spin one or higher
\cite{KumanoSong2020,HoodbhoyJaffeManohar1989,Boer2016}. First-principles determinations of these distributions are important for a
comprehensive description of gluon structure in hadrons.

The PDFs are defined in terms of light-cone correlations and therefore are not directly accessible in Euclidean lattice QCD. Recent theoretical developments have established the large-momentum effective theory (LaMET) framework, which allows us to extract PDFs from equal-time spatial correlators (known as quasi-light-front correlators) in a hadron carrying large momentum \cite{Ji2013,Ji2014,LaMETReview}. These quasi-light-front (quasi-LF) correlators are directly calculable on the lattice, and their Fourier transform yields the quasi-PDFs which can be matched perturbatively to light-cone PDFs, up to power corrections that are suppressed by the hadron momentum. This factorization relation has also been studied using the operator product expansion (OPE)~\cite{Izubuchi2018,JiZhangZhao2017}. For light baryons, one-loop matching for distribution amplitudes~\cite{Deng:2023csv} and lattice implementations of hybrid renormalization~\cite{Bai:2025tzt} provide related applications of LaMET. Other approaches include lattice cross sections \cite{MaQiu2018Factorization,MaQiu2018Lattice} and short-distance factorization~\cite{Radyushkin2017,Orginos2017,Radyushkin2018ShortDistance,Radyushkin2018Evolution,ZhangChenMonahan2018} which rely on factorization of coordinate-space correlations at short distances.

In the case of gluon quasi-distributions, the bilocal operators consist of two field-strength tensors connected by an adjoint Wilson line. Their renormalization and matching depend on the Lorentz projection, with quark--gluon mixing entering the unpolarized and helicity channels. Refs.~\cite{Wang2017,WangZhao2018,Zhang2018,Wang2019,LiMaQiu2019} studied the renormalization and factorization of gluon quasi-distributions, while Refs.~\cite{ChenJiZhang2017,StewartZhao2018} discussed the renormalization of nonlocal Wilson-line operators and matching in a momentum-subtraction scheme. For unpolarized and helicity gluon quasi-distributions, the one-loop coordinate-space results were obtained in Refs.~\cite{Balitsky2020,Balitsky2022Unpolar,Balitsky2022Polar} for certain operator choices. Yao, Ji and Zhang derived one-loop matching kernels for coupled quark and gluon distributions in forward and nonforward kinematics in both coordinate and momentum space~\cite{Yao:2022vtp}. For a complementary work on the factorization of quasi gluon GPDs, see ~\cite{Ma:2022gty}. Chen and Chen studied singlet matching in the hybrid-ratio scheme~\cite{Chen:2024jkb}. Ji et al. showed how dimensional regularization resolves the ambiguity in relating the two representations of nonlocal quark--gluon mixing~\cite{Ji:2025cbb}. In Ref.~\cite{MonahanNeumann2026}, the authors decomposed the unpolarized gluon correlator into six covariant form factors and used them to obtain one-loop quasi- and pseudo-distributions for different operator projections. On the lattice side, several calculations of the unpolarized gluon distribution in the nucleon have been reported~\cite{Fan2018,FanZhangLin2021,Khan2021,Fan2022,ChenChen:2025amm}, where in Ref.~\cite{ChenChen:2025amm} an extrapolation to the continuum limit and physical pion mass has been performed. The gluon momentum fraction at the physical pion mass is studied as well in Ref.~\cite{Yang2018}. The HadStruc Collaboration explored the gluon helicity distribution in the nucleon using polarized gluon Ioffe-time pseudodistributions~\cite{HadStruc:2022yaw}. For the integrated gluon helicity $\Delta G$, Pang, Yao and Zhang proposed two lattice strategies~\cite{Pang:2024sdl}, and the CLQCD Collaboration reported a lattice determination using the topological current in Coulomb gauge~\cite{CLQCD:2025dod}. The gluon transversity distribution in the $\phi$ meson is presented in~\cite{Detmold:2016gpy} through the leading moment of the double-helicity-flip structure function.

Given that various gluon operators have been proposed in the literature and that some may be subject to less higher-twist contamination than others, we perform a unified analysis of all these operators by retaining their fully open Lorentz-index structure, with the aim of facilitating future lattice calculations of gluon PDFs. We derive the one-loop matching kernels for the unpolarized, helicity, and transversity gluon distributions by applying appropriate projections onto the same partonic matrix elements. We evaluate the partonic matrix elements both in coordinate and in momentum space and find consistency between the results. We extend the matching kernels to the hybrid renormalization scheme of Ji et al.~\cite{JiHybrid2021} and show that each additional longitudinal spatial index shifts the logarithmic coefficient of the scheme conversion by $C_A/2$ in all three polarization channels. We also formulate the renormalization-group resummation (RGR) for the coupled gluon and flavor-singlet quark PDFs.

The rest of the paper is organized as follows. Section~\ref{define} defines the operators and normalization conventions. Sections~\ref{sec:partonic} and~\ref{sec:matching} present the one-loop partonic matrix elements and matching kernels, respectively. Section~\ref{SEC:Conclusion} summarizes our main results. Appendix~\ref{projection} gives the Lorentz decomposition and polarization projections, and Appendix~\ref{app:diagram-results} collects the individual diagram contributions. Appendix~\ref{app:additional-matching} presents the double ratios and matching kernels for additional projections and operator combinations.


\section{Operator Definitions}
\label{define}

We start from the bilocal gluon operator
\begin{eqnarray}
O_{g,\alpha\mu\nu\beta}(zn)
&=&
G^a_{\alpha\mu}(zn)W^{ab}(zn,0)G^b_{\nu\beta}(0),
\end{eqnarray}
where $\alpha,\mu,\nu,\beta$ are Lorentz indices. We use the lightlike basis vectors $n^\mu=(1,0,0,-1)/\sqrt{2}$ and $\bar n^\mu=(1,0,0,1)/\sqrt{2}$. The field-strength tensor and adjoint Wilson line are
\begin{eqnarray}
G^a_{\mu\nu}(zn)
&=&
\partial_{[\mu}A^a_{\nu]}(zn)
-g_sf^{abc}A_\mu^b(zn)A_\nu^c(zn),
\nonumber\\
W^{ab}(xn,yn)
&=&
\left[
\mathcal P\exp\left(
-ig_s\int_y^x ds\,n_\nu A_c^\nu(sn)T^c_{\mathrm{adj}}
\right)
\right]^{ab}.
\end{eqnarray}

For the light-cone (LC) distributions, we define the projected operators
\begin{eqnarray}
O_g^X(zn)
&\equiv&
\left\{
\begin{aligned}
g^{ij}O_{g,+ij+}(zn),
&\qquad X=\mathrm{unpolar},
\\
\epsilon^{ij}O_{g,+ij+}(zn),
&\qquad X=\mathrm{helicity},
\\
s^{ij}O_{g,+ij+}(zn),
&\qquad X=\mathrm{trans},
\end{aligned}
\right.
\end{eqnarray}
where $i,j$ are transverse indices, $\epsilon^{ij}$ is the antisymmetric transverse tensor, and $s^{ij}$ is a fixed symmetric-traceless transverse tensor. The Lorentz decomposition and projection analysis are given in Appendix~\ref{projection}. The corresponding hadronic matrix elements are defined by
\begin{eqnarray}
F^X_{g/p}(zn)
&\equiv&
\langle P|O_g^X(zn)|P\rangle.
\end{eqnarray}
The label $p$ denotes a generic hadronic target.

The LC quark operators and matrix elements that can mix with gluons are defined by
\begin{eqnarray}
O_q^X(zn)
&\equiv&
\left\{
\begin{aligned}
&
\bar\psi(zn)\gamma^+W(zn,0)\psi(0),
&& X=\mathrm{unpolar},
\\
&
\bar\psi(zn)\gamma^+\gamma_5W(zn,0)\psi(0),
&& X=\mathrm{helicity},
\end{aligned}
\right.
\nonumber\\
W(zn,0)
&=&
\mathcal P\exp\left[
-ig_s\int_0^z ds\,n_\nu A^\nu(sn)
\right],
\nonumber\\
F^X_{q/p}(zn)
&\equiv&
\langle P|O_q^X(zn)|P\rangle_X.
\end{eqnarray}
The subscript $X$ specifies the external-spin projection.

In LaMET, quasi-distributions are constructed using spatially separated operators, with $zn$ replaced by $zn_z$, where $n_z^\mu=(0,0,0,1)$. We use the projected gluon operators
\begin{eqnarray}
\widetilde O_g^X(zn_z)
&\equiv&
\left\{
\begin{aligned}
g^{ij}\widetilde O_{g,tijt}(zn_z),
&\qquad X=\mathrm{unpolar},
\\
\epsilon^{ij}\widetilde O_{g,tijz}(zn_z),
&\qquad X=\mathrm{helicity},
\\
s^{ij}\widetilde O_{g,tijt}(zn_z),
&\qquad X=\mathrm{trans}_1,
\\
s^{ij}\widetilde O_{g,tijz}(zn_z),
&\qquad X=\mathrm{trans}_2,
\end{aligned}
\right.
\end{eqnarray}
where $\mathrm{trans}_1$ and $\mathrm{trans}_2$ distinguish the two transversity projections. The corresponding quasi-LF correlators are defined by
\begin{eqnarray}
\widetilde F^X_{g/p}(zn_z)
&\equiv&
\langle P|\widetilde O_g^X(zn_z)|P\rangle.
\end{eqnarray}

Similarly, the quasi-LF quark operators and correlators are
\begin{eqnarray}
\widetilde O_q^X(zn_z)
&\equiv&
\left\{
\begin{aligned}
&
\bar\psi(zn_z)\gamma^tW(zn_z,0)\psi(0),
&& X=\mathrm{unpolar},
\\
&
\bar\psi(zn_z)\gamma^z\gamma_5W(zn_z,0)\psi(0),
&& X=\mathrm{helicity},
\end{aligned}
\right.
\nonumber\\
\widetilde F^X_{q/p}(zn_z)
&\equiv&
\langle P|\widetilde O_q^X(zn_z)|P\rangle_X,
\end{eqnarray}
where $W(zn_z,0)$ is the straight Wilson line along $n_z$.

For both LC and quasi-matrix elements, we introduce
\begin{eqnarray}
h^X_{g/a}(z,P;n_w)
&\equiv&
\left\{
\begin{aligned}
F^X_{g/a}(zn_w),
&\qquad X\ne\mathrm{helicity},
\\
F^{\mathrm{helicity}}_{g/a}(zn_w)/z,
&\qquad X=\mathrm{helicity},
\end{aligned}
\right.
\\
h^X_{q/a}(z,P;n_w)
&\equiv&
F^X_{q/a}(zn_w),
\qquad X=\mathrm{unpolar},\mathrm{helicity}.
\end{eqnarray}
Here $a=p,g,q$ denotes the external state, and $n_w=n$ or $n_z$ for LC or quasi correlations, respectively. The notation $F^X_{r/a}(zn_w)$ denotes $F^X_{r/a}(zn)$ for $n_w=n$ and $\widetilde F^X_{r/a}(zn_z)$ for $n_w=n_z$, with $r=g,q$. Below, we abbreviate $h^X_{r/a}(z,P;n)$ as $h^X_{r/a}(z,P)$ and $h^X_{r/a}(z,P;n_z)$ as $\widetilde h^X_{r/a}(z,P_z)$.

The gluon helicity matrix element is odd in $z$~\cite{Balitsky2022Polar}. We therefore divide it by $z$ before taking the local limit~\cite{ZhongToAppear}. For all channels, the local quantities are defined by
\begin{eqnarray}
h^X_{r/a}(0,P)
&\equiv&
\lim_{z'\to0}h^X_{r/a}(z',P),
\\
\widetilde h^X_{r/a}(0,P_z)
&\equiv&
\lim_{z'\to0}\widetilde h^X_{r/a}(z',P_z),
\qquad r=g,q.
\end{eqnarray}
All local limits are taken at the operator level at fixed external momentum.

For the unpolarized and transversity projections, the locally normalized LC distributions are defined by
\begin{eqnarray}
xf^X_{g/p}(x)
&=&
\int\frac{d(zP\cdot n)}{2\pi}\,
e^{-ixzP\cdot n}
\frac{h^X_{g/p}(z,P)}{h^X_{g/p}(0,P)},
\qquad X=\mathrm{unpolar},\mathrm{trans}.
\end{eqnarray}
For helicity, the corresponding definition is
\begin{eqnarray}
xf^{\mathrm{helicity}}_{g/p}(x)
&=&
\int\frac{d(zP\cdot n)}{2\pi}\,
e^{-ixzP\cdot n}\,
izP\cdot n\,
\frac{h^{\mathrm{helicity}}_{g/p}(z,P)}
{h^{\mathrm{helicity}}_{g/p}(0,P)}.
\end{eqnarray}
The locally normalized quark distributions are
\begin{eqnarray}
f^X_{q/p}(x)
&=&
\int\frac{d(zP\cdot n)}{2\pi}\,
e^{-ixzP\cdot n}
\frac{h^X_{q/p}(z,P)}{h^X_{q/p}(0,P)},
\qquad X=\mathrm{unpolar},\mathrm{helicity}.
\end{eqnarray}

For the unpolarized and transversity projections, the locally normalized quasi-distributions are defined by
\begin{eqnarray}
x\widetilde f^X_{g/p}(x,P_z)
&=&
\int\frac{d(zP\cdot n_z)}{2\pi}\,
e^{-ixzP\cdot n_z}
\frac{\widetilde h^X_{g/p}(z,P_z)}
{\widetilde h^X_{g/p}(0,P_z)},
\qquad
X=\mathrm{unpolar},\mathrm{trans}_1,\mathrm{trans}_2.\nonumber\\
\end{eqnarray}
For helicity, the same local-normalization convention gives
\begin{eqnarray}
x\widetilde f^{\mathrm{helicity}}_{g/p}(x,P_z)
&=&
\int\frac{d(zP\cdot n_z)}{2\pi}\,
e^{-ixzP\cdot n_z}\,
izP\cdot n_z\,
\frac{\widetilde h^{\mathrm{helicity}}_{g/p}(z,P_z)}
{\widetilde h^{\mathrm{helicity}}_{g/p}(0,P_z)}.
\end{eqnarray}
The locally normalized quark quasi-distributions are
\begin{eqnarray}
\widetilde f^X_{q/p}(x,P_z)
&=&
\int\frac{d(zP\cdot n_z)}{2\pi}\,
e^{-ixzP\cdot n_z}
\frac{\widetilde h^X_{q/p}(z,P_z)}
{\widetilde h^X_{q/p}(0,P_z)},
\qquad X=\mathrm{unpolar},\mathrm{helicity}.
\end{eqnarray}

We adopt the ratio scheme based on the locally normalized coordinate-space matrix elements. For gluons, the double ratio is defined by
\begin{eqnarray}
\widetilde R^X_{g/p}(z,P_z)
&\equiv&
\frac{
\widetilde h^X_{g/p}(z,P_z)/
\widetilde h^X_{g/p}(0,P_z)
}{
\displaystyle
\lim_{P'_z\to0}
\left[
\widetilde h^X_{g/p}(z,P'_z)/
\widetilde h^X_{g/p}(0,P'_z)
\right]
}.
\label{eq:gluon-double-ratio}
\end{eqnarray}
The zero-momentum limit is taken after forming the locally normalized ratio, at the same spatial separation $z$.

The ratio-renormalized quasi-distributions are then defined by
\begin{eqnarray}
x\widetilde f^{X,\mathrm{ratio}}_{g/p}(x,P_z)
&=&
\int\frac{d(zP\cdot n_z)}{2\pi}\,
e^{-ixzP\cdot n_z}
\nonumber\\
&&\quad\times
\left\{
\begin{aligned}
\widetilde R^X_{g/p}(z,P_z),
&\quad X=\mathrm{unpolar},\mathrm{trans}_1,\mathrm{trans}_2,
\\
izP\cdot n_z\,
\widetilde R^{\mathrm{helicity}}_{g/p}(z,P_z),
&\quad X=\mathrm{helicity}.
\end{aligned}
\right.\nonumber
\end{eqnarray}
For quarks, $\widetilde R^X_{q/p}$ is defined by the same double ratio with $g/p$ replaced by $q/p$, giving
\begin{eqnarray}
\widetilde f^{X,\mathrm{ratio}}_{q/p}(x,P_z)
&=&
\int\frac{d(zP\cdot n_z)}{2\pi}\,
e^{-ixzP\cdot n_z}
\widetilde R^X_{q/p}(z,P_z),
\qquad X=\mathrm{unpolar},\mathrm{helicity}.
\end{eqnarray}
To formulate the singlet matching relations, we introduce
the symmetric and antisymmetric combinations of the quark
quasi-PDFs,
\begin{equation}
 \widetilde f_{q/p,\pm}^{X,\mathrm{ratio}}(x)
 \equiv
 \frac12\left[\widetilde f_{q/p}^{X,\mathrm{ratio}}(x)
 \pm
 \widetilde f_{q/p}^{X,\mathrm{ratio}}(-x)
 \right].
\end{equation}

\section{Partonic Matrix Elements at NLO}
\label{sec:partonic}

\subsection{Gluon-in-Gluon Channel}

To determine the perturbative matching coefficients, we replace the hadron state by an external gluon state $|g^{b,\lambda}(P)\rangle$ with color $b$, polarization $\lambda$, and momentum $P$. The partonic coordinate-space matrix elements are defined by
\begin{eqnarray}
F^{X,\lambda}_{g/g}(zn)
&\equiv&
\frac{1}{N_c^2-1}\sum_b
\langle g^{b,\lambda}(P)|
O_g^X(zn)
|g^{b,\lambda}(P)\rangle,
\\
\widetilde F^{X,\lambda}_{g/g}(zn_z)
&\equiv&
\frac{1}{N_c^2-1}\sum_b
\langle g^{b,\lambda}(P)|
\widetilde O_g^X(zn_z)
|g^{b,\lambda}(P)\rangle.
\end{eqnarray}
The local normalization follows Sec.~\ref{define}, with $g/p$ replaced by $g/g$. The partonic double ratio is obtained from Eq.~\eqref{eq:gluon-double-ratio} by the same replacement. The external polarization is chosen for the projection $X$, and its label $\lambda$ is suppressed below.

We use the 't Hooft--Veltman (HV) prescription, in which $\gamma_5$, the Levi-Civita tensor, and the external-gluon polarizations are four-dimensional, while loop momenta and internal Lorentz indices remain in $d=4-2\epsilon$ dimensions. The external-polarization sums include the weights appropriate to each channel and satisfy
\begin{eqnarray}
\sum_\lambda^X
\epsilon_i^\lambda\epsilon_j^{*\lambda}
&=&
\left\{
\begin{aligned}
-g_{ij}^{(4)},
&\qquad X=\mathrm{unpolar},
\\
\mp i\epsilon_{ij},
&\qquad X=\mathrm{helicity},
\\
s_{ij},
&\qquad X=\mathrm{trans}_1,\mathrm{trans}_2,
\end{aligned}
\right.
\\
\sum_\lambda^X
\epsilon^\lambda\cdot\epsilon^{*\lambda}
&=&
\left\{
\begin{aligned}
-2,
&\qquad X=\mathrm{unpolar},
\\
0,
&\qquad X=\mathrm{helicity},\mathrm{trans}_1,\mathrm{trans}_2.
\end{aligned}
\right.
\end{eqnarray}
Here $s_{ij}$ is a symmetric-traceless transverse tensor. Both transversity operator projections use the same external-polarization projector.

For the two transverse tensor structures appearing in the calculation, these sums give
\begin{eqnarray}
&&
\sum_\lambda^X
\left[
A_{\alpha\beta}
(\epsilon^\lambda\cdot\epsilon^{*\lambda})g_{ij}
+
B_{\alpha\beta}
\epsilon_i^\lambda\epsilon_j^{*\lambda}
\right] =
\left\{
\begin{aligned}
-2A_{\alpha\beta}g_{ij}-B_{\alpha\beta}g^{(4)}_{ij},
&\qquad X=\mathrm{unpolar},
\\
\mp iB_{\alpha\beta}\epsilon_{ij},
&\qquad X=\mathrm{helicity},
\\
B_{\alpha\beta}s_{ij},
&\qquad X=\mathrm{trans}_1,\mathrm{trans}_2.
\end{aligned}
\right.
\end{eqnarray}
Here $g^{(4)}_{ij}$ arises from the four-dimensional external-polarization sum. For the unpolarized channel, contraction with $g^{ij}$ gives $-2(d-2)A_{\alpha\beta}-2B_{\alpha\beta}$.

At tree level, the ratio-renormalized quasi-distributions are
\begin{eqnarray}
x\widetilde f^{(0),X,\mathrm{ratio}}_{g/g}(x,P_z)
&=&
\left\{
\begin{aligned}
\frac12\left[\delta(1-x)+\delta(1+x)\right],
&\quad X=\mathrm{unpolar},\mathrm{trans}_1,\mathrm{trans}_2,
\\
\frac{1}{2}\left[\delta(1-x)-\delta(1+x)\right],
&\quad X=\mathrm{helicity}.
\end{aligned}
\right.
\end{eqnarray}
The LC tree-level distributions have the same forms, with $\mathrm{trans}_{1,2}$ replaced by $\mathrm{trans}$.

At one loop, the bare coordinate-space matrix elements take the form $\int_0^1d\xi\,[e^{i\xi\nu}\pm e^{-i\xi\nu}]K^X(\xi,z^2)$, up to overall color and kinematic factors, where $\nu=zP\cdot n_z$. The plus sign applies to the unpolarized and transversity channels, and the minus sign to helicity. Expanding the double ratio to one loop subtracts the zero-Ioffe-time correction multiplied by the tree-level coordinate-space dependence, yielding the plus prescription~\cite{Yao:2022vtp}.

For coordinate-space kernels, the symbols $[\cdots]_+$ and $[\cdots]_{(1-\xi)+}$ denote subtraction at $\xi=1$ on $[0,1]$:
\begin{eqnarray}
\int_0^1d\xi\,
[a(\xi)]_{(1-\xi)+}\varphi(\xi)
&\equiv&
\int_0^1d\xi\,
a(\xi)[\varphi(\xi)-\varphi(1)].
\label{eq:plus-coordinate}
\end{eqnarray}
For momentum-space kernels, the subtraction acts at $x=1$ over the full real axis:
\begin{eqnarray}
\int_{-\infty}^{\infty}dx\,
[c(x)]_{(1-x)+}\varphi(x)
&\equiv&
\int_{-\infty}^{\infty}dx\,
c(x)[\varphi(x)-\varphi(1)].
\label{eq:plus-momentum}
\end{eqnarray}
Here $\varphi$ is a smooth test function.

For helicity, division of the coordinate-space matrix element by $z$ weights the reference subtraction by $\xi$, since $\sin(\xi\nu)/\nu\to\xi$ as $\nu\to0$. The coordinate- and momentum-space results therefore use the weighted prescriptions
\begin{eqnarray}
\frac{1}{\xi}
\left[\xi K^{\mathrm{helicity}}(\xi,z^2)\right]_{(1-\xi)+},
\qquad
\frac{1}{x}
\left[xc^{\mathrm{helicity}}(x)\right]_{(1-x)+},
\label{eq:plus-helicity}
\end{eqnarray}
respectively. In momentum space, the two reflected helicity contributions are evaluated with a common symmetric cutoff $|x|<\Lambda$ and combined before taking $\Lambda\to\infty$. Within this diagonal normalization, virtual terms proportional to the tree-level matrix element are included in the endpoint subtraction.

The notation $(x\to -x)$ reflects the complete preceding term, including its support and branch conditions, with all other parameters, including $x_q$ when present, held fixed. For the gluon-in-gluon LC results, the unreflected term is supported on $0\leq x\leq1$.

\begin{figure*}[htb!]
\centering
\includegraphics[width=1.0\textwidth]{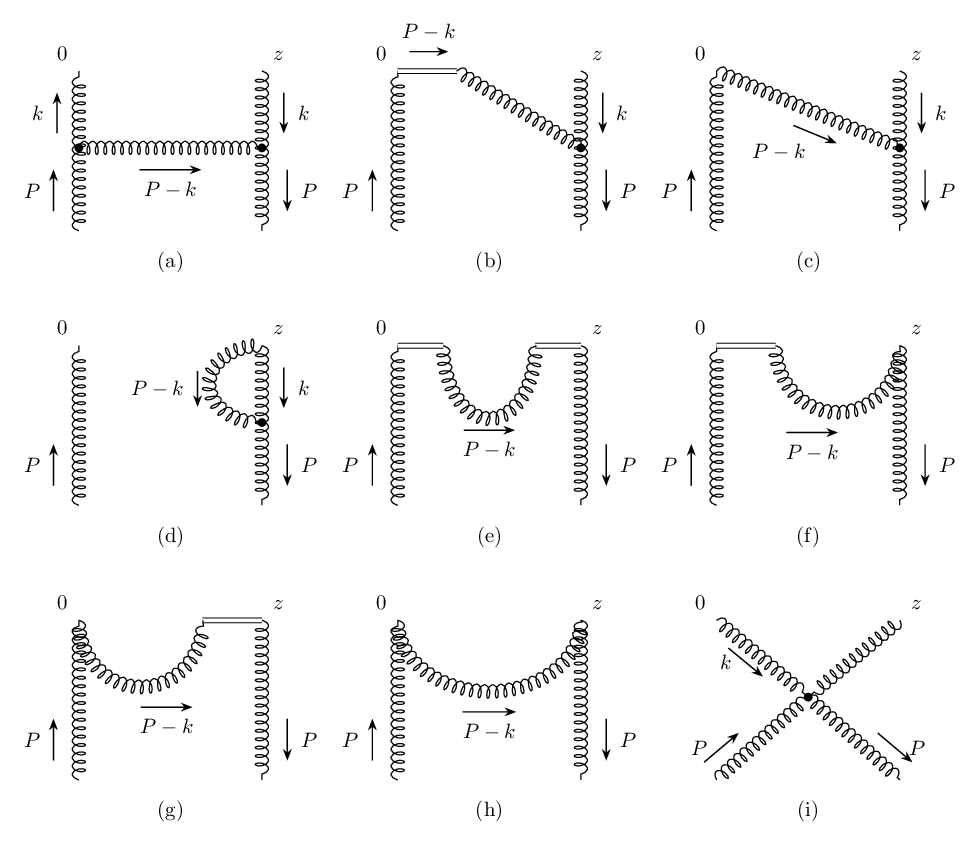}
\caption{One-loop diagrams for the gluon-in-gluon matrix elements. Diagram (a) corresponds to the vertex contribution, diagrams (b-d) to the sail contribution, diagrams (e-h) to the Wilson-line self-energy contribution, and diagram (i) to the four-gluon contribution. The double line denotes the Wilson line.}
\label{fig:vertex_diag}
\end{figure*}

Figure~\ref{fig:vertex_diag} shows the one-loop diagrams for the gluon-in-gluon channel. The individual one-loop contributions are collected in Appendix~\ref{app:diagram-results}. Summing them and applying Eq.~\eqref{eq:gluon-double-ratio} gives the ratio-renormalized results below. Throughout the following results and Appendices~\ref{app:diagram-results} and~\ref{app:additional-matching}, we use the abbreviations
\begin{eqnarray}
L_z^{\mathrm{IR}}
&\equiv&
\frac{1}{\epsilon_{\mathrm{IR}}}
+\ln\frac{z^2\mu^2e^{2\gamma_E}}{4},
\\
L_z^{\mathrm{UV}}
&\equiv&
\frac{1}{\epsilon_{\mathrm{UV}}}
+\ln\frac{z^2\mu^2e^{2\gamma_E}}{4},
\\
L_{x;x_q}^{\mathrm{IR}}
&\equiv&
\frac{1}{\epsilon_{\mathrm{IR}}}
-\ln\frac{4P_z^2|x(x_q-x)|}{\mu^2}.
\end{eqnarray}
For the gluon external state, the momentum-space expressions
use $L_{x;1}^{\mathrm{IR}}$.

\paragraph{Unpolarized Channel.}

The locally normalized light-cone result is
\begin{eqnarray}
xf^{(1),\mathrm{unpolar}}_{g/g}(x)
&=&
\frac{\alpha_s C_A}{4\pi}
\left[
\frac{1}{\epsilon_{\mathrm{IR}}}
-
\frac{1}{\epsilon_{\mathrm{UV}}}
\right]
\left[
\frac{2(x^2-x+1)^2}{x-1}
\right]_{(1-x)+}
\nonumber\\*
&&
+\;(x\to -x)+O(\epsilon).
\end{eqnarray}

Applying the double-ratio prescription to the $tijt$ projection gives the coordinate-space result
\begin{eqnarray}
\widetilde R^{(1),\mathrm{unpolar}}_{g/g}(z,P_z)
&=&
\frac{\alpha_s C_A}{2\pi}
\int_0^1d\xi\,
\left[
e^{-i\xi\nu}+e^{+i\xi\nu}
\right]
\Bigg[
-\frac{(\xi^2-\xi+1)^2}{1-\xi}L_z^{\mathrm{IR}}
\nonumber\\
&&
-\frac{2[1+\ln(1-\xi)]}{1-\xi}
-2\xi^3+3\xi^2-3\xi+4
\Bigg]_{(1-\xi)+}
+O(\epsilon).
\end{eqnarray}

The Fourier transform of the ratio-renormalized coordinate-space matrix element gives
\begin{eqnarray}
x\widetilde f^{(1),\mathrm{unpolar},\mathrm{ratio}}_{g/g}(x,P_z)
&=&
\frac{\alpha_s C_A}{2\pi}
\left[
\widetilde c^{\mathrm{unpolar}}_{g/g}\left(x,\frac{\mu}{P_z}\right)
\right]_{(1-x)+}
+\;(x\to -x)
+O(\epsilon),
\end{eqnarray}
where
\begin{eqnarray}
\widetilde c^{\mathrm{unpolar}}_{g/g}\left(x,\frac{\mu}{P_z}\right)
&=&
\left\{
\begin{aligned}
&
\frac{1}{12(x-1)}
\Bigg[
12(x^2-x+1)^2
\ln\frac{x-1}{x}
\\
&\hspace{18mm}
+12x^3-18x^2+28x-11
\Bigg],
&& x>1,
\\[3mm]
&
\frac{1}{12(1-x)}
\Bigg[
-12(x^2-x+1)^2L_{x;1}^{\mathrm{IR}}
\\
&\hspace{18mm}
+13-8x-30x^2+32x^3-20x^4
\Bigg],
&& 0<x<1,
\\[3mm]
&
\frac{1}{12(1-x)}
\Bigg[
12(x^2-x+1)^2
\ln\frac{x-1}{x}
\\
&\hspace{18mm}
+12x^3-18x^2+28x-11
\Bigg],
&& x<0.
\end{aligned}
\right.
\end{eqnarray}

\paragraph{Helicity Channel.}
The locally normalized light-cone result is
\begin{eqnarray}
xf^{(1),\mathrm{helicity}}_{g/g}(x)
&=&
\frac{\alpha_s C_A}{2\pi}
\left[
\frac{1}{\epsilon_{\mathrm{IR}}}
-
\frac{1}{\epsilon_{\mathrm{UV}}}
\right]
\frac{1}{x}
\left[
\frac{x^2(2x^2-3x+2)}{x-1}
\right]_{(1-x)+}
\nonumber\\
&&
-\;(x\to -x)+O(\epsilon).
\end{eqnarray}

For the $tijz$ projection, applying the double ratio to the matrix element divided by $z$ gives
\begin{eqnarray}
\widetilde R^{(1),\mathrm{helicity}}_{g/g}(z,P_z)
&=&
\frac{\alpha_s C_A}{2\pi}
\int_0^1d\xi\,
\frac{i(e^{-i\xi\nu}-e^{+i\xi\nu})}{\xi\nu}
\Bigg[
-\frac{\xi^2(2\xi^2-3\xi+2)}{1-\xi}
L_z^{\mathrm{IR}}
\nonumber\\
&&
-\frac{2\xi\ln(1-\xi)}{1-\xi}
-\frac{\xi^3(5-2\xi)}{2(1-\xi)}
\Bigg]_{(1-\xi)+}
+O(\epsilon).
\end{eqnarray}

The corresponding momentum-space quasi-distribution is
\begin{eqnarray}
x\widetilde f^{(1),\mathrm{helicity},\mathrm{ratio}}_{g/g}(x,P_z)
&=&
\frac{\alpha_s C_A}{4\pi}
\frac{1}{x}
\left[
x\widetilde c^{\mathrm{helicity}}_{g/g}\left(x,\frac{\mu}{P_z}\right)
\right]_{(1-x)+}
\nonumber\\
&&
-\;(x\to -x)+O(\epsilon),
\end{eqnarray}
where
\begin{eqnarray}
\widetilde c^{\mathrm{helicity}}_{g/g}\left(x,\frac{\mu}{P_z}\right)
&=&
\left\{
\begin{aligned}
&
\frac{1}{3(x-1)}
\Bigg[
6x(2x^2-3x+2)\ln\frac{x-1}{x}
+12x^2-12x+10
\Bigg],
&& x>1,
\\[2mm]
&
\frac{1}{3(1-x)}
\Bigg\{
-6x(2x^2-3x+2)L_{x;1}^{\mathrm{IR}}
\\
&\hspace{25mm}
-30x^3+45x^2-24x+10
\Bigg\},
&& 0<x<1,
\\[2mm]
&
\frac{1}{3(1-x)}
\Bigg[
6x(2x^2-3x+2)\ln\frac{1-x}{-x}
+12x^2-12x+10
\Bigg],
&& x<0.
\end{aligned}
\right.
\end{eqnarray}

\paragraph{Transversity Channel.}

The locally normalized light-cone result is
\begin{eqnarray}
xf^{(1),\mathrm{trans}}_{g/g}(x)
&=&
\frac{\alpha_s C_A}{2\pi}
\left[
\frac{1}{\epsilon_{\mathrm{IR}}}
-
\frac{1}{\epsilon_{\mathrm{UV}}}
\right]
\left[
\frac{x^2}{x-1}
\right]_{(1-x)+}
\nonumber\\
&&
+\;(x\to -x)+O(\epsilon).
\end{eqnarray}

For the $tijt$ and $tijz$ quasi projections, denoted by
$\mathrm{trans}_1$ and $\mathrm{trans}_2$, respectively,
the one-loop double ratios are
\begin{eqnarray}
\widetilde R^{(1),\mathrm{trans}_1}_{g/g}(z,P_z)
&=&
\frac{\alpha_s C_A}{2\pi}
\int_0^1d\xi\,
\left[
e^{-i\xi\nu}+e^{+i\xi\nu}
\right]
\Bigg[
-\frac{\xi^2}{1-\xi}L_z^{\mathrm{IR}}
\nonumber\\
&&
-\frac{2[1+\ln(1-\xi)]}{1-\xi}
+\frac{7}{3}
-\frac{\xi^3}{3}
\Bigg]_{(1-\xi)+}
+O(\epsilon),
\end{eqnarray}
and
\begin{eqnarray}
\widetilde R^{(1),\mathrm{trans}_2}_{g/g}(z,P_z)
&=&
\frac{\alpha_s C_A}{2\pi}
\int_0^1d\xi\,
\left[
e^{-i\xi\nu}+e^{+i\xi\nu}
\right]
\Bigg[
-\frac{\xi^2}{1-\xi}L_z^{\mathrm{IR}}
\nonumber\\
&&
-\frac{\frac32+2\ln(1-\xi)}{1-\xi}
+\frac{5}{2}
-\frac{\xi}{2}
\Bigg]_{(1-\xi)+}
+O(\epsilon),
\end{eqnarray}
where $\nu=zP\cdot n_z$.

Fourier transformation gives
\begin{eqnarray}
x\widetilde f^{(1),\mathrm{trans}_i,\mathrm{ratio}}_{g/g}(x,P_z)
&=&
\frac{\alpha_s C_A}{2\pi}
\left[
\widetilde c^{\mathrm{trans}_i}_{g/g}\left(x,\frac{\mu}{P_z}\right)
\right]_{(1-x)+}
+\;(x\to -x)
+O(\epsilon),
\qquad i=1,2,\nonumber\\
\end{eqnarray}
where
\begin{eqnarray}
\widetilde c^{\mathrm{trans}_1}_{g/g}\left(x,\frac{\mu}{P_z}\right)
&=&
\left\{
\begin{aligned}
&
\frac{x^2}{x-1}
\ln\frac{x-1}{x}
+
\frac{2x+1}{2(x-1)},
&& x>1,
\\[3mm]
&
-\frac{x^2}{1-x}L_{x;1}^{\mathrm{IR}}
+
\frac{2x^4-2x^3-12x^2+4x+5}{6(1-x)},
&& 0<x<1,
\\[3mm]
&
\frac{x^2}{1-x}
\ln\frac{1-x}{-x}
+
\frac{2x+1}{2(1-x)},
&& x<0,
\end{aligned}
\right.
\end{eqnarray}
and
\begin{eqnarray}
\widetilde c^{\mathrm{trans}_2}_{g/g}\left(x,\frac{\mu}{P_z}\right)
&=&
\left\{
\begin{aligned}
&
-\frac{x^2}{1-x}L_{x;1}^{\mathrm{IR}}
+\frac{3}{2}(1+x),
&& 0<x<1,
\\[3mm]
&
\widetilde c^{\mathrm{trans}_1}_{g/g}\left(x,\frac{\mu}{P_z}\right),
&& x<0\ \text{or}\ x>1.
\end{aligned}
\right.
\end{eqnarray}

\subsection{Gluon-in-Quark Channel}
For $X=\mathrm{unpolar},\mathrm{helicity}$, we define
\begin{eqnarray}
\widetilde F^X_{g/q}(z,P_z;x_q)
&\equiv&
\langle q(p_q)|\widetilde O_g^X(zn_z)|q(p_q)\rangle_X .
\label{eq:gq-matrix-element}
\end{eqnarray}
We separate the quark PDF from the one-loop contribution and define the remaining kernel $\widetilde K^{(1),X}_{g/q}$ through
\begin{eqnarray}
\widetilde F^{(1),X}_{g/q}(z,P_z;x_q)
&=&
p_q^+
\int_{-1}^{1}dy\,
\widetilde K^{(1),X}_{g/q}(z,yP_z)\,
f^{(0),X}_{q/q}(y;x_q),
\label{eq:gq-convolution}
\end{eqnarray}
where the external quark momentum is $p_q^\mu=x_qP^\mu$, with $p_q^+=\sqrt{2}\,x_qP_z$. The kernel is
\begin{eqnarray}
\widetilde K^{(1),X}_{g/q}(z,p_z)
&=&
ig_s^2C_F
\int\frac{d^dk}{(2\pi)^d}\,
e^{i(k^z-p^z)z}
\frac{
\operatorname{Tr}[
\gamma^\mu\slashed{k}\gamma^\nu\Gamma_q^X]
}{
[(p-k)^2+i\epsilon]^2[k^2+i\epsilon]
}
\nonumber\\
&&\times
\left.
(p-k)_{[\alpha}g_{\mu\beta]}
(p-k)_{[\gamma}g_{\nu\delta]}
\right|_X
+\text{(crossed contribution)},
\label{eq:gq-kernel}
\end{eqnarray}
where $p^\mu=yP^\mu$, $\Gamma_q^{\mathrm{unpolar}}=\gamma^-$, and $\Gamma_q^{\mathrm{helicity}}=\pm\gamma_5\gamma^-$, with the upper/lower sign corresponding to the upper/lower sign in the gluon helicity projector $\mp i\epsilon_{ij}$. The projection $\left.\cdots\right|_X$ selects $(\alpha,\beta,\gamma,\delta)=(t,i,j,t)$ contracted with $g^{ij}$ for the unpolarized channel, and $(t,i,j,z)$ contracted with $\epsilon^{ij}$ for helicity.

Following the multiplicative scheme-conversion strategy of Ref.~\cite{Yao:2022vtp}, we use a common gluon-state reference for both LC and quasi distributions, since the gluon-in-quark matrix elements vanish at tree level:
\begin{eqnarray}
xf^X_{g/q}(x;x_q)
&=&
\int\frac{d(zP\cdot n)}{2\pi}\,e^{-ixzP\cdot n}
\frac{1}{h^X_{g/g}(0,P)}\nonumber\\
&&\times
\left\{
\begin{aligned}
h^X_{g/q}(z,P;x_q),
&\quad X=\mathrm{unpolar},\mathrm{trans},
\\
izP\cdot n\,h^X_{g/q}(z,P;x_q),
&\quad X=\mathrm{helicity},
\end{aligned}
\right.\nonumber
\\[3mm]
x\widetilde f^{X,\mathrm{ratio}}_{g/q}(x,P_z;x_q)
&=&
\int\frac{d(zP\cdot n_z)}{2\pi}\,e^{-ixzP\cdot n_z}
\frac{1}{\widetilde h^X_{g/g}(0,P_z)}
\left\{
\lim_{P'_z\to0}
\frac{\widetilde h^X_{g/g}(z,P'_z)}
{\widetilde h^X_{g/g}(0,P'_z)}
\right\}^{-1}
\nonumber\\
&&\times
\left\{
\begin{aligned}
\widetilde h^X_{g/q}(z,P_z;x_q),
&\quad X=\mathrm{unpolar},\mathrm{trans}_1,\mathrm{trans}_2,
\\
izP\cdot n_z\,\widetilde h^X_{g/q}(z,P_z;x_q),
&\quad X=\mathrm{helicity}.
\end{aligned}
\right.
\end{eqnarray}
The zero-momentum limit is taken at fixed $z$ after forming the normalized reference ratio. At one loop, only the tree-level gluon references contribute, and the zero-momentum reference ratio reduces to unity. Corrections to the references multiply the $O(\alpha_s)$ gluon-in-quark matrix elements and first enter at $O(\alpha_s^2)$.

\paragraph{Unpolarized Channel.}

The light-cone result is
\begin{eqnarray}
x f^{(1),\mathrm{unpolar}}_{g/q}(x;x_q)
&=&
\frac{i g_s^2 C_F x_q}{2\sqrt{2}}
\left\{
\begin{aligned}
&
0,
&& x>0,\ x>x_q,
\\[2mm]
&
\frac{i(x^2-2xx_q+2x_q^2)}
{4\sqrt{2}\pi^2x_q^2}
\left(
\frac{1}{\epsilon_{\mathrm{IR}}}
-
\frac{1}{\epsilon_{\mathrm{UV}}}
\right),
&& x>0,\ x<x_q,
\\[2mm]
&
-\frac{i(x^2-2xx_q+2x_q^2)}
{4\sqrt{2}\pi^2x_q^2}
\left(
\frac{1}{\epsilon_{\mathrm{IR}}}
-
\frac{1}{\epsilon_{\mathrm{UV}}}
\right),
&& x<0,\ x>x_q,
\\[2mm]
&
0,
&& x<0,\ x<x_q,
\end{aligned}
\right.
\nonumber\\
&&+(x\to -x)+O(\epsilon).
\end{eqnarray}
The corresponding quasi-distribution in the ratio scheme is
\begin{eqnarray}
&&x\widetilde f^{(1),\mathrm{unpolar},\mathrm{ratio}}_{g/q}
(x,P_z;x_q)
=
\frac{i g_s^2 C_F x_q}{2\sqrt{2}}
\nonumber\\
&&\quad\times
\left\{
\begin{aligned}
&
\frac{i(x^2-2xx_q+2x_q^2)}
{4\sqrt{2}\pi^2x_q^2}
\ln\frac{x-x_q}{x}
+
\frac{i(2x-x_q)}
{8\sqrt{2}\pi^2x_q},
&& x>0,\ x>x_q,
\\[2mm]
&
\frac{i(x^2-2xx_q+2x_q^2)}
{4\sqrt{2}\pi^2x_q^2}
L_{x;x_q}^{\mathrm{IR}}
+
\frac{i(2xx_q-3x_q^2)}
{8\sqrt{2}\pi^2x_q^2},
&& x>0,\ x<x_q,
\\[2mm]
&
-\frac{i(x^2-2xx_q+2x_q^2)}
{4\sqrt{2}\pi^2x_q^2}
L_{x;x_q}^{\mathrm{IR}}
-
\frac{i(2xx_q-3x_q^2)}
{8\sqrt{2}\pi^2x_q^2},
&& x<0,\ x>x_q,
\\[2mm]
&
\frac{i(x^2-2xx_q+2x_q^2)}
{4\sqrt{2}\pi^2x_q^2}
\ln\frac{x}{x-x_q}
+
\frac{i(x_q-2x)}
{8\sqrt{2}\pi^2x_q},
&& x<0,\ x<x_q,
\end{aligned}
\right.
\nonumber\\
&&\quad+(x\to -x)+O(\epsilon).
\end{eqnarray}

\paragraph{Helicity Channel.}

For helicity, $\Gamma_q=\pm\gamma_5\gamma^-$ gives
\begin{eqnarray}
\operatorname{Tr}
[\gamma^\mu\slashed{k}\gamma^\nu\Gamma_q]
&=&
\pm 4i\,\epsilon^{\mu\rho\nu\sigma}k_\rho\bar n_\sigma .
\end{eqnarray}
The sign cancels against that of the gluon-state reference in the normalized distributions. The light-cone result is
\begin{eqnarray}
x f^{(1),\mathrm{helicity}}_{g/q}(x;x_q)
&=&
\frac{g_s^2 C_F x_q}{2\sqrt{2}}
\left\{
\begin{aligned}
&
0,
&& x>0,\ x>x_q,
\\[2mm]
&
\frac{x(x-2x_q)}
{4\sqrt{2}\pi^2x_q^2}
\left(
\frac{1}{\epsilon_{\mathrm{IR}}}
-
\frac{1}{\epsilon_{\mathrm{UV}}}
\right),
&& x>0,\ x<x_q,
\\[2mm]
&
-\frac{x(x-2x_q)}
{4\sqrt{2}\pi^2x_q^2}
\left(
\frac{1}{\epsilon_{\mathrm{IR}}}
-
\frac{1}{\epsilon_{\mathrm{UV}}}
\right),
&& x<0,\ x>x_q,
\\[2mm]
&
0,
&& x<0,\ x<x_q,
\end{aligned}
\right.
\nonumber\\
&&-(x\to -x)+O(\epsilon).
\end{eqnarray}
For the $tijz$ projection, the quasi-distribution in the ratio scheme is
\begin{eqnarray}
&&x\widetilde f^{(1),\mathrm{helicity},\mathrm{ratio}}_{g/q}
(x,P_z;x_q)\nonumber\\
&=&
\frac{g_s^2 C_F x_q}{2\sqrt{2}}
\left\{
\begin{aligned}
&
\frac{x(x-2x_q)}
{4\sqrt{2}\pi^2x_q^2}
\ln\frac{x-x_q}{x}
+
\frac{2x-x_q}
{8\sqrt{2}\pi^2x_q},
&& x>0,\ x>x_q,
\\[2mm]
&
\frac{x(x-2x_q)}
{4\sqrt{2}\pi^2x_q^2}
L_{x;x_q}^{\mathrm{IR}}
+
\frac{6x^2-6xx_q+x_q^2}
{8\sqrt{2}\pi^2x_q^2},
&& x>0,\ x<x_q,
\\[2mm]
&
-\frac{x(x-2x_q)}
{4\sqrt{2}\pi^2x_q^2}
L_{x;x_q}^{\mathrm{IR}}
-
\frac{6x^2-6xx_q+x_q^2}
{8\sqrt{2}\pi^2x_q^2},
&& x<0,\ x>x_q,
\\[2mm]
&
\frac{x(x-2x_q)}
{4\sqrt{2}\pi^2x_q^2}
\ln\frac{x}{x-x_q}
+
\frac{x_q-2x}
{8\sqrt{2}\pi^2x_q},
&& x<0,\ x<x_q,
\end{aligned}
\right.
\nonumber\\
&&-(x\to -x)+O(\epsilon).
\end{eqnarray}

\paragraph{Transversity Channel.}

For the symmetric-traceless transverse projections, the quark contribution vanishes at this order:
\begin{eqnarray}
x f^{(1),\mathrm{trans}}_{g/q}(x;x_q)
&=&0,
\\
x\widetilde f^{(1),\mathrm{trans}_1,\mathrm{ratio}}_{g/q}
(x,P_z;x_q)
&=&
x\widetilde f^{(1),\mathrm{trans}_2,\mathrm{ratio}}_{g/q}
(x,P_z;x_q)
=0.
\end{eqnarray}
The unpolarized and helicity quark projections yield, respectively, a transverse trace and an antisymmetric tensor, both of which vanish under the symmetric-traceless projection.

\section{Gluon and Flavor-Singlet Quark Matching and RG Evolution}
\label{sec:matching}

\subsection{Factorization of Ratio-Renormalized Quasi-Distributions}
\label{sec:matching-lamet}

In LaMET, the extraction of unpolarized and helicity gluon PDFs
involves mixing with the corresponding quark singlet PDFs,
whereas gluon transversity does not mix with quark PDFs. 
We denote the unpolarized and helicity quark singlet PDFs
by $\Sigma$ and $\Delta\Sigma$, respectively. For $x>0$,
these are the usual flavor sums including antiquarks, with
$\Sigma(-x)=-\Sigma(x)$ and
$\Delta\Sigma(-x)=\Delta\Sigma(x)$.

At short spatial separation, the leading-twist matching relations for the gluon double ratios in coordinate space read
\begin{eqnarray}
 2a_2^g(\mu)\,
 \widetilde R_{g/p}^{\mathrm{unpolar}}(z,P_z)
&=&
 \int_{-1}^{1}dy\int_0^1du\,e^{iuy\nu}\nonumber\\
 &&\times\left[
 \mathcal C_{g/g}^{\mathrm{unpolar},\mathrm{ratio}}\,
 yg(y,\mu)
 +
 \mathcal C_{g/q}^{\mathrm{unpolar},\mathrm{ratio}}\,
 y\Sigma(y,\mu)
 \right],
  \label{eq:coord-matching-unpolar}
  \\
 2\Delta a_3^g(\mu)\,i\nu\,
 \widetilde R_{g/p}^{\mathrm{helicity}}(z,P_z)
&=&
 \int_{-1}^{1}dy\int_0^1du\,e^{iuy\nu}\nonumber\\
 &&\times
 \left[
 \mathcal C_{g/g}^{\mathrm{helicity},\mathrm{ratio}}\,
 y\Delta g(y,\mu)
 +
 \mathcal C_{g/q}^{\mathrm{helicity},\mathrm{ratio}}\,
 y\Delta\Sigma(y,\mu)
 \right],\nonumber\\
 \label{eq:coord-matching-helicity}
 \\
 2a_2^{g,T}(\mu)\,
 \widetilde R_{g/p}^{\mathrm{trans}_i}(z,P_z)
&=&
 \int_{-1}^{1}dy\int_0^1du\,e^{iuy\nu}
 \mathcal C_{g/g}^{\mathrm{trans}_i,\mathrm{ratio}}\,
 yg_T(y,\mu),
 \qquad i=1,2 .
 \label{eq:coord-matching-transversity}
\end{eqnarray}
Here $\nu=zP\cdot n_z$, and the coordinate-space kernels $\mathcal C_{g/a}^{X,\mathrm{ratio}}$ are evaluated at $(u,\mu^2z^2)$. The factor $i\nu$ in the helicity channel follows from the definition in Sec.~\ref{define}. The diagonal kernels include the contribution from the hadronic ratio denominator discussed in Sec.~\ref{sec:matching-hadronic-gg}.

In momentum space, at leading power in the large-momentum expansion, the matching relations for the unpolarized and helicity PDFs read
\begin{equation}
\begin{aligned}
&\begin{pmatrix}
2a_2^g(\mu)\,x\widetilde f_{g/p}^{\mathrm{unpolar},\mathrm{ratio}}(x,P_z)\\
2a_1^{\rm val}\,x
\widetilde f_{q/p,-}^{\mathrm{unpolar},\mathrm{ratio}}(x,P_z)
\end{pmatrix}
\\
&=
\int_{-1}^{1}\frac{dy}{|y|}
\begin{pmatrix}
C_{g/g}^{\mathrm{unpolar},\mathrm{ratio}}
\left(\xi,\frac{\mu}{|xP_z|}\right)
&
C_{g/q}^{\mathrm{unpolar},\mathrm{ratio}}
\left(\xi,\frac{\mu}{|xP_z|}\right)
\\[4pt]
C_{q/g}^{\mathrm{unpolar},\mathrm{ratio}}
\left(\xi,\frac{\mu}{|xP_z|}\right)
&
C_{q/q}^{\mathrm{unpolar},\mathrm{ratio}}
\left(\xi,\frac{\mu}{|xP_z|}\right)
\end{pmatrix}
\begin{pmatrix}
yg(y,\mu)\\
y\Sigma(y,\mu)
\end{pmatrix},
\end{aligned}
\label{eq:matching-unpolar}
\end{equation}
and
\begin{equation}
\begin{aligned}
&\begin{pmatrix}
2\Delta a_3^g(\mu)\,x
\widetilde f_{g/p}^{\mathrm{helicity},\mathrm{ratio}}(x,P_z)\\
2\Delta a_1^\Sigma(\mu)\,x
\widetilde f_{q/p,+}^{\mathrm{helicity},\mathrm{ratio}}(x,P_z)
\end{pmatrix}
\\
&=
\int_{-1}^{1}\frac{dy}{|y|}
\begin{pmatrix}
C_{g/g}^{\mathrm{helicity},\mathrm{ratio}}
\left(\xi,\frac{\mu}{|xP_z|}\right)
&
C_{g/q}^{\mathrm{helicity},\mathrm{ratio}}
\left(\xi,\frac{\mu}{|xP_z|}\right)
\\[4pt]
C_{q/g}^{\mathrm{helicity},\mathrm{ratio}}
\left(\xi,\frac{\mu}{|xP_z|}\right)
&
C_{q/q}^{\mathrm{helicity},\mathrm{ratio}}
\left(\xi,\frac{\mu}{|xP_z|}\right)
\end{pmatrix}
\begin{pmatrix}
y\Delta g(y,\mu)\\
y\Delta\Sigma(y,\mu)
\end{pmatrix}.
\end{aligned}
\label{eq:matching-helicity}
\end{equation}
For gluon transversity, the matching relation reads
\begin{equation}
\begin{aligned}
&2a_2^{g,T}(\mu)\,x
\widetilde f_{g/p}^{\mathrm{trans}_i,\mathrm{ratio}}(x,P_z)
\\
&=
\int_{-1}^{1}\frac{dy}{|y|}
C_{g/g}^{\mathrm{trans}_i,\mathrm{ratio}}
\left(\xi,\frac{\mu}{|xP_z|}\right)
yg_T(y,\mu),
\qquad i=1,2,
\end{aligned}
\label{eq:matching-transversity}
\end{equation}
Here, $\xi=x/y$ and $\mu$ is the $\overline{\mathrm{MS}}$
factorization scale, and $g_T$ denotes the gluon transversity PDF.
The moments multiplying the quasi-PDFs restore the local
normalization divided out in Sec.~\ref{define}.
The moments must be evaluated at the same
factorization scale $\mu$ as the light-cone PDFs.

We calculate the gluon-row coefficients $C_{g/g}$ and $C_{g/q}$ in the next subsection. For the unpolarized $\gamma^t$ quark operator, the quark-row coefficients $C_{q/g}$ and $C_{q/q}$ are given in Sec.~\ref{sec:matching-rgr}. For the helicity $\gamma^z\gamma_5$ operator, the corresponding coefficients are given in the supplemental helicity notebook, using the results of Ref.~\cite{Yao:2022vtp}.

\subsection{One-Loop Matching Coefficients}
\begingroup
\setlength{\arraycolsep}{1.5pt}
\interdisplaylinepenalty=10000

We extract the one-loop matching coefficients in coordinate and momentum space using external gluon and quark states with the same momentum $P^\mu$. For the quark external state, we set $p_q^\mu=P^\mu$, or equivalently $x_q=1$, in the partonic results of Sec.~\ref{sec:partonic}.

In coordinate space, we match the spatial and light-cone partonic matrix elements at the same Ioffe time $\nu=zP\cdot n_z$. Using the Fourier definitions of Secs.~\ref{define} and~\ref{sec:partonic}, the one-loop matching relations read
\begin{eqnarray}
\int_{-\infty}^{\infty}dx\,e^{ix\nu}\,
x\widetilde f_{g/g}^{(1),X,\mathrm{ratio}}(x,P_z)
&=&
\int_0^1du\,
\mathcal C_{g/g}^{(1),X}(u,L_z)\,
\frac{e^{iu\nu}\pm e^{-iu\nu}}{2}
\nonumber\\
&&+
\int_0^1du\,\mathcal C_{g/g}^{(0),X}(u)
\int_{-1}^{1}dy\,e^{iuy\nu}\,y f_{g/g}^{(1),X}(y),
\\[2mm]
\int_{-\infty}^{\infty}dx\,e^{ix\nu}\,
x\widetilde f_{g/q}^{(1),X,\mathrm{ratio}}(x,P_z)
&=&
\int_0^1du\,
\mathcal C_{g/q}^{(1),X}(u,L_z)\,
\frac{e^{iu\nu}\pm e^{-iu\nu}}{2}
\nonumber\\
&&+
\int_0^1du\,\mathcal C_{g/g}^{(0),X}(u)
\int_{-1}^{1}dy\,e^{iuy\nu}\,y f_{g/q}^{(1),X}(y).
\end{eqnarray}
In the gluon-in-gluon relation, the upper sign applies to the unpolarized and transversity channels and the lower sign to helicity. In the gluon-in-quark relation, the two exponentials arise from the even and odd projections of the $y$-weighted singlet input for the unpolarized and helicity channels, respectively. The gluon-in-quark distributions use the common gluon-state reference defined in
Sec.~\ref{sec:partonic}.

The partonic coordinate-space kernels have the perturbative expansions
\begin{eqnarray}
\mathcal C_{g/g}^{X}(u,L_z)
&=&
\delta(1-u)
+\mathcal C_{g/g}^{(1),X}(u,L_z)
+O(\alpha_s^2),
\nonumber\\
\mathcal C_{g/q}^{X}(u,L_z)
&=&
\mathcal C_{g/q}^{(1),X}(u,L_z)
+O(\alpha_s^2).
\end{eqnarray}

In momentum space, the tree-level quark distribution is $f_{q/q}^{(0),X}(y)=\delta(1-y)$. The partonic matching relations read
\begin{eqnarray}
x\widetilde f_{g/g}^{(1),X,\mathrm{ratio}}
&=&
C_{g/g}^{(1),X}\otimes[yf_{g/g}^{(0),X}]
+
C_{g/g}^{(0),X}\otimes[yf_{g/g}^{(1),X}],
\\
x\widetilde f_{g/q}^{(1),X,\mathrm{ratio}}
&=&
C_{g/q}^{(1),X}\otimes[yf_{q/q}^{(0),X}]
+
C_{g/g}^{(0),X}\otimes[yf_{g/q}^{(1),X}],
\end{eqnarray}
where $X=\mathrm{unpolar},\mathrm{helicity},\mathrm{trans}_1,\mathrm{trans}_2$, and the convolution is defined by
\begin{eqnarray}
\bigl(C\otimes[yf]\bigr)(x)
&\equiv&
\int_{-1}^{1}\frac{dy}{|y|}
C\left(\xi,\frac{\mu}{|xP_z|}\right)
yf(y,\mu).
\end{eqnarray}
The light-cone contributions are ultraviolet-renormalized in $\overline{\mathrm{MS}}$.

For the full-range convolution above, we write the matching kernels as
\begin{eqnarray}
C^X_{g/g}\left(\xi,\frac{\mu}{|xP_z|}\right)
&=&
\frac12\left[\delta(1-\xi)\pm\delta(1+\xi)\right]
+C^{(1),X}_{g/g}\left(\xi,\frac{\mu}{|xP_z|}\right)+O(\alpha_s^2),
\nonumber\\
C^X_{g/q}\left(\xi,\frac{\mu}{|xP_z|}\right)
&=&
C^{(1),X}_{g/q}\left(\xi,\frac{\mu}{|xP_z|}\right)+O(\alpha_s^2).
\end{eqnarray}
The upper sign applies to the unpolarized and transversity channels, and the lower sign to helicity. The factor $1/2$ accounts for the positive- and negative-$y$ contributions in the gluon convolution. The reflected contribution to each diagonal one-loop kernel is supplied by the negative-$y$ part of the convolution. Here $C^{(1),X}_{g/a}$ includes the coupling and color factors. For the diagonal gluon kernels below, the momentum-space plus subtraction is performed at fixed input momentum $yP_z$ and fixed $\mu$, with $x=\xi y$ inside the subtraction integral.

The one-loop coefficients use the normalization conventions of Sec.~\ref{define} and the double ratio in Eq.~\eqref{eq:gluon-double-ratio}. Since the gluon-in-quark matrix elements vanish at tree level, the ratio conversion introduces no additional one-loop contribution in these channels. After subtracting the light-cone ultraviolet poles in $\overline{\mathrm{MS}}$, the common infrared poles cancel between the quasi and light-cone contributions.

\subsubsection{Unpolarized Channel}

\paragraph{Gluon-in-Gluon Channel.}

For the $tijt$ projection, the one-loop partonic matching coefficient in coordinate space is
\begin{eqnarray}
\mathcal C_{g/g}^{(1),\mathrm{unpolar}}(u,L_z)
&=&
\frac{\alpha_s C_A}{2\pi}
\Bigg[
-\frac{2(u^2-u+1)^2}{1-u}L_z
-\frac{4[1+\ln(1-u)]}{1-u}
\nonumber\\
&&
-4u^3+6u^2-6u+8
\Bigg]_{(1-u)+}.
\end{eqnarray}
The plus prescription is defined in Eq.~\eqref{eq:plus-coordinate}.
The corresponding one-loop matching coefficient in momentum space is
\begin{eqnarray}
C^{(1),\mathrm{unpolar}}_{g/g}\left(\xi,\frac{\mu}{|xP_z|}\right)
&=&
\frac{\alpha_s C_A}{2\pi}
\left[c^{\mathrm{unpolar}}_{g/g}\left(\xi,\frac{\mu}{|xP_z|}\right)\right]_{(1-\xi)+},
\end{eqnarray}
where
\begin{eqnarray}
c^{\mathrm{unpolar}}_{g/g}\left(\xi,\frac{\mu}{|xP_z|}\right)
&=&
\left\{
\begin{aligned}
&
\frac{2(\xi^2-\xi+1)^2}{\xi-1}\ln\frac{\xi-1}{\xi}
+\frac{12\xi^3-18\xi^2+28\xi-11}{6(\xi-1)},
&& \xi>1,
\\[3mm]
&
\frac{2(\xi^2-\xi+1)^2}{1-\xi}
\left(\ln\frac{4x^2P_z^2}{\mu^2}+\ln\frac{1-\xi}{\xi}\right)
\\
&
+\frac{13-8\xi-30\xi^2+32\xi^3-20\xi^4}{6(1-\xi)},
&& 0<\xi<1,
\\[3mm]
&
\frac{2(\xi^2-\xi+1)^2}{1-\xi}\ln\frac{1-\xi}{-\xi}
+\frac{12\xi^3-18\xi^2+28\xi-11}{6(1-\xi)},
&& \xi<0.
\end{aligned}
\right.\nonumber\\
\end{eqnarray}
The function $c^{\mathrm{unpolar}}_{g/g}(\xi,\frac{\mu}{|xP_z|})$ decays as $1/\xi^2$ at large $|\xi|$. The plus prescription is defined in Eq.~\eqref{eq:plus-momentum}.

\paragraph{Gluon-in-Quark Channel.}

For the $tijt$ projection, the one-loop gluon-in-quark matching coefficient in coordinate space is
\begin{eqnarray}
\mathcal C_{g/q}^{(1),\mathrm{unpolar}}(u,L_z)
&=&
\frac{\alpha_s C_F}{2\pi}
\left[
-(u^2-2u+2)L_z+3u^2-6u+4
\right].
\end{eqnarray}
The corresponding coefficient in momentum space is
\begin{eqnarray}
C^{(1),\mathrm{unpolar}}_{g/q}\left(\xi,\frac{\mu}{|xP_z|}\right)
&=&
\frac{\alpha_s C_F}{8\pi}
\left[
c^{\mathrm{unpolar}}_{g/q}\left(\xi,\frac{\mu}{|xP_z|}\right)
+
c^{\mathrm{unpolar}}_{g/q}\left(-\xi,\frac{\mu}{|xP_z|}\right)
\right],
\end{eqnarray}
where
\begin{eqnarray}
c^{\mathrm{unpolar}}_{g/q}\left(\xi,\frac{\mu}{|xP_z|}\right)
&=&
\left\{
\begin{aligned}
&
-2(\xi^2-2\xi+2)
\ln\frac{\xi-1}{\xi}
-2\xi+1,
&& \xi>1,
\\[2mm]
&
2(\xi^2-2\xi+2)
\left(\ln\frac{4x^2P_z^2}{\mu^2}+\ln\frac{1-\xi}{\xi}\right)
\\
&
~~~~~~ -2\xi+3,
&& 0<\xi<1,
\\[2mm]
&
2(\xi^2-2\xi+2)
\ln\frac{1-\xi}{-\xi}
+2\xi-1,
&& \xi<0.
\end{aligned}
\right.
\end{eqnarray}
The complete coefficient is even in $\xi$.

\subsubsection{Helicity Channel}

\paragraph{Gluon-in-Gluon Channel.}

For the $tijz$ projection, the one-loop partonic matching coefficient in coordinate space is
\begin{eqnarray}
\mathcal C_{g/g}^{(1),\mathrm{helicity}}(u,L_z)
&=&
\frac{\alpha_s C_A}{2\pi}\frac{1}{u}
\Bigg[
-\frac{2u^2(2u^2-3u+2)}{1-u}L_z
\nonumber\\
&&
-\frac{4u\ln(1-u)}{1-u}
-\frac{u^3(5-2u)}{1-u}
\Bigg]_{(1-u)+}.
\end{eqnarray}
The weighted plus prescription is defined in
Eq.~\eqref{eq:plus-helicity}.
The corresponding one-loop matching coefficient in momentum space is
\begin{eqnarray}
C^{(1),\mathrm{helicity}}_{g/g}\left(\xi,\frac{\mu}{|xP_z|}\right)
&=&
\frac{\alpha_s C_A}{2\pi}\,
\frac{1}{\xi}
\left[
\xi\,c^{\mathrm{helicity}}_{g/g}\left(\xi,\frac{\mu}{|xP_z|}\right)
\right]_{(1-\xi)+},
\end{eqnarray}
where
\begin{eqnarray}
c^{\mathrm{helicity}}_{g/g}\left(\xi,\frac{\mu}{|xP_z|}\right)
&=&
\left\{
\begin{aligned}
&
\frac{1}{3(\xi-1)}
\Bigg[
6\xi(2\xi^2-3\xi+2)\ln\frac{\xi-1}{\xi}
+12\xi^2-12\xi+10
\Bigg],
&& \xi>1,
\\[2mm]
&
\frac{1}{3(1-\xi)}
\Bigg[
6\xi(2\xi^2-3\xi+2)
\left(\ln\frac{4x^2P_z^2}{\mu^2}+\ln\frac{1-\xi}{\xi}\right)
\\
&\hspace{25mm}
-30\xi^3+45\xi^2-24\xi+10
\Bigg],
&& 0<\xi<1,
\\[2mm]
&
\frac{1}{3(1-\xi)}
\Bigg[
6\xi(2\xi^2-3\xi+2)\ln\frac{1-\xi}{-\xi}
+12\xi^2-12\xi+10
\Bigg],
&& \xi<0.
\end{aligned}
\right.
\end{eqnarray}
The weighted plus prescription is defined in Eq.~\eqref{eq:plus-helicity}.

\paragraph{Gluon-in-Quark Channel.}

For the $tijz$ projection, the coordinate-space gluon-in-quark matching coefficient corresponding to Eq.~\eqref{eq:ope-helicity-gq} is
\begin{eqnarray}
\mathcal C_{g/q}^{(1),\mathrm{helicity}}(u,L_z)
&=&
\frac{\alpha_s C_F}{2\pi}
\left[
-u(2-u)L_z-2(1-u)
\right].
\end{eqnarray}
The corresponding gluon-in-quark coefficient in momentum space is
\begin{eqnarray}
C^{(1),\mathrm{helicity}}_{g/q}\left(\xi,\frac{\mu}{|xP_z|}\right)
&=&
\frac{\alpha_s C_F}{8\pi}
\left[
c^{\mathrm{helicity}}_{g/q}\left(\xi,\frac{\mu}{|xP_z|}\right)
-
c^{\mathrm{helicity}}_{g/q}\left(-\xi,\frac{\mu}{|xP_z|}\right)
\right],
\end{eqnarray}
where
\begin{equation}
\begin{aligned}
c^{\mathrm{helicity}}_{g/q}\left(\xi,\frac{\mu}{|xP_z|}\right)
=\left\{
\begin{aligned}
&2\xi(\xi-2)\ln\frac{\xi-1}{\xi}+2\xi-1,
&& \xi>1,
\\[2mm]
&\begin{aligned}
&2\xi(2-\xi)
\left(\ln\frac{4x^2P_z^2}{\mu^2}+\ln\frac{1-\xi}{\xi}\right)
\\[1mm]
&\quad+6\xi^2-6\xi+1,
\end{aligned}
&& 0<\xi<1,
\\[2mm]
&2\xi(2-\xi)\ln\frac{1-\xi}{-\xi}+1-2\xi,
&& \xi<0.
\end{aligned}
\right.
\end{aligned}
\end{equation}
The complete coefficient is odd in $\xi$.

\subsubsection{Transversity Channel}

\paragraph{Gluon-in-Gluon Channel.}

For the $tijt$ and $tijz$ projections, denoted by $\mathrm{trans}_1$ and $\mathrm{trans}_2$, respectively, the one-loop matching coefficients in coordinate space are
\begin{eqnarray}
\mathcal C_{g/g}^{(1),\mathrm{trans}_1}(u,L_z)
&=&
\frac{\alpha_s C_A}{2\pi}
\left[
-\frac{2u^2}{1-u}L_z
-\frac{4[1+\ln(1-u)]}{1-u}
+\frac{14}{3}-\frac{2u^3}{3}
\right]_{(1-u)+},
\\[2mm]
\mathcal C_{g/g}^{(1),\mathrm{trans}_2}(u,L_z)
&=&
\frac{\alpha_s C_A}{2\pi}
\left[
-\frac{2u^2}{1-u}L_z
-\frac{3+4\ln(1-u)}{1-u}
+5-u
\right]_{(1-u)+}.
\end{eqnarray}
The corresponding one-loop matching coefficients in momentum space are
\begin{eqnarray}
C^{(1),\mathrm{trans}_i}_{g/g}\left(\xi,\frac{\mu}{|xP_z|}\right)
&=&
\frac{\alpha_s C_A}{2\pi}
\left[
c^{\mathrm{trans}_i}_{g/g}\left(\xi,\frac{\mu}{|xP_z|}\right)
\right]_{(1-\xi)+},
\qquad i=1,2,
\end{eqnarray}
where
\begin{eqnarray}
c^{\mathrm{trans}_1}_{g/g}
\left(\xi,\frac{\mu}{|xP_z|}\right)
&=&
\left\{
\begin{aligned}
&
\frac{2\xi^2}{\xi-1}\ln\frac{\xi-1}{\xi}
+\frac{2\xi+1}{\xi-1},
&& \xi>1,
\\[3mm]
&
\begin{aligned}
&\frac{2\xi^2}{1-\xi}
 \left(\ln\frac{4x^2P_z^2}{\mu^2}+\ln\frac{1-\xi}{\xi}\right)
\\[1mm]
&\quad+
 \frac{2\xi^4-2\xi^3-12\xi^2+4\xi+5}{3(1-\xi)},
\end{aligned}
&& 0<\xi<1,
\\[3mm]
&
\frac{2\xi^2}{1-\xi}\ln\frac{1-\xi}{-\xi}
+\frac{2\xi+1}{1-\xi},
&& \xi<0.
\end{aligned}
\right.
\end{eqnarray}
and
\begin{eqnarray}
c^{\mathrm{trans}_2}_{g/g}
\left(\xi,\frac{\mu}{|xP_z|}\right)
&=&
\left\{
\begin{aligned}
&
\begin{aligned}
&\frac{2\xi^2}{1-\xi}
 \left(\ln\frac{4x^2P_z^2}{\mu^2}+\ln\frac{1-\xi}{\xi}\right)+3(1+\xi),
\end{aligned}
&& 0<\xi<1,
\\[3mm]
&
c^{\mathrm{trans}_1}_{g/g}
\left(\xi,\frac{\mu}{|xP_z|}\right),
&& \xi<0\ \text{or}\ \xi>1.
\end{aligned}
\right.
\end{eqnarray}
The plus prescription is defined in Eq.~\eqref{eq:plus-momentum}. Both kernels decrease as $1/\xi^2$ at large $|\xi|$.

\paragraph{Gluon-in-Quark Channel.}

For both symmetric-traceless transverse projections, the quark-state matrix element vanishes at one loop. The gluon-in-quark matching coefficients in coordinate and momentum space therefore satisfy
\begin{eqnarray}
\mathcal C_{g/q}^{(1),\mathrm{trans}_i}(u,L_z)
&=& 0,
\\
C_{g/q}^{(1),\mathrm{trans}_i}
\left(\xi,\frac{\mu}{|xP_z|}\right)
&=& 0,
\end{eqnarray}
for $i=1,2$.

\endgroup

\subsubsection{Quark-Singlet Contributions to the Gluon Double Ratio}
\label{sec:matching-hadronic-gg}

In the ratio scheme, the gluon-in-gluon matching coefficients
receive additional contributions involving the moments of the
quark singlet PDFs due to quark--gluon mixing in the denominator
of the ratio~\cite{Chen:2024jkb}. These contributions can be understood
from the leading-twist OPE. Expanding the coordinate-space matrix elements obtained in
Sec.~\ref{sec:partonic} and neglecting higher-twist contributions,
we obtain the following OPEs for the reduced double ratios
\begin{align}
 \widetilde R_{g,\mathrm{LT}}^{\mathrm{unpolar}}(z,P_z)
 &=
 \sum_{n=0,2,\ldots}
 \frac{(-1)^{n/2}\nu^n}{n!}
 \frac{
 C_{n,g/g}^{\mathrm{unpolar}}(\mu^2z^2)\,a_{n+2}^g(\mu)+
 C_{n,g/q}^{\mathrm{unpolar}}(\mu^2z^2)\,a_{n+2}^\Sigma(\mu)
 }{
 C_{0,g/g}^{\mathrm{unpolar}}(\mu^2z^2)\,a_2^g(\mu)+
 C_{0,g/q}^{\mathrm{unpolar}}(\mu^2z^2)\,a_2^\Sigma(\mu)
 },
 \label{eq:ratio-ope-unpolar}
 \\
 \widetilde R_{g,\mathrm{LT}}^{\mathrm{helicity}}(z,P_z)
 &=
 \sum_{n=1,3,\ldots}
 \frac{(-1)^{(n-1)/2}\nu^{n-1}}{n!}
 \frac{
 C_{n,g/g}^{\mathrm{helicity}}(\mu^2z^2)\,\Delta a_{n+2}^g(\mu)+
 C_{n,g/q}^{\mathrm{helicity}}(\mu^2z^2)\,\Delta a_{n+2}^\Sigma(\mu)
 }{
 C_{1,g/g}^{\mathrm{helicity}}(\mu^2z^2)\,\Delta a_3^g(\mu)+
 C_{1,g/q}^{\mathrm{helicity}}(\mu^2z^2)\,\Delta a_3^\Sigma(\mu)
 }.
 \label{eq:ratio-ope-helicity}
\end{align}
The Wilson coefficients for the unpolarized
$tijt$ projection are
\begin{align}
 C_{n,g/g}^{\mathrm{unpolar}}(\mu^2z^2)
 &=1+\frac{\alpha_s(\mu)C_A}{2\pi}
 \Bigg[
 \left(
 2H_n-1+\frac{4}{n+2}
 -\frac{2}{n+3}+\frac{2}{n+4}
 \right)L_z
 \nonumber\\
 &\qquad
 -2\left(H_n^2+H_n^{(2)}\right)
 +4H_n-2
 +\frac{8}{n+1}-\frac{6}{n+2}
 +\frac{6}{n+3}-\frac{4}{n+4}
 \Bigg]
 +\mathcal O(\alpha_s^2),
 \label{eq:ope-unpolar-gg}
 \\
 C_{n,g/q}^{\mathrm{unpolar}}(\mu^2z^2)
 &=\frac{\alpha_s(\mu)C_F}{2\pi}
 \frac{(n^2+5n+8)(1-L_z)+4}
 {(n+1)(n+2)(n+3)}
 +\mathcal O(\alpha_s^2).
 \label{eq:ope-unpolar-gq}
\end{align}
For the helicity $tijz$ projection, the corresponding
leading-twist Wilson coefficients read
\begin{align}
 C_{n,g/g}^{\mathrm{helicity}}(\mu^2z^2)
 &=1+\frac{\alpha_s(\mu)C_A}{2\pi}
 \Bigg[
 \left(
 2H_n-\frac12+\frac{2}{n+1}
 -\frac{2}{n+2}+\frac{4}{n+3}
 \right)L_z
 \nonumber\\
 &\qquad
 -2\left(H_n^2+H_n^{(2)}\right)
 +3H_n-\frac32
 +\frac{3}{n+1}+\frac{3}{n+2}
 -\frac{2}{n+3}
 \Bigg]
 +\mathcal O(\alpha_s^2),
 \label{eq:ope-helicity-gg}
 \\
 C_{n,g/q}^{\mathrm{helicity}}(\mu^2z^2)
 &=-\frac{\alpha_s(\mu)C_F}{2\pi}
 \left[
 \frac{n+4}{(n+2)(n+3)}L_z
 +\frac{2}{(n+1)(n+2)}
 \right]
 +\mathcal O(\alpha_s^2),
 \label{eq:ope-helicity-gq}
\end{align}
where
$H_n^{(k)}=\sum_{j=1}^n j^{-k}$,
$H_n=H_n^{(1)}$, and
$L_z=\ln(\mu^2z^2e^{2\gamma_E}/4)$.

Expanding the denominators of
Eqs.~\eqref{eq:ratio-ope-unpolar}
and~\eqref{eq:ratio-ope-helicity} to one loop gives
the Wilson coefficients in the ratio scheme,
\begin{align}
 C_{n,g/g}^{\mathrm{unpolar},\mathrm{ratio}}(\mu^2z^2)
 &=
 C_{n,g/g}^{\mathrm{unpolar}}(\mu^2z^2)
 -\left(C_{0,g/g}^{\mathrm{unpolar}}(\mu^2z^2)-1\right)
 -C_{0,g/q}^{\mathrm{unpolar}}(\mu^2z^2)
 \frac{a_2^\Sigma(\mu)}{a_2^g(\mu)}
 +\mathcal O(\alpha_s^2),
 \\
 C_{n,g/g}^{\mathrm{helicity},\mathrm{ratio}}(\mu^2z^2)
 &=
 C_{n,g/g}^{\mathrm{helicity}}(\mu^2z^2)
 -\left(C_{1,g/g}^{\mathrm{helicity}}(\mu^2z^2)-1\right) -C_{1,g/q}^{\mathrm{helicity}}(\mu^2z^2)
 \frac{\Delta a_3^\Sigma(\mu)}{\Delta a_3^g(\mu)}
 +\mathcal O(\alpha_s^2),
 \\
 C_{n,g/q}^{X,\mathrm{ratio}}(\mu^2z^2)
 &=C_{n,g/q}^{X}(\mu^2z^2)
 +\mathcal O(\alpha_s^2).
 \label{eq:ratio-ope-expanded}
\end{align}
The diagonal subtractions $C_{0,g/g}^{\mathrm{unpolar}}(\mu^2z^2)-1$ and
$C_{1,g/g}^{\mathrm{helicity}}(\mu^2z^2)-1$ are already incorporated into
the plus prescriptions of the partonic matching coefficients
derived above. The additional moment-dependent contributions
to the gluon-in-gluon Wilson coefficients are therefore
\begin{align}
 \delta C_{n,g/g}^{\mathrm{unpolar}}(\mu^2z^2)
 &=
 -C_{0,g/q}^{\mathrm{unpolar}}(\mu^2z^2)
 \frac{a_2^\Sigma(\mu)}{a_2^g(\mu)}
 \nonumber\\
 &=
 -\frac{\alpha_s(\mu)C_F}{2\pi}
 \frac{a_2^\Sigma(\mu)}{a_2^g(\mu)}
 \left(2-\frac43L_z\right)
 +\mathcal O(\alpha_s^2),
 \\
 \delta C_{n,g/g}^{\mathrm{helicity}}(\mu^2z^2)
 &=
 -C_{1,g/q}^{\mathrm{helicity}}(\mu^2z^2)
 \frac{\Delta a_3^\Sigma(\mu)}{\Delta a_3^g(\mu)}
 \nonumber\\
 &=
 \frac{\alpha_s(\mu)C_F}{2\pi}
 \frac{\Delta a_3^\Sigma(\mu)}{12\Delta a_3^g(\mu)}
 (5L_z+4)
 +\mathcal O(\alpha_s^2).
 \label{eq:hadronic-gg-shift}
\end{align}
Since the gluon-in-quark Wilson coefficients start at
$\mathcal O(\alpha_s)$, the expansion of the denominator
modifies only the gluon-in-gluon channel at one loop.

The shifts in Eq.~\eqref{eq:hadronic-gg-shift} are independent of the moment index $n$. They therefore enter the coordinate-space matching kernels as endpoint terms,
\begin{eqnarray}
\delta\mathcal C_{g/g}^{(1),\mathrm{unpolar}}(u,L_z)
&=&
-\frac{\alpha_s C_F}{2\pi}
\frac{a_2^\Sigma(\mu)}{a_2^g(\mu)}
\left(2-\frac{4}{3}L_z\right)\delta(1-u),
\\[2mm]
\delta\mathcal C_{g/g}^{(1),\mathrm{helicity}}(u,L_z)
&=&
\frac{\alpha_s C_F}{2\pi}
\frac{\Delta a_3^\Sigma(\mu)}{12\Delta a_3^g(\mu)}
(5L_z+4)\delta(1-u).
\end{eqnarray}
For these two projections, the diagonal kernels entering Eqs.~\eqref{eq:coord-matching-unpolar} and~\eqref{eq:coord-matching-helicity} are thus
\begin{eqnarray}
\mathcal C_{g/g}^{X,\mathrm{ratio}}(u,L_z)
&=&
\delta(1-u)
+\mathcal C_{g/g}^{(1),X}(u,L_z)
+\delta\mathcal C_{g/g}^{(1),X}(u,L_z)
+\mathcal O(\alpha_s^2).
\end{eqnarray}
Fourier transformation gives the additional contributions to the momentum-space matching coefficients,
\begingroup
\interdisplaylinepenalty=10000
\begin{align}
 \delta C_{g/g}^{(1),\mathrm{unpolar}}
 \left(\xi,\frac{\mu}{|xP_z|}\right)
 &=
 -\frac{\alpha_s(\mu)C_F}{2\pi}
 \frac{a_2^\Sigma(\mu)}{a_2^g(\mu)}
 \Bigg[
 \left(
 2-\frac43\ln\frac{\mu^2}{4x^2P_z^2}
 \right)\delta(1-\xi)
+\frac43\operatorname{Pf}\frac{1}{|1-\xi|}
 \Bigg],
 \label{eq:hadronic-gg-fourier-unpolar}
 \\
 \delta C_{g/g}^{(1),\mathrm{helicity}}
 \left(\xi,\frac{\mu}{|xP_z|}\right)
 &=
 \frac{\alpha_s(\mu)C_F}{2\pi}
 \frac{\Delta a_3^\Sigma(\mu)}{12\Delta a_3^g(\mu)}
 \Bigg[
 \left(
 4+5\ln\frac{\mu^2}{4x^2P_z^2}
 \right)\delta(1-\xi)
-5\operatorname{Pf}\frac{1}{|1-\xi|}
 \Bigg],
 \label{eq:hadronic-gg-fourier}
\end{align}
\endgroup
where $\operatorname{Pf}$ denotes the
Hadamard finite part, defined by
\begin{equation}
 \int_{\mathbb R}d\xi\,
 \phi(\xi)\operatorname{Pf}\frac{1}{|1-\xi|}
 =
 \lim_{\epsilon\to0^+}
 \left[
 \int_{|1-\xi|>\epsilon}
 d\xi\,\frac{\phi(\xi)}{|1-\xi|}
 +2\ln\epsilon\,\phi(1)
 \right].
\end{equation}
The complete gluon-in-gluon matching
coefficients entering Sec.~\ref{sec:matching-lamet} are
thus given by
\begin{equation}
\begin{aligned}
 C_{g/g}^{X,\mathrm{ratio}}
 \left(\xi,\frac{\mu}{|xP_z|}\right)
 &=
 C_{g/g}^{(0),X}\left(\xi,\frac{\mu}{|xP_z|}\right)
 +C_{g/g}^{(1),X}\left(\xi,\frac{\mu}{|xP_z|}\right)
 \\
 &\quad
 +\delta C_{g/g}^{(1),X}\left(\xi,\frac{\mu}{|xP_z|}\right)
 +\mathcal O(\alpha_s^2).
\end{aligned}
\end{equation}

\subsection{Matching in the Hybrid Scheme}
\label{sec:matching-hybrid}

The matching coefficients obtained above can be extended to the hybrid scheme~\cite{JiHybrid2021,Chen:2024jkb}, where the ratio prescription is applied at short distances $|z|\leq z_s$. At larger distances, the reference matrix element is fixed at the switching point $z_s$, and the Wilson-line mass divergence is subtracted separately. The switching point $z_s$ is chosen in the perturbative region.

In dimensional regularization, with a vanishing Wilson-line mass counterterm, the conversion to the hybrid scheme follows directly from the leading-twist OPE of the double ratios. Expanding the ratio of the reference factors at $z$ and $z_s$ to one loop, the finite terms cancel, leaving only the difference of the logarithmic terms. We therefore obtain
\begin{equation}
\begin{aligned}
 \widetilde R_{g/p}^{X,\mathrm{hybrid}}(z,P_z)
 &=
 \widetilde R_{g/p}^{X,\mathrm{ratio}}(z,P_z)
 \left[
 1+\frac{\alpha_s(\mu)}{2\pi}
 B_g^X\ln\frac{z^2}{z_s^2}
 \theta(|z|-z_s)
 \right]
 +\mathcal O(\alpha_s^2).
\end{aligned}
\label{eq:hybrid-conversion}
\end{equation}

For all operator projections and combinations considered in this work, the logarithmic coefficients $B_g^X$ can be expressed in terms of the number $N_z$ of longitudinal spatial indices carried by the two field-strength tensors. Using the results of Sec.~\ref{sec:matching-hadronic-gg} and Appendix~\ref{app:additional-matching}, we find
\begin{align}
 B_g^{\mathrm{unpolar}}
 &=
 C_A\left(\frac56+\frac{N_z}{2}\right)
 -\frac43 C_F
 \frac{a_2^\Sigma(\mu)}{a_2^g(\mu)},
 \label{eq:hybrid-B-unpolar}
 \\
 B_g^{\mathrm{helicity}}
 &=
 C_A\left(\frac73+\frac{N_z}{2}\right)
 -\frac5{12}C_F
 \frac{\Delta a_3^\Sigma(\mu)}
      {\Delta a_3^g(\mu)},
 \label{eq:hybrid-B-helicity}
 \\
 B_g^{\mathrm{trans}}
 &=
 C_A\left(2+\frac{N_z}{2}\right).
 \label{eq:hybrid-B-trans}
\end{align}
Here $N_z=0,1,2$ for the $tijt$, $tijz$, and $zijz$ projections, respectively. The unpolarized combination $tijt+\perp ij\perp$ has $N_z=0$, while both helicity combinations $tijz-ijtz$ and $zijt+ijtz$ have $N_z=1$. Each additional longitudinal spatial index contributes $C_A/2$ to $B_g^X$ in all three polarization channels. The terms proportional to the quark-singlet moments originate from the hadronic double-ratio denominators in Eqs.~\eqref{eq:ratio-ope-unpolar} and~\eqref{eq:ratio-ope-helicity}.

The coordinate-space matching coefficients in the hybrid scheme are thus given by
\begin{align}
 \mathcal C_{g/g}^{X,\mathrm{hybrid}}
 (u,\mu^2z^2,z_s)
 &=
 \mathcal C_{g/g}^{X,\mathrm{ratio}}
 (u,\mu^2z^2)
 \nonumber\\
 &\quad+
 \frac{\alpha_s(\mu)}{2\pi}
 B_g^X
 \ln\frac{z^2}{z_s^2}
 \theta(|z|-z_s)\delta(1-u)
 +\mathcal O(\alpha_s^2),
 \label{eq:hybrid-coordinate-gg}
 \\
 \mathcal C_{g/q}^{X,\mathrm{hybrid}}
 (u,\mu^2z^2,z_s)
 &=
 \mathcal C_{g/q}^{X,\mathrm{ratio}}
 (u,\mu^2z^2)
 +\mathcal O(\alpha_s^2).
 \label{eq:hybrid-coordinate-gq}
\end{align}

Using the Fourier transform
\begin{equation}
\begin{aligned}
 &\int_{-\infty}^{\infty}
 \frac{d\lambda}{2\pi}\,
 e^{i(1-\xi)\lambda}
 \ln\frac{\lambda^2}{y^2P_z^2z_s^2}
 \theta(|\lambda|-|yP_z|z_s)
 \\
 &\qquad=
 -\left[
 \frac{1}{|1-\xi|}
 -
 \frac{2\operatorname{Si}
 \big((1-\xi)|yP_z|z_s\big)}
 {\pi(1-\xi)}
 \right]_{(1-\xi)+},
\end{aligned}
\label{eq:hybrid-fourier}
\end{equation}
where $\operatorname{Si}(x)=\int_0^x dt\,\sin(t)/t$, we obtain the following conversion for the full singlet matching matrix in the unpolarized and helicity channels,
\begin{equation}
\begin{aligned}
 &
 \begin{pmatrix}
 C_{g/g}^{X,\mathrm{hybrid}} &
 C_{g/q}^{X,\mathrm{hybrid}} \\
 C_{q/g}^{X,\mathrm{hybrid}} &
 C_{q/q}^{X,\mathrm{hybrid}}
 \end{pmatrix}
 =
 \begin{pmatrix}
 C_{g/g}^{X,\mathrm{ratio}} &
 C_{g/q}^{X,\mathrm{ratio}} \\
 C_{q/g}^{X,\mathrm{ratio}} &
 C_{q/q}^{X,\mathrm{ratio}}
 \end{pmatrix}
 \\
 &\quad-
 \frac{\alpha_s(\mu)}{2\pi}
 \begin{pmatrix}
 B_g^X & 0 \\
 0 & \dfrac32 C_F\,\xi
 \end{pmatrix}
 \left[
 \frac{1}{|1-\xi|}
 -
 \frac{2\operatorname{Si}
 \big((1-\xi)|yP_z|z_s\big)}
 {\pi(1-\xi)}
 \right]_{(1-\xi)+}
 +\mathcal O(\alpha_s^2).
\end{aligned}
\label{eq:hybrid-momentum-singlet}
\end{equation}
The arguments of the hybrid and ratio matching coefficients are $(\xi,\mu/|xP_z|,|yP_z|z_s)$ and $(\xi,\mu/|xP_z|)$, respectively. The plus prescription is defined in Eq.~\eqref{eq:plus-momentum} at fixed $yP_z$ and $z_s$. The factor of $\xi$ in the quark diagonal entry follows from the momentum-weighted quark distributions in our matching relations. Since the off-diagonal coefficients vanish at tree level, they remain unchanged at one loop.

For gluon transversity, the matching reduces to the gluon diagonal entry of Eq.~\eqref{eq:hybrid-momentum-singlet}, with $B_g^X$ given by Eq.~\eqref{eq:hybrid-B-trans}.

\subsection{RG Resummation for Gluon and Flavor-Singlet Quark Matching}
\label{sec:matching-rgr}

The renormalization-group resummation procedure applies to both the ratio and hybrid schemes. For definiteness, we present the formulation in the ratio scheme below. The corresponding hybrid results follow by replacing the quasi-distributions and matching coefficients with their hybrid counterparts, keeping the switching distance $z_s$ fixed. The evolution of the light-cone PDFs is independent of this choice of quasi-distribution renormalization scheme. In LaMET matching, the one-loop matching kernels contain logarithms which can spoil the convergence of the perturbative expansion. The RGR method developed for isovector quasi-PDF matching~\cite{Su:2022fiu} can be extended to the coupled gluon and quark-singlet channels for both unpolarized and helicity PDFs.

Taking unpolarized PDFs as an example, the inverse matching at a fixed factorization scale $\mu$ gives
\begin{equation}
\begin{aligned}
&\begin{pmatrix}
xg(x,\mu)\\
x\Sigma(x,\mu)
\end{pmatrix}
=
\int_{-\infty}^{\infty}\frac{\mathrm d y}{|y|}
\begin{pmatrix}
2a_2^g(\mu)(C^{-1})_{g/g}^{\mathrm{ratio}}
\left(\xi,\frac{\mu}{|xP_z|}\right)
&
2a_1^{\rm val}(C^{-1})_{g/q}^{\mathrm{ratio}}
\left(\xi,\frac{\mu}{|xP_z|}\right)
\\[4pt]
2a_2^g(\mu)(C^{-1})_{q/g}^{\mathrm{ratio}}
\left(\xi,\frac{\mu}{|xP_z|}\right)
&
2a_1^{\rm val}(C^{-1})_{q/q}^{\mathrm{ratio}}
\left(\xi,\frac{\mu}{|xP_z|}\right)
\end{pmatrix}
\\
&\quad\times
\begin{pmatrix}
y\widetilde f_{g/p}^{\mathrm{unpolar},\mathrm{ratio}}(y,P_z)\\
y\widetilde f_{q/p,-}^{\mathrm{unpolar},\mathrm{ratio}}(y,P_z)
\end{pmatrix},
\end{aligned}
\label{eq:singlet-rgr-inverse}
\end{equation}
where 
\begin{equation}
 (C^{-1})_{i/j}^{\mathrm{ratio}}
 \left(\xi,\frac{\mu}{|xP_z|}\right)
 =
 \delta_{ij}\delta(1-\xi)
 -C_{i/j}^{(1),\mathrm{ratio}}
 \left(\xi,\frac{\mu}{|xP_z|}\right)
 +\mathcal O(\alpha_s^2).
\end{equation}
Here, the one-loop matching coefficient in the gluon-in-gluon channel includes the additional moment-dependent contribution arising from the denominator of the double ratio, as given in Eq.~\eqref{eq:hadronic-gg-fourier-unpolar}.

For the unpolarized $\gamma^t$ quark operator, the two entries in the quark row are~\cite{Yao:2022vtp,Su:2022fiu}
\begin{equation}
\begin{aligned}
&C_{q/q}^{(1),\mathrm{ratio}}\!\left(\xi,\frac{\mu}{|xP_z|}\right)\\
&=\frac{\alpha_s C_F}{2\pi}\,\xi
\left[
\begin{cases}
-\dfrac{1+\xi^2}{1-\xi}\ln\dfrac{\xi-1}{\xi}
 +1+\dfrac{3}{2(\xi-1)}, & \xi>1,\\[2mm]
 \dfrac{1+\xi^2}{1-\xi}\ln\dfrac{4x^2P_z^2(1-\xi)}{\mu^2\xi}
 +\xi+2-\dfrac{1}{2(1-\xi)}, & 0<\xi<1,\\[2mm]
 \dfrac{1+\xi^2}{1-\xi}\ln\dfrac{1-\xi}{-\xi}
 -1+\dfrac{3}{2(1-\xi)}, & \xi<0,
\end{cases}
\right]_{(1-\xi)+}.
\end{aligned}
\end{equation}
\begin{equation}
\begin{aligned}
&C_{q/g}^{(1),\mathrm{ratio}}\!\left(\xi,\frac{\mu}{|xP_z|}\right)\\
&=\frac{\alpha_s}{2\pi}\,2n_f T_F\,\xi
\begin{cases}
 -[\xi^2+(1-\xi)^2]\ln\dfrac{\xi-1}{\xi}-2\xi+1, & \xi>1,\\[2mm]
 [\xi^2+(1-\xi)^2]\ln\dfrac{4x^2P_z^2(1-\xi)}{\mu^2\xi}
 -6\xi^2+6\xi-1, & 0<\xi<1,\\[2mm]
 [\xi^2+(1-\xi)^2]\ln\dfrac{1-\xi}{-\xi}+2\xi-1, & \xi<0 .
\end{cases}
\end{aligned}
\end{equation}
The plus prescription in $C_{q/q}^{(1),\mathrm{ratio}}$ is applied at fixed input momentum $yP_z$ and fixed $\mu$, with $x=\xi y$ inside the subtraction integral.

At leading order, the unpolarized gluon and quark-singlet PDFs obey
the coupled DGLAP equation~\cite{Altarelli:1977zs}
\begin{equation}
 \frac{\partial}{\partial\ln\mu^2}
 \begin{pmatrix}
  xg(x,\mu)\\
  x\Sigma(x,\mu)
 \end{pmatrix}
 =\frac{\alpha_s(\mu)}{2\pi}
 \int_x^1\frac{\mathrm d y}{y}\,\xi
 \begin{pmatrix}
  P_{gg}(\xi) & P_{gq}(\xi)\\
  2n_f P_{qg}(\xi) & P_{qq}(\xi)
 \end{pmatrix}
 \begin{pmatrix}
  yg(y,\mu)\\
  y\Sigma(y,\mu)
 \end{pmatrix}.
 \label{eq:singlet-rgr-dglap}
\end{equation}
Here $n_f$ is the number of active flavors. The LO splitting functions are
\begin{align}
 P_{gg}(\xi)&=2C_A\left[
    \xi\left[\frac{1}{1-\xi}\right]_+
    +\frac{1-\xi}{\xi}+\xi(1-\xi)\right]
    +\frac{11C_A-4T_F n_f}{6}\,\delta(1-\xi),\nonumber\\
 P_{gq}(\xi)&=C_F\,\frac{1+(1-\xi)^2}{\xi},\nonumber\\
 P_{qg}(\xi)&=T_F\big[\xi^2+(1-\xi)^2\big],\nonumber\\
 P_{qq}(\xi)&=C_F\left[
    (1+\xi^2)\left[\frac{1}{1-\xi}\right]_+
    +\frac32\,\delta(1-\xi)\right].
 \label{eq:singlet-rgr-lo-kernels}
\end{align}
A similar evolution equation holds for helicity PDFs with the
corresponding polarized splitting functions~\cite{Altarelli:1977zs}.
Gluon transversity evolves autonomously~\cite{Hoodbhoy:1998vm}.

The matching in Eq.~\eqref{eq:singlet-rgr-inverse}
is performed at the natural scale $\mu_x=2x|P_z|$.
The matching kernels, the coupling $\alpha_s$, and the
scale-dependent reference moments must all be evaluated
at the same scale $\mu_x$. The resulting PDFs $g(x,\mu_x)$
and $\Sigma(x,\mu_x)$ serve as the boundary conditions
for the subsequent RG evolution.

Since DGLAP evolution at $x$ involves only PDFs at $y\geq x$,
the evolution operator is block upper triangular on an ordered
$x$ grid. The RG evolution can thus be carried out recursively
from large to small $x$. Consider a discrete grid
$x_1<\cdots<x_N=1$ with $\mu_{x_i}=2x_i|P_z|$.
We use the following recursion.

\begin{enumerate}
 \item Start from the inverse matching results at the largest
 momentum fraction $x_N$.

  \item Suppose that the RG-resummed PDFs
 $g^{\mathrm{RGR}}(x,\mu_{x_i})$ and
 $\Sigma^{\mathrm{RGR}}(x,\mu_{x_i})$
 are known for $x\in[x_i,1]$.
 Evolve them to $g^{\mathrm{RGR}}(x,\mu_{x_{i-1}})$
 and $\Sigma^{\mathrm{RGR}}(x,\mu_{x_{i-1}})$
 using the coupled DGLAP equations.

 \item Extend the interval to $x\in[x_{i-1},1]$ by including
 the matching results at $x_{i-1}$,
 \begin{align}
  g^{\mathrm{RGR}}(x_{i-1},\mu_{x_{i-1}})
  &=g(x_{i-1},\mu_{x_{i-1}}),\\
  \Sigma^{\mathrm{RGR}}(x_{i-1},\mu_{x_{i-1}})
  &=\Sigma(x_{i-1},\mu_{x_{i-1}}).
 \end{align}
 
 \item Repeat steps 2 and 3 until the next matching scale
 falls below the perturbative region.

\item Finally, evolve both PDFs over the resulting $x$ interval
to a common scale, e.g., $\mu=2\,\mathrm{GeV}$,
yielding $g^{\mathrm{RGR}}(x,2\,\mathrm{GeV})$ and
$\Sigma^{\mathrm{RGR}}(x,2\,\mathrm{GeV})$.
\end{enumerate}

Two supplemental Jupyter notebooks implement this procedure for the unpolarized and helicity singlet distributions, respectively. Each uses synthetic quasi-PDF inputs to illustrate fixed-scale one-loop matching and renormalization-group-improved matching with coupled quark--gluon evolution.
\section{Conclusion}
\label{SEC:Conclusion}

We have performed a unified analysis of gluon distributions in LaMET by retaining the fully open Lorentz-index structure of the gluon operators. Through appropriate tensor projections, we derive the NLO matching kernels for the unpolarized, helicity, and transversity gluon distributions for the various operator choices considered in this work. The Lorentz decomposition further identifies the additional invariant amplitudes entering different projections and clarifies their cancellation in suitable operator combinations. Our independent calculations in coordinate and momentum space agree upon Fourier transformation.

We have obtained the matching kernels in both the ratio and hybrid schemes. In particular, we find a universal pattern in the one-loop conversion between the two schemes: each additional longitudinal spatial index carried by the field-strength tensors increases the logarithmic coefficient $B_g^X$ by $C_A/2$ in all three polarization channels. The off-diagonal matching kernels remain unchanged under this conversion at one loop.

For the unpolarized and helicity distributions, we account for the flavor-singlet quark contributions to the gluon double-ratio denominator and formulate the renormalization-group resummation for the coupled quark--gluon system by combining inverse matching at a momentum-fraction-dependent scale with DGLAP evolution to a common factorization scale. For gluon transversity, the quark contribution vanishes at one loop. Together, these results provide a systematic framework for extracting gluon PDFs from lattice QCD using different operator projections and renormalization schemes.

\medskip
\noindent\textbf{Note added:}
While this manuscript was being finalized, an independent preprint by Ji et al.~\cite{Ji:2026gluonGPD} appeared, presenting the one-loop leading-twist matching kernels for quasi- and pseudo-gluon generalized parton distributions with arbitrary Lorentz indices. We have checked that, after accounting for the different normalization and renormalization conventions, their results in the forward limit agree with ours for the unpolarized, helicity, and transversity gluon distributions.

\begin{acknowledgments}
This work is supported in part by the National Natural Science Foundation of China under grants Nos. 12375080 and 12647103, the Ministry of Science and Technology of China under Grant No. 2024YFA1611004, and by CUHK-Shenzhen under grant No. UDF01002851.
\end{acknowledgments}


\vspace{2em}


\appendix

\section{Details of the Lorentz Decomposition and Polarization Projections}
\label{projection}

For a spin-one external state, we decompose the matrix element \(F_{g/p,\alpha\mu\nu\beta}\) into Lorentz structures. The index pairs \((\alpha,\mu)\) and \((\nu,\beta)\) are antisymmetric. The matrix element may depend on the external momentum \(P^\mu\), the operator separation \(z^\mu\), the vector-polarization variable \(S^\mu\), the tensor-polarization variable \(Q^{\mu\nu}\), the metric tensor \(g^{\mu\nu}\), and the Levi-Civita tensor \(\epsilon^{\alpha\mu\nu\beta}\).

The vector-polarization variable \(S^\mu\) is a pseudovector satisfying \(P\cdot S=0\), whereas \(Q^{\mu\nu}\) is a symmetric, traceless tensor transverse to the external momentum.

The tensor-polarization variable is defined by
\begin{eqnarray}
Q^{\mu\nu}
&\equiv&
\frac{1}{2}
\left(
\varepsilon^{*\mu}\varepsilon^\nu
+
\varepsilon^{*\nu}\varepsilon^\mu
\right)
+
\frac{1}{3}
\left(
g^{\mu\nu}
-
\frac{P^\mu P^\nu}{M^2}
\right),
\end{eqnarray}
and satisfies $Q^{\mu\nu}=Q^{\nu\mu},g_{\mu\nu}Q^{\mu\nu}=0,P_\mu Q^{\mu\nu}=0$. For convenience, we define $(Qz)_\mu\equiv Q_{\mu\rho}z^\rho,zQz \equiv z^\rho Q_{\rho\sigma}z^\sigma$.

We use the following tensor structures:
\begin{eqnarray}
G_{\alpha\mu\nu\beta}
&=&
g_{\beta\mu}g_{\alpha\nu}
-
g_{\alpha\beta}g_{\mu\nu},
\nonumber\\
T[A_1,A_2]_{\alpha\mu\nu\beta}
&=&
g_{\alpha\nu}A_{1,\mu}A_{2,\beta}
-
g_{\alpha\beta}A_{1,\mu}A_{2,\nu}
-
g_{\mu\nu}A_{1,\alpha}A_{2,\beta}
+
g_{\mu\beta}A_{1,\alpha}A_{2,\nu},
\nonumber\\
W[A_1,A_2;A_3,A_4]_{\alpha\mu\nu\beta}
&=&
\left(
A_{1,\alpha}A_{2,\mu}
-
A_{1,\mu}A_{2,\alpha}
\right)
\left(
A_{3,\nu}A_{4,\beta}
-
A_{3,\beta}A_{4,\nu}
\right),
\nonumber\\
\widetilde W[A_1,A_2;A_3,A_4]_{\alpha\mu\nu\beta}
&=&
\left(
A_{1,\alpha}A_{2,\mu}
-
A_{1,\mu}A_{2,\alpha}
\right)
\epsilon_{\nu\beta A_3A_4},
\nonumber\\
\widetilde Q[A_1;A_2]_{\alpha\mu\nu\beta}
&=&
A_{1,\alpha}\epsilon_{\mu\nu\beta A_2}
-
A_{1,\mu}\epsilon_{\alpha\nu\beta A_2},
\nonumber\\
T_Q[A_1,A_2]_{\alpha\mu\nu\beta}
&=&
Q_{\alpha\nu}A_{1,\mu}A_{2,\beta}
-
Q_{\alpha\beta}A_{1,\mu}A_{2,\nu}
-
Q_{\mu\nu}A_{1,\alpha}A_{2,\beta}
+
Q_{\mu\beta}A_{1,\alpha}A_{2,\nu}.\nonumber\\
\end{eqnarray}
Here $\epsilon_{\alpha\beta A_1A_2} \equiv \epsilon_{\alpha\beta\rho\sigma} A_1^\rho A_2^\sigma$.

The scalar amplitudes in the decomposition below \(\mathcal{F}_i\) and \(\widetilde{\mathcal{F}}_i\) do not contain the polarization variables \(S^\mu\) or \(Q^{\mu\nu}\). We write these amplitudes as functions of \(P\cdot z\) and \(z^2\) at fixed \(P^2=M^2\).

We decompose the matrix element into unpolarized, vector-polarized, and tensor-polarized contributions:
\begin{eqnarray}
F_{g/p,\alpha\mu\nu\beta}
=
F^{(U)}_{\alpha\mu\nu\beta}
+
F^{(V)}_{\alpha\mu\nu\beta}
+
F^{(T)}_{\alpha\mu\nu\beta},
\end{eqnarray}
where \(F^{(U)}\) is independent of the polarization variables, \(F^{(V)}\) is linear in the vector polarization \(S^\mu\), and \(F^{(T)}\) is linear in the tensor polarization \(Q^{\mu\nu}\).

The vector-polarized contribution is further separated as
\begin{eqnarray}
F^{(V)}_{\alpha\mu\nu\beta}
=
F^{(\epsilon S)}_{\alpha\mu\nu\beta}
+
F^{((S\cdot z)\epsilon)}_{\alpha\mu\nu\beta}.
\end{eqnarray}
Here \(F^{(\epsilon S)}\) contains one vector-polarization variable carrying a free Lorentz index, while \(F^{((S\cdot z)\epsilon)}\) contains the pseudoscalar \(S\cdot z\).

We decompose the unpolarized contribution as
\begin{eqnarray}
F^{(U)}_{\alpha\mu\nu\beta}
&=&
\mathcal{F}_{gg}\,
G_{\alpha\mu\nu\beta}
+
\mathcal{F}_{zP}\,
T[z,P]_{\alpha\mu\nu\beta}
+
\mathcal{F}_{Pz}\,
T[P,z]_{\alpha\mu\nu\beta}
\nonumber\\
&&
+
\mathcal{F}_{PP}\,
T[P,P]_{\alpha\mu\nu\beta}
+
\mathcal{F}_{zz}\,
T[z,z]_{\alpha\mu\nu\beta}
+
\mathcal{F}_{(Pz)(Pz)}\,
W[P,z;P,z]_{\alpha\mu\nu\beta}.
\end{eqnarray}

The vector-polarized contribution is decomposed as
\begin{eqnarray}
F^{(\epsilon S)}_{\alpha\mu\nu\beta}
&=&
\widetilde{\mathcal{F}}_{(PS)Pz}\,
\widetilde W[P,S;P,z]_{\alpha\mu\nu\beta}
+
\widetilde{\mathcal{F}}_{(Pz)PS}\,
\widetilde W[P,z;P,S]_{\alpha\mu\nu\beta}
\nonumber\\
&&
+
\widetilde{\mathcal{F}}_{(Sz)Pz}\,
\widetilde W[S,z;P,z]_{\alpha\mu\nu\beta}
+
\widetilde{\mathcal{F}}_{(Pz)Sz}\,
\widetilde W[P,z;S,z]_{\alpha\mu\nu\beta}
\nonumber\\
&&
+
\widetilde{\mathcal{F}}_{SP}\,
\widetilde Q[S;P]_{\alpha\mu\nu\beta}
+
\widetilde{\mathcal{F}}_{Sz}\,
\widetilde Q[S;z]_{\alpha\mu\nu\beta}
\nonumber\\
&&
+
\widetilde{\mathcal{F}}_{PS}\,
\widetilde Q[P;S]_{\alpha\mu\nu\beta}
+
\widetilde{\mathcal{F}}_{zS}\,
\widetilde Q[z;S]_{\alpha\mu\nu\beta},
\nonumber\\[2mm]
F^{((S\cdot z)\epsilon)}_{\alpha\mu\nu\beta}
&=&
(S\cdot z)
\Big[
\widetilde{\mathcal{F}}_{gg}\,
\epsilon_{\alpha\mu\nu\beta}
+
\widetilde{\mathcal{F}}_{(Pz)Pz}\,
\widetilde W[P,z;P,z]_{\alpha\mu\nu\beta}
\nonumber\\
&&\hspace{18mm}
+
\widetilde{\mathcal{F}}_{zP}\,
\widetilde Q[z;P]_{\alpha\mu\nu\beta}
+
\widetilde{\mathcal{F}}_{Pz}\,
\widetilde Q[P;z]_{\alpha\mu\nu\beta}
\nonumber\\
&&\hspace{18mm}
+
\widetilde{\mathcal{F}}_{PP}\,
\widetilde Q[P;P]_{\alpha\mu\nu\beta}
+
\widetilde{\mathcal{F}}_{zz}\,
\widetilde Q[z;z]_{\alpha\mu\nu\beta}
\Big].
\end{eqnarray}

The tensor-polarized contribution is written as
\begin{eqnarray}
F^{(T)}_{\alpha\mu\nu\beta}
&=&
\mathcal{F}_{Q}
\Big(
g_{\alpha\nu}Q_{\mu\beta}
-
g_{\alpha\beta}Q_{\mu\nu}
-
g_{\mu\nu}Q_{\alpha\beta}
+
g_{\mu\beta}Q_{\alpha\nu}
\Big)
\nonumber\\
&&
+
\mathcal{F}_{QPP}\,
T_Q[P,P]_{\alpha\mu\nu\beta}
+
\mathcal{F}_{QPz}\,
T_Q[P,z]_{\alpha\mu\nu\beta}
\nonumber\\
&&
+
\mathcal{F}_{QzP}\,
T_Q[z,P]_{\alpha\mu\nu\beta}
+
\mathcal{F}_{Qzz}\,
T_Q[z,z]_{\alpha\mu\nu\beta}
\nonumber\\
&&
+
\mathcal{F}_{(Qz)P}\,
T[Qz,P]_{\alpha\mu\nu\beta}
+
\mathcal{F}_{(Qz)z}\,
T[Qz,z]_{\alpha\mu\nu\beta}
\nonumber\\
&&
+
\mathcal{F}_{P(Qz)}\,
T[P,Qz]_{\alpha\mu\nu\beta}
+
\mathcal{F}_{z(Qz)}\,
T[z,Qz]_{\alpha\mu\nu\beta}
\nonumber\\
&&
+
\mathcal{F}_{((Qz)P)(Pz)}\,
W[Qz,P;P,z]_{\alpha\mu\nu\beta}
\nonumber\\
&&
+
\mathcal{F}_{((Qz)z)(Pz)}\,
W[Qz,z;P,z]_{\alpha\mu\nu\beta}
\nonumber\\
&&
+
\mathcal{F}_{(Pz)((Qz)P)}\,
W[P,z;Qz,P]_{\alpha\mu\nu\beta}
\nonumber\\
&&
+
\mathcal{F}_{(Pz)((Qz)z)}\,
W[P,z;Qz,z]_{\alpha\mu\nu\beta}
\nonumber\\
&&
+
(zQz)
\Big[
\mathcal{F}^{Q}_{gg}\,
G_{\alpha\mu\nu\beta}
+
\mathcal{F}^{Q}_{zP}\,
T[z,P]_{\alpha\mu\nu\beta}
\nonumber\\
&&\hspace{18mm}
+
\mathcal{F}^{Q}_{Pz}\,
T[P,z]_{\alpha\mu\nu\beta}
+
\mathcal{F}^{Q}_{PP}\,
T[P,P]_{\alpha\mu\nu\beta}
\nonumber\\
&&\hspace{18mm}
+
\mathcal{F}^{Q}_{zz}\,
T[z,z]_{\alpha\mu\nu\beta}
+
\mathcal{F}^{Q}_{(Pz)(Pz)}\,
W[P,z;P,z]_{\alpha\mu\nu\beta}
\Big].
\end{eqnarray}

The tensor structures obtained here are consistent with the general Lorentz parametrization of gluon correlators for spin-one hadrons in Ref.~\cite{Boer2016}.

For the unpolarized distribution, both polarization variables are set to zero, $ S^\mu=0, Q^{\mu\nu}=0$. Under the transverse trace projection \(g^{ij}F^{\mathrm{unpolar}}_{g/p,\alpha ij\beta}\), the light-cone matrix element is
\begin{eqnarray}
g^{ij}F^{\mathrm{unpolar}}_{g/p,+ij+}
=
-2P_+^2\mathcal{F}^{\mathrm{unpolar}}_{PP}(zP\cdot n,0).
\end{eqnarray}
The corresponding quasi matrix elements are
\begin{eqnarray}
g^{ij}F^{\mathrm{unpolar}}_{g/p,zijz}
&=&
2\Bigg[
\mathcal{F}^{\mathrm{unpolar}}_{gg}
-P_z^2\mathcal{F}^{\mathrm{unpolar}}_{PP}
\nonumber\\
&&
-P_z z
\left(
\mathcal{F}^{\mathrm{unpolar}}_{Pz}
+\mathcal{F}^{\mathrm{unpolar}}_{zP}
\right)
-z^2\mathcal{F}^{\mathrm{unpolar}}_{zz}
\Bigg],
\\
g^{ij}F^{\mathrm{unpolar}}_{g/p,tijt}
&=&
-2
\left(
\mathcal{F}^{\mathrm{unpolar}}_{gg}
+
P_t^2\mathcal{F}^{\mathrm{unpolar}}_{PP}
\right),
\\
g^{ij}F^{\mathrm{unpolar}}_{g/p,tijz}
&=&
2P_t\left(
P_z\mathcal F^{\mathrm{unpolar}}_{PP}
+z\mathcal F^{\mathrm{unpolar}}_{Pz}
\right),
\\
g^{ij}F^{\mathrm{unpolar}}_{g/p,\perp ij\perp}
&=&
2\mathcal{F}^{\mathrm{unpolar}}_{gg}.
\end{eqnarray}
Therefore, the combination
\begin{eqnarray}
g^{ij}F^{\mathrm{unpolar}}_{g/p,tijt}
+
g^{ij}F^{\mathrm{unpolar}}_{g/p,\perp ij\perp}
=
\frac{P_t^2}{P_+^2}
(-2P_+^2\mathcal{F}^{\mathrm{unpolar}}_{PP})
\end{eqnarray}
isolates the same invariant amplitude \(\mathcal{F}^{\mathrm{unpolar}}_{PP}\) as the light-cone projection.

For the helicity distribution, the tensor polarization is set to zero, while the vector polarization is longitudinal, with its spatial component parallel to the external momentum: $ Q^{\mu\nu}=0,S^\mu=\lambda\left(P_z/M,0,0,P_t/M\right)$. Under the antisymmetric transverse projection \(\epsilon^{ij}F^{\mathrm{helicity}}_{g/p,\alpha ij\beta}\), the light-cone matrix element is
\begin{eqnarray}
\epsilon^{ij}F^{\mathrm{helicity}}_{g/p,+ij+}
&=&
2P_+S_+
\left[
P_+z_-\widetilde{\mathcal{F}}^{\mathrm{helicity}}_{PP}
+
\left(
\widetilde{\mathcal{F}}^{\mathrm{helicity}}_{PS}
+
\widetilde{\mathcal{F}}^{\mathrm{helicity}}_{SP}
\right)
\right]\nonumber\\
&\equiv&F_{combine}(zP\cdot n,0),
\end{eqnarray}
where the numerical factor \(2\) follows from \(\epsilon^{ij}\epsilon_{+ij-}=2\).

The corresponding quasi matrix elements are
\begin{eqnarray}
\epsilon^{ij}F^{\mathrm{helicity}}_{g/p,tijz}
&=&
-2\Bigg[
P_t^2 S_z z_z
\widetilde{\mathcal F}^{\mathrm{helicity}}_{PP}
-
S_z z_z
\widetilde{\mathcal F}^{\mathrm{helicity}}_{gg}
+
S_t P_t
\left(
\widetilde{\mathcal F}^{\mathrm{helicity}}_{PS}
+
\widetilde{\mathcal F}^{\mathrm{helicity}}_{SP}
\right)
\Bigg],\nonumber\\
\epsilon^{ij}F^{\mathrm{helicity}}_{g/p,zijt}
&=&
-2\Bigg[
P_z S_z
\left(
\widetilde{\mathcal F}^{\mathrm{helicity}}_{PS}
+
\widetilde{\mathcal F}^{\mathrm{helicity}}_{SP}
\right)
+
P_z^2 S_z z_z
\widetilde{\mathcal F}^{\mathrm{helicity}}_{PP}
\nonumber\\
&&\qquad
-
S_z z_z
\left(
\widetilde{\mathcal F}^{\mathrm{helicity}}_{Sz}
+
\widetilde{\mathcal F}^{\mathrm{helicity}}_{zS}
\right)
-
P_z S_z z_z^2
\left(
\widetilde{\mathcal F}^{\mathrm{helicity}}_{Pz}
+
\widetilde{\mathcal F}^{\mathrm{helicity}}_{zP}
\right)
\nonumber\\
&&\qquad
+
S_z z_z^3
\widetilde{\mathcal F}^{\mathrm{helicity}}_{zz}
+
S_z z_z
\widetilde{\mathcal F}^{\mathrm{helicity}}_{gg}
\Bigg],
\nonumber\\[3mm]
\epsilon^{ij}F^{\mathrm{helicity}}_{g/p,ijtz}
&=&
2S_z z_z
\widetilde{\mathcal F}^{\mathrm{helicity}}_{gg},
\nonumber\\[3mm]
\epsilon^{ij}F^{\mathrm{helicity}}_{g/p,tijt}
&=&
2\Bigg[
P_t S_z
\widetilde{\mathcal F}^{\mathrm{helicity}}_{PS}
+
P_z S_t
\widetilde{\mathcal F}^{\mathrm{helicity}}_{SP}
+
P_t P_z S_z z_z
\widetilde{\mathcal F}^{\mathrm{helicity}}_{PP}
\nonumber\\
&&\qquad
-
S_t z_z
\widetilde{\mathcal F}^{\mathrm{helicity}}_{Sz}
-
P_t S_z z_z^2
\widetilde{\mathcal F}^{\mathrm{helicity}}_{Pz}
\Bigg],
\nonumber\\[3mm]
\epsilon^{ij}F^{\mathrm{helicity}}_{g/p,zijz}
&=&
2\Bigg[
P_t S_z
\widetilde{\mathcal F}^{\mathrm{helicity}}_{SP}
+
P_z S_t
\widetilde{\mathcal F}^{\mathrm{helicity}}_{PS}
+
P_t P_z S_z z_z
\widetilde{\mathcal F}^{\mathrm{helicity}}_{PP}
\nonumber\\
&&\qquad
-
S_t z_z
\widetilde{\mathcal F}^{\mathrm{helicity}}_{zS}
-
P_t S_z z_z^2
\widetilde{\mathcal F}^{\mathrm{helicity}}_{zP}
\Bigg].
\end{eqnarray}
The difference between the $tijz$ and $ijtz$ projections exactly cancels the \(\widetilde{\mathcal{F}}^{\mathrm{helicity}}_{gg}\) contamination:
\begin{eqnarray}
\epsilon^{ij}F^{\mathrm{helicity}}_{g/p,tijz}
-
\epsilon^{ij}F^{\mathrm{helicity}}_{g/p,ijtz}
&=&
-2P_t
\Bigg[
S_t
\left(
\widetilde{\mathcal{F}}^{\mathrm{helicity}}_{PS}
+
\widetilde{\mathcal{F}}^{\mathrm{helicity}}_{SP}
\right)
+
P_tS_z z_z
\widetilde{\mathcal{F}}^{\mathrm{helicity}}_{PP}
\Bigg]\nonumber\\
&\equiv&-\frac{P_tS_t}{P_+S_+}
\Bigg[
F_{combine}(zP\cdot n_z,z^2)+
\left(
\frac{P_t^2}{P_z^2}-1
\right)
\Delta F
\Bigg],\nonumber\\
\end{eqnarray}
where $\Delta F=2P_+^2S_+z_- \widetilde{\mathcal{F}}^{\mathrm{helicity}}_{PP}$ is the part of the light-cone matrix element proportional to \(\widetilde{\mathcal{F}}^{\mathrm{helicity}}_{PP}\). The remaining term inside the brackets is $(M^2/P_z^2)\Delta F$, which is power suppressed in the large-momentum limit.
The alternative combination also cancels the
\(\widetilde{\mathcal F}^{\mathrm{helicity}}_{gg}\) term:
\begin{eqnarray}
\epsilon^{ij}F^{\mathrm{helicity}}_{g/p,zijt}
+
\epsilon^{ij}F^{\mathrm{helicity}}_{g/p,ijtz}
&=&
-2S_z
\Bigg\{
P_z\left[
\widetilde{\mathcal F}^{\mathrm{helicity}}_{PS}
+
\widetilde{\mathcal F}^{\mathrm{helicity}}_{SP}
+
P_z z_z
\widetilde{\mathcal F}^{\mathrm{helicity}}_{PP}
\right]
\nonumber\\
&&
-
z_z\left(
\widetilde{\mathcal F}^{\mathrm{helicity}}_{Sz}
+
\widetilde{\mathcal F}^{\mathrm{helicity}}_{zS}
\right)
-
P_z z_z^2\left(
\widetilde{\mathcal F}^{\mathrm{helicity}}_{Pz}
+
\widetilde{\mathcal F}^{\mathrm{helicity}}_{zP}
\right)
+
z_z^3
\widetilde{\mathcal F}^{\mathrm{helicity}}_{zz}
\Bigg\}
\nonumber\\
&\equiv&
-\frac{P_zS_z}{P_+S_+}
\Bigg\{
F_{combine}(zP\cdot n_z,z^2)-
\frac{2P_+S_+z_z}{P_z}
\left(
\widetilde{\mathcal F}^{\mathrm{helicity}}_{Sz}
+
\widetilde{\mathcal F}^{\mathrm{helicity}}_{zS}
\right)
\nonumber\\
&&
-
2P_+S_+z_z^2
\left(
\widetilde{\mathcal F}^{\mathrm{helicity}}_{Pz}
+
\widetilde{\mathcal F}^{\mathrm{helicity}}_{zP}
\right)
+
\frac{2P_+S_+z_z^3}{P_z}
\widetilde{\mathcal F}^{\mathrm{helicity}}_{zz}
\Bigg\}.
\end{eqnarray}
The target amplitude \(F_{combine}\) enters without the
target-mass correction proportional to \(\Delta F\).
This combination retains additional contributions proportional to
\(\widetilde{\mathcal F}^{\mathrm{helicity}}_{Sz}
+\widetilde{\mathcal F}^{\mathrm{helicity}}_{zS}\),
\(\widetilde{\mathcal F}^{\mathrm{helicity}}_{Pz}
+\widetilde{\mathcal F}^{\mathrm{helicity}}_{zP}\), and
\(\widetilde{\mathcal F}^{\mathrm{helicity}}_{zz}\),
with explicit powers of the spatial separation.
Using the longitudinal polarization vector, the $tijt$ and $zijz$
projections can be written as
\begin{eqnarray}
\epsilon^{ij}F^{\mathrm{helicity}}_{g/p,tijt}
&=&
\frac{P_tS_z}{P_+S_+}
\Bigg[
F_{combine}(zP\cdot n_z,z^2)
-
\frac{2P_+S_+M^2}{P_t^2}
\widetilde{\mathcal F}^{\mathrm{helicity}}_{SP}
\nonumber\\
&&\qquad
-
\frac{2P_+S_+P_z z_z}{P_t^2}
\widetilde{\mathcal F}^{\mathrm{helicity}}_{Sz}
-
2P_+S_+z_z^2
\widetilde{\mathcal F}^{\mathrm{helicity}}_{Pz}
\Bigg],
\\[3mm]
\epsilon^{ij}F^{\mathrm{helicity}}_{g/p,zijz}
&=&
\frac{P_tS_z}{P_+S_+}
\Bigg[
F_{combine}(zP\cdot n_z,z^2)
-
\frac{2P_+S_+M^2}{P_t^2}
\widetilde{\mathcal F}^{\mathrm{helicity}}_{PS}
\nonumber\\
&&\qquad
-
\frac{2P_+S_+P_z z_z}{P_t^2}
\widetilde{\mathcal F}^{\mathrm{helicity}}_{zS}
-
2P_+S_+z_z^2
\widetilde{\mathcal F}^{\mathrm{helicity}}_{zP}
\Bigg].
\end{eqnarray}
Both projections contain the target amplitude $F_{combine}$ and
are free of the
$\widetilde{\mathcal F}^{\mathrm{helicity}}_{gg}$ term.
Their target-mass corrections are proportional to $M^2/P_t^2$
and multiply
$\widetilde{\mathcal F}^{\mathrm{helicity}}_{SP}$ and
$\widetilde{\mathcal F}^{\mathrm{helicity}}_{PS}$, respectively.
The $tijt$ projection additionally retains the $Sz$ and $Pz$
amplitudes, while the $zijz$ projection retains the $zS$ and $zP$
amplitudes, with the separation-dependent factors displayed above.

For the gluon transversity distribution, the vector polarization is set to zero, while the tensor-polarization variable is chosen to have transverse components only: $S^\mu=0, Q^{t\mu}=Q^{z\mu}=0, Q^{ij}=Q^{ji}, g^\perp_{ij}Q^{ij}=0$. Since both \(P^\mu\) and \(z^\mu\) lie in the longitudinal \(t\)--\(z\) plane, one also has $(Qz)^\mu=0, zQz=0$. The transverse symmetric-traceless tensor may be parametrized as
\begin{eqnarray}
Q^{ij}
=
\left[s^is^j\right]_{\mathrm{ST}}
=
s^is^j
-
\frac{1}{2}
g_\perp^{ij}s_\perp^2.
\end{eqnarray}

For gluon transversity, we take the symmetric-traceless projection in the transverse indices $i,j$.

The light-cone matrix element is
\begin{eqnarray}
F^{\mathrm{trans}}_{g/p,+ij+}
=
-P_+^2Q_{ij}
\mathcal{F}^{\mathrm{trans}}_{QPP}.
\end{eqnarray}
The corresponding quasi matrix elements are
\begin{eqnarray}
F^{\mathrm{trans}}_{g/p,zijz}
&=&
Q_{ij}\Bigg[
\mathcal{F}^{\mathrm{trans}}_{Q}
-P_z^2\mathcal{F}^{\mathrm{trans}}_{QPP}
\nonumber\\
&&
-P_z z
\left(
\mathcal{F}^{\mathrm{trans}}_{QPz}
+\mathcal{F}^{\mathrm{trans}}_{QzP}
\right)
-z^2\mathcal{F}^{\mathrm{trans}}_{Qzz}
\Bigg],
\\
F^{\mathrm{trans}}_{g/p,tijt}
&=&
-Q_{ij}
\left[
P_t^2\mathcal{F}^{\mathrm{trans}}_{QPP}
+
\mathcal{F}^{\mathrm{trans}}_{Q}
\right],
\\
F^{\mathrm{trans}}_{g/p,tijz}
&=&
Q_{ij}P_t
\left[
P_z\mathcal{F}^{\mathrm{trans}}_{QPP}
+
z\mathcal{F}^{\mathrm{trans}}_{QPz}
\right],
\\
F^{\mathrm{trans}}_{g/p,zijt}
&=&
Q_{ij}P_t
\left[
P_z\mathcal{F}^{\mathrm{trans}}_{QPP}
+
z\mathcal{F}^{\mathrm{trans}}_{QzP}
\right].
\end{eqnarray}
The four transversity projections above contain independent additional amplitudes, which cannot all be removed by a linear combination.

\section{Diagram-by-Diagram Calculation of One-Loop Partonic Matrix Elements}
\label{app:diagram-results}

This appendix collects the bare tree-level matrix elements, individual one-loop contributions, their sums, and the renormalization factors for locally normalized matrix elements.

The bare momentum-space matrix elements are defined by
\begin{eqnarray}
\mathcal F^{X}_{\alpha\mu\nu\beta,g/a}(x,P;n_w)
&\equiv&
\int\frac{d\nu_w}{2\pi}\,
e^{-ix\nu_w}
F^{X}_{\alpha\mu\nu\beta,g/a}(zn_w,P),
\qquad \nu_w=zP\cdot n_w,
\end{eqnarray}
where $a=g,q$, and $n_w=n$ or $n_z$ for the light-cone or quasi matrix elements, respectively.

Throughout this appendix, the polarization projections and transverse-index contractions are performed before expanding in $\epsilon$. The coordinate-space expressions reproduce the displayed momentum-space functions away from the endpoints.

\subsection{Gluon External State}

\paragraph{Tree-Level Matrix Elements.}

For $P^\mu=(P_z,0,0,P_z)$, define
$\nu_{\mathrm{LC}}=zP\cdot n$,
$\nu_Q=zP\cdot n_z=-zP_z$, and
$E_\pm(\nu)=e^{i\nu}\pm e^{-i\nu}$.
The bare tree-level matrix elements are
\begin{eqnarray}
g^{ij}F^{(0),\mathrm{unpolar}}_{+ij+,g/g}
&=&
2P_+^2 E_+(\nu_{\mathrm{LC}}),
\\
g^{ij}F^{(0),\mathrm{unpolar}}_{tijt,g/g}
&=&
g^{ij}F^{(0),\mathrm{unpolar}}_{zijz,g/g}
=
2P_z^2 E_+(\nu_Q),
\\
g^{ij}F^{(0),\mathrm{unpolar}}_{tijz,g/g}
&=&
-2P_z^2 E_+(\nu_Q),
\\
g^{ij}F^{(0),\mathrm{unpolar}}_{\perp ij\perp,g/g}
&=&
0,
\end{eqnarray}
\begin{eqnarray}
\epsilon^{ij}F^{(0),\mathrm{helicity}}_{+ij+,g/g}
&=&
\pm 2iP_+^2 E_-(\nu_{\mathrm{LC}}),
\\
\epsilon^{ij}F^{(0),\mathrm{helicity}}_{tijz,g/g}
&=&
\epsilon^{ij}F^{(0),\mathrm{helicity}}_{zijt,g/g}
=
\mp 2iP_z^2 E_-(\nu_Q),
\\
\epsilon^{ij}F^{(0),\mathrm{helicity}}_{ijtz,g/g}
&=&
0,
\\
\epsilon^{ij}F^{(0),\mathrm{helicity}}_{tijt,g/g}
&=&
\pm 2iP_z^2 E_-(\nu_Q),
\\
\epsilon^{ij}F^{(0),\mathrm{helicity}}_{zijz,g/g}
&=&
\pm 2iP_z^2 E_-(\nu_Q),
\end{eqnarray}
\begin{eqnarray}
F^{(0),\mathrm{trans}}_{+ij+,g/g}
&=&
-P_+^2 s_{ij}E_+(\nu_{\mathrm{LC}}),
\\
F^{(0),\mathrm{trans}}_{tijt,g/g}
&=&
F^{(0),\mathrm{trans}}_{zijz,g/g}
=
-P_z^2 s_{ij}E_+(\nu_Q),
\\
F^{(0),\mathrm{trans}}_{tijz,g/g}
&=&
P_z^2 s_{ij}E_+(\nu_Q).
\end{eqnarray}
The gluon-in-quark matrix elements vanish at tree level in all channels.

\paragraph{Vertex Diagram.}

The one-loop vertex contribution is
\begin{eqnarray}
F^{(1,\mathrm{vert})}_{\alpha\mu\nu\beta,g/g}
&=&
ig_s^2 C_A\mu^{2\epsilon}
\epsilon^\lambda_{\mu_1}\epsilon^{*\lambda}_{\mu_2}
\int\frac{d^d k}{(2\pi)^d}
e^{ik\cdot z}
\frac{
k_{[\alpha}g_{\mu]\nu_1}
k_{[\nu}g_{\beta]\nu_2}
}{
[(P-k)^2+i\epsilon](k^2+i\epsilon)^2
}
\nonumber\\
&&\times
\left[
(P+k)^\gamma g^{\nu_1\mu_1}
+(k-2P)^{\nu_1}g^{\gamma\mu_1}
+(P-2k)^{\mu_1}g^{\nu_1\gamma}
\right]
\nonumber\\
&&\times
\left[
(-P-k)_\gamma g^{\nu_2\mu_2}
+(2P-k)^{\nu_2}g_{\gamma}^{\ \mu_2}
+(2k-P)^{\mu_2}g^{\nu_2}_{\ \gamma}
\right].
\end{eqnarray}

The explicit poles in the quasi vertex contributions are infrared and are denoted by $1/\epsilon_{\mathrm{IR}}$. 

Unpolarized light-cone result:
\begin{eqnarray}
g^{ij}F^{(1,\mathrm{vert}),\mathrm{unpolar}}_{+ij+,g/g}(zn,P)
&=&
\frac{\alpha_s C_A}{4\pi}\,
4P_+^2
\left[
\frac{1}{\epsilon_{\mathrm{IR}}}
-\frac{1}{\epsilon_{\mathrm{UV}}}
\right]
\int_0^1d\xi\,e^{i\xi\nu_{\mathrm{LC}}}
\left(2\xi^3-3\xi^2+2\xi-2\right)
+O(\epsilon).\nonumber\\
\end{eqnarray}
Quasi results in momentum space:
\begin{eqnarray}
g^{ij}\mathcal{F}^{(1,\mathrm{vert}),\mathrm{unpolar}}_{tijt,g/g}
&=&
\frac{\alpha_s C_A P_z^2}{6\pi}
\Bigg\{
\big[\theta(x-1)-\theta(-x)\big]
\Bigg[
6\left(2x^3-3x^2+2x-2\right)
\ln\left|\frac{x-1}{x}\right|
\nonumber\\
&&
+12x^2+9x-2
\Bigg] +\theta(x)\theta(1-x)
\Bigg[
6\left(2x^3-3x^2+2x-2\right)L_{x;1}^{\mathrm{IR}}
\nonumber\\
&&+20x^3-12x^2-3x+14
\Bigg]
\Bigg\}+O(\epsilon),
\nonumber\\[3mm]
g^{ij}\mathcal{F}^{(1,\mathrm{vert}),\mathrm{unpolar}}_{zijz,g/g}
&=&
\frac{\alpha_s C_A P_z^2}{6\pi}
\Bigg\{
\big[\theta(x-1)-\theta(-x)\big]
\Bigg[
6\left(2x^3-3x^2+2x-2\right)
\ln\left|\frac{x-1}{x}\right|
\nonumber\\
&&
+12x^2-15x+16
\Bigg]+\theta(x)\theta(1-x)
\Bigg[
6\left(2x^3-3x^2+2x-2\right)L_{x;1}^{\mathrm{IR}}
\nonumber\\
&&+20x^3-24x^2+21x-4
\Bigg]
\Bigg\}+O(\epsilon),
\nonumber\\[3mm]
g^{ij}\mathcal{F}^{(1,\mathrm{vert}),\mathrm{unpolar}}_{tijz,g/g}
&=&
\frac{\alpha_s C_A P_z^2}{\pi}
\Bigg\{
\big[\theta(x-1)-\theta(-x)\big]
\Bigg[
(2-2x+3x^2-2x^3)\ln\left|\frac{x-1}{x}\right|
\nonumber\\
&&
-2+2x-2x^2
\Bigg]+\theta(x)\theta(1-x)
\Big[
(2-2x+3x^2-2x^3)L_{x;1}^{\mathrm{IR}}
\nonumber\\
&&-4x+6x^2-4x^3
\Big]
\Bigg\}+O(\epsilon),
\nonumber\\[3mm]
g^{ij}\mathcal{F}^{(1,\mathrm{vert}),\mathrm{unpolar}}_{\perp ij\perp,g/g}
&=&
\frac{\alpha_s C_A P_z^2}{3\pi}
\Bigg\{
(7-15x)\big[\theta(x-1)-\theta(-x)\big]
\nonumber\\
&&
+\theta(x)\theta(1-x)\left(8x^3-30x^2+21x-7\right)
\Bigg\}+O(\epsilon).
\end{eqnarray}

Quasi results in coordinate space:
\begin{eqnarray}
g^{ij}F^{(1,\mathrm{vert}),\mathrm{unpolar}}_{tijt,g/g}(z,P_z)
&=&
\frac{g_s^2C_A}{2\pi^2z^2}
\int_0^1d\xi\,
e^{-i\xi zP_z}
\Bigg\{
-\left[\frac{7}{2}+2i(zP_z)\right]
\delta(1-\xi)
\nonumber\\
&&
+(zP_z)^2
\Bigg[
\left(
\xi^3-\frac{3}{2}\xi^2+\xi-1
\right)L_z^{\mathrm{IR}}
-2\xi^3+\frac{9}{2}\xi^2-\frac{3}{2}\xi+1
\Bigg]
\Bigg\}\nonumber\\
&&+O(\epsilon),
\nonumber\\[3mm]
g^{ij}F^{(1,\mathrm{vert}),\mathrm{unpolar}}_{zijz,g/g}(z,P_z)
&=&
\frac{g_s^2C_A}{2\pi^2z^2}
\int_0^1d\xi\,
e^{-i\xi zP_z}
\Bigg\{
\left[\frac{1}{2}-i(zP_z)\right]
\delta(1-\xi)
\nonumber\\
&&
+(zP_z)^2
\Bigg[
\left(
\xi^3-\frac{3}{2}\xi^2+\xi-1
\right)L_z^{\mathrm{IR}}
-2\xi^3+\frac{7}{2}\xi^2-\frac{3}{2}\xi+1
\Bigg]
\Bigg\}\nonumber\\
&&+O(\epsilon),
\nonumber\\[3mm]
g^{ij}F^{(1,\mathrm{vert}),\mathrm{unpolar}}_{tijz,g/g}(z,P_z)
&=&
\frac{g_s^2 C_A}{2\pi^2z^2}
\int_0^1d\xi\,e^{-i\xi zP_z}
\Bigg\{
\frac{5i}{6}(zP_z)\delta(1-\xi)
\nonumber\\
&&
+(zP_z)^2
\Bigg[
\left(1-\xi+\frac32\xi^2-\xi^3\right)L_z^{\mathrm{IR}}
-1+\xi-\frac52\xi^2+\frac53\xi^3
\Bigg]
\Bigg\}\nonumber\\
&&+O(\epsilon),
\nonumber\\[3mm]
g^{ij}F^{(1,\mathrm{vert}),\mathrm{unpolar}}_{\perp ij\perp,g/g}(z,P_z)
&=&
\frac{g_s^2C_A}{2\pi^2z^2}
\int_0^1d\xi\,
e^{-i\xi zP_z}
\Bigg\{
\left[5+\frac{8i}{3}(zP_z)\right]
\delta(1-\xi)
\nonumber\\
&&
+(zP_z)^2
\left(
\frac{4}{3}\xi^3-5\xi^2+\xi
\right)
\Bigg\}+O(\epsilon).
\end{eqnarray}

Helicity light-cone result:
\begin{eqnarray}
\epsilon^{ij}F^{(1,\mathrm{vert}),\mathrm{helicity}}_{+ij+,g/g}(zn,P)
&=&
\pm i\frac{\alpha_s C_A}{4\pi}\,
4P_+^2
\left[
\frac{1}{\epsilon_{\mathrm{IR}}}
-\frac{1}{\epsilon_{\mathrm{UV}}}
\right]
\int_0^1d\xi\,e^{i\xi zP\cdot n}
\xi(3\xi-4)
+O(\epsilon).\nonumber\\
\end{eqnarray}
Quasi results in momentum space:
\begin{eqnarray}
\epsilon^{ij}\mathcal{F}^{(1,\mathrm{vert}),\mathrm{helicity}}_{tijz,g/g}
&=&
\epsilon^{ij}\mathcal{F}^{(1,\mathrm{vert}),\mathrm{helicity}}_{zijt,g/g}
\nonumber\\
&=&
\mp i\frac{\alpha_s C_A P_z^2}{\pi}
\Bigg\{
\big[\theta(x-1)-\theta(-x)\big]
\left[
3x-1+x(3x-4)\ln\left|\frac{x-1}{x}\right|
\right]
\nonumber\\
&&\quad
+\theta(x)\theta(1-x)
\Bigg[
x(3x-4)L_{x;1}^{\mathrm{IR}}
+1-7x+8x^2
\Bigg]
\Bigg\}
+O(\epsilon),
\nonumber\\[3mm]
\epsilon^{ij}\mathcal{F}^{(1,\mathrm{vert}),\mathrm{helicity}}_{ijtz,g/g}
&=&
\mp i\frac{2\alpha_s C_A P_z^2}{\pi}
\Big[
\theta(x-1)-\theta(-x)
+\left(-2x^2+4x-1\right)\theta(x)\theta(1-x)
\Big]
+O(\epsilon),
\nonumber\\[3mm]
\epsilon^{ij}\mathcal{F}^{(1,\mathrm{vert}),\mathrm{helicity}}_{tijt,g/g}
&=&
\mp i\frac{\alpha_s C_A P_z^2}{\pi}
\Bigg\{
\big[\theta(x-1)-\theta(-x)\big]
\left[
3-\frac{7}{2}x
-x(3x-4)\ln\left|\frac{x-1}{x}\right|
\right]
\nonumber\\
&&\quad
+\theta(x)\theta(1-x)
\Bigg[
-x(3x-4)L_{x;1}^{\mathrm{IR}}
-10x^2+\frac{25}{2}x-3
\Bigg]
\Bigg\}
+O(\epsilon),
\nonumber\\[3mm]
\epsilon^{ij}\mathcal{F}^{(1,\mathrm{vert}),\mathrm{helicity}}_{zijz,g/g}
&=&
\mp i\frac{\alpha_s C_A P_z^2}{\pi}
\Bigg\{
\big[\theta(x-1)-\theta(-x)\big]
\left[
-\frac{7}{2}x
-x(3x-4)\ln\left|\frac{x-1}{x}\right|
\right]
\nonumber\\
&&\quad
+\theta(x)\theta(1-x)
\Bigg[
-x(3x-4)L_{x;1}^{\mathrm{IR}}
-8x^2+\frac{9}{2}x
\Bigg]
\Bigg\}
+O(\epsilon).
\end{eqnarray}

Quasi results in coordinate space:
\begin{eqnarray}
\epsilon^{ij}F^{(1,\mathrm{vert}),\mathrm{helicity}}_{tijz,g/g}(z,P_z)
&=&
\epsilon^{ij}F^{(1,\mathrm{vert}),\mathrm{helicity}}_{zijt,g/g}(z,P_z)
\nonumber\\
&=&
\mp i\frac{g_s^2C_A}{2\pi^2z^2}
\int_0^1d\xi\,
e^{-i\xi zP_z}
\Bigg\{
-\frac{3i}{2}(zP_z)\delta(1-\xi)
\nonumber\\
&&
+(zP_z)^2
\Bigg[
-\frac{1}{2}\xi(4-3\xi)L_z^{\mathrm{IR}}
+2\xi-\frac{1}{2}\xi^2
\Bigg]
\Bigg\}
+O(\epsilon),
\nonumber\\[3mm]
\epsilon^{ij}F^{(1,\mathrm{vert}),\mathrm{helicity}}_{ijtz,g/g}(z,P_z)
&=&
\mp i\frac{g_s^2C_A}{\pi^2z^2}
\int_0^1d\xi\,
e^{-i\xi zP_z}
\Bigg[
-i(zP_z)\delta(1-\xi)
+(zP_z)^2\xi(2-\xi)
\Bigg]
+O(\epsilon),
\nonumber\\[3mm]
\epsilon^{ij}F^{(1,\mathrm{vert}),\mathrm{helicity}}_{tijt,g/g}(z,P_z)
&=&
\mp i\frac{g_s^2C_A}{2\pi^2z^2}
\int_0^1d\xi\,
e^{-i\xi zP_z}
\Bigg\{
\frac{1}{2}\delta(1-\xi)
\nonumber\\
&&
+(zP_z)^2
\Bigg[
\frac{1}{2}\xi(4-3\xi)L_z^{\mathrm{IR}}
+\frac{1}{2}\xi(1-\xi)
\Bigg]
\Bigg\}
+O(\epsilon),
\nonumber\\[3mm]
\epsilon^{ij}F^{(1,\mathrm{vert}),\mathrm{helicity}}_{zijz,g/g}(z,P_z)
&=&
\mp i\frac{g_s^2C_A}{2\pi^2z^2}
\int_0^1d\xi\,
e^{-i\xi zP_z}
\Bigg\{
\left[\frac{1}{2}+3i(zP_z)\right]\delta(1-\xi)
\nonumber\\
&&
+(zP_z)^2
\Bigg[
\frac{1}{2}\xi(4-3\xi)L_z^{\mathrm{IR}}
+\frac{1}{2}\xi(\xi-7)
\Bigg]
\Bigg\}
+O(\epsilon).
\end{eqnarray}

Transversity light-cone result:
\begin{eqnarray}
F^{(1,\mathrm{vert}),\mathrm{trans}}_{+ij+,g/g}(zn,P)
&=&
\frac{\alpha_s C_A}{2\pi}\,
P_+^2
\left[
\frac{1}{\epsilon_{\mathrm{IR}}}
-\frac{1}{\epsilon_{\mathrm{UV}}}
\right]
s_{ij}
\int_0^1d\xi\,e^{i\xi zP\cdot n}\xi^2
+O(\epsilon).
\end{eqnarray}
Quasi results in momentum space:
\begin{eqnarray}
\mathcal{F}^{(1,\mathrm{vert}),\mathrm{trans}}_{tijt,g/g}
&=&
\frac{\alpha_s C_A P_z^2}{2\pi}s_{ij}
\Bigg\{
\big[\theta(x-1)-\theta(-x)\big]
\left[
x^2\ln\left|\frac{x-1}{x}\right|
-\frac{x}{2}+\frac{4}{3}
\right]
\nonumber\\
&&
+\theta(x)\theta(1-x)
\Bigg[
x^2L_{x;1}^{\mathrm{IR}}
+\frac{2}{3}x^3+\frac{3}{2}x-\frac{4}{3}
\Bigg]
\Bigg\}
+O(\epsilon),
\nonumber\\[3mm]
\mathcal{F}^{(1,\mathrm{vert}),\mathrm{trans}}_{zijz,g/g}
&=&
\frac{\alpha_s C_A P_z^2}{2\pi}s_{ij}
\Bigg\{
\big[\theta(x-1)-\theta(-x)\big]
\left[
x^2\ln\left|\frac{x-1}{x}\right|
+\frac{3}{2}x-\frac{1}{3}
\right]
\nonumber\\
&&
+\theta(x)\theta(1-x)
\Bigg[
x^2L_{x;1}^{\mathrm{IR}}
-\frac{2}{3}x^3+2x^2-\frac{x}{2}+\frac{1}{3}
\Bigg]
\Bigg\}
+O(\epsilon),
\nonumber\\[3mm]
\mathcal{F}^{(1,\mathrm{vert}),\mathrm{trans}}_{tijz,g/g}
&=&
\frac{\alpha_s C_A P_z^2}{2\pi}s_{ij}
\Bigg\{
\big[\theta(x-1)-\theta(-x)\big]
\left[
-x^2\ln\left|\frac{x-1}{x}\right|-x
\right]
\nonumber\\
&&
+\theta(x)\theta(1-x)
\Bigg[
-x^2L_{x;1}^{\mathrm{IR}}
-2x^2+x
\Bigg]
\Bigg\}
+O(\epsilon).
\end{eqnarray}

Quasi results in coordinate space:
\begin{eqnarray}
F^{(1,\mathrm{vert}),\mathrm{trans}}_{tijt,g/g}(z,P_z)
&=&
\frac{g_s^2C_A}{8\pi^2z^2}\,
s_{ij}
\int_0^1d\xi\,
e^{-i\xi zP_z}
\Bigg\{
\left[
3+\frac{4i}{3}(zP_z)
\right]\delta(1-\xi)
\nonumber\\
&&
+(zP_z)^2
\Bigg[
\xi^2L_z^{\mathrm{IR}}
+\xi-3\xi^2+\frac{2}{3}\xi^3
\Bigg]
\Bigg\}
+O(\epsilon),
\nonumber\\[3mm]
F^{(1,\mathrm{vert}),\mathrm{trans}}_{zijz,g/g}(z,P_z)
&=&
\frac{g_s^2C_A}{8\pi^2z^2}\,
s_{ij}
\int_0^1d\xi\,
e^{-i\xi zP_z}
\Bigg\{
\left[
-1+\frac{2i}{3}(zP_z)
\right]\delta(1-\xi)
\nonumber\\
&&
+(zP_z)^2
\Bigg[
\xi^2L_z^{\mathrm{IR}}
+\xi-\xi^2-\frac{2}{3}\xi^3
\Bigg]
\Bigg\}
+O(\epsilon),
\nonumber\\[3mm]
F^{(1,\mathrm{vert}),\mathrm{trans}}_{tijz,g/g}(z,P_z)
&=&
\frac{g_s^2C_A}{8\pi^2z^2}\,
s_{ij}
\int_0^1d\xi\,
e^{-i\xi zP_z}
\Bigg\{
-i(zP_z)\delta(1-\xi)
\nonumber\\
&&
+(zP_z)^2\xi^2
\left[
-L_z^{\mathrm{IR}}+1
\right]
\Bigg\}
+O(\epsilon).
\end{eqnarray}

\paragraph{Sail Diagram.}

The one-loop contribution from sail diagrams (b)--(d) is
\begin{eqnarray}
F^{(1,\mathrm{sail})}_{\alpha ij\beta,g/g}
&=&
ig_s^2 C_A\mu^{2\epsilon}
\epsilon^\lambda_{\mu_1}\epsilon^{*\lambda}_{\mu_2}
\int\frac{d^d k}{(2\pi)^d}
\frac{1}{[(P-k)^2+i0](k^2+i0)}
\nonumber\\
&&\times
\left[
(P+k)^\gamma g^{\nu_1\mu_1}
+(k-2P)^{\nu_1}g^{\gamma\mu_1}
+(P-2k)^{\mu_1}g^{\nu_1\gamma}
\right]
\nonumber\\
&&\times
\Bigg\{
\left[
(n_\alpha\cdot k)g_{i\nu_1}
-k_i(n_\alpha)_{\nu_1}
\right]
\Bigg[
\frac{e^{ik\cdot z}-e^{iP\cdot z}}
{(P-k)\cdot n_w}
(n_w)_\gamma(n_\beta\cdot P)g_j^{\mu_2}
\nonumber\\
&&
+e^{ik\cdot z}
\left[
g_{\gamma j}(n_\beta)^{\mu_2}
-(n_\beta)_\gamma g_j^{\mu_2}
\right]
\Bigg]
\nonumber\\
&&
+\frac12 e^{iP\cdot z}
\left[
(n_\alpha)_{\nu_1}g_{i\gamma}
-g_{i\nu_1}(n_\alpha)_\gamma
\right]
(n_\beta\cdot P)g_j^{\mu_2}
\Bigg\}
\nonumber\\
&&+\;(\text{mirror contribution}).
\end{eqnarray}
Here $n_w^\mu$ denotes the direction of the Wilson line. The displayed quasi momentum-space functions are given away from $x=1$.

Unpolarized light-cone result:
\begin{eqnarray}
g^{ij}F^{(1,\mathrm{sail}),\mathrm{unpolar}}_{+ij+,g/g}(zn,P)
&=&
\frac{\alpha_s C_A}{4\pi}\,
4P_+^2
\left[
\frac{1}{\epsilon_{\mathrm{IR}}}
-\frac{1}{\epsilon_{\mathrm{UV}}}
\right]
\int_0^1d\xi\,e^{i\xi zP\cdot n}
\nonumber\\
&&\times
\left[
-2\left(\frac{1}{1-\xi}\right)_+
+\xi^2+2\xi+2-\delta(1-\xi)
\right]
+O(\epsilon).
\end{eqnarray}
Quasi results in momentum space:
\begin{eqnarray}
g^{ij}\mathcal{F}^{(1,\mathrm{sail}),\mathrm{unpolar}}_{tijt,g/g}
&=&
\frac{\alpha_s C_A P_z^2}{\pi(x-1)}
\Bigg\{
\big[\theta(x-1)-\theta(-x)\big]
\left[
x^2(x+1)\ln\left|\frac{x-1}{x}\right|
-2x(x-3)-2
\right]
\nonumber\\
&&
+\theta(x)\theta(1-x)
\Bigg[
x^2(x+1)L_{x;1}^{\mathrm{IR}}
+6x^2-6x+2
\Bigg]
\Bigg\}
+O(\epsilon),
\nonumber\\[3mm]
g^{ij}\mathcal{F}^{(1,\mathrm{sail}),\mathrm{unpolar}}_{zijz,g/g}
&=&
\frac{\alpha_s C_A P_z^2}{\pi(x-1)}
\Bigg\{
\big[\theta(x-1)-\theta(-x)\big]
\left[
x^2(x+1)\ln\left|\frac{x-1}{x}\right|
+2x^2-x
\right]
\nonumber\\
&&
+\theta(x)\theta(1-x)
\Bigg[
x^2(x+1)L_{x;1}^{\mathrm{IR}}
+2x^3-2x^2+x
\Bigg]
\Bigg\}
+O(\epsilon),
\nonumber\\[3mm]
g^{ij}\mathcal{F}^{(1,\mathrm{sail}),\mathrm{unpolar}}_{tijz,g/g}
&=&
\frac{\alpha_s C_A P_z^2}{\pi(x-1)}
\Bigg\{
\big[\theta(x-1)-\theta(-x)\big]
\Bigg[
-x^2(1+x)\ln\left|\frac{x-1}{x}\right|
+\frac12-x-x^2
\Bigg]
\nonumber\\
&&
+\theta(x)\theta(1-x)
\Bigg[
-x^2(1+x)L_{x;1}^{\mathrm{IR}}
-\frac12+x-2x^3
\Bigg]
\Bigg\}
+O(\epsilon),
\nonumber\\[3mm]
g^{ij}\mathcal{F}^{(1,\mathrm{sail}),\mathrm{unpolar}}_{\perp ij\perp,g/g}
&=&
\frac{3\alpha_s C_A P_z^2}{\pi}
\Bigg\{
(2x-1)\big[\theta(x-1)-\theta(-x)\big]
\nonumber\\
&&+\theta(x)\theta(1-x)\left[2x(x-1)+1\right]
\Bigg\}
+O(\epsilon).
\end{eqnarray}

Quasi results in coordinate space:
\begin{eqnarray}
g^{ij}F^{(1,\mathrm{sail}),\mathrm{unpolar}}_{tijt,g/g}(z,P_z)
&=&
\frac{g_s^2C_A}{2\pi^2z^2}
\int_0^1d\xi\,
e^{-i\xi zP_z}
\Bigg\{
\left[
3+\frac{3i}{2}(zP_z)
\right]\delta(1-\xi)
\nonumber\\
&&
+(zP_z)^2L_z^{\mathrm{IR}}
\Bigg[
-\left(\frac{1}{1-\xi}\right)_+
+1+\xi+\frac{\xi^2}{2}
-\delta(1-\xi)
\Bigg]
\nonumber\\
&&
-\frac{(zP_z)^2}{2}
\left(
\frac{1}{\epsilon_{\mathrm{UV}}}
-\frac{1}{\epsilon_{\mathrm{IR}}}
\right)\delta(1-\xi)
+(zP_z)^2
\left[
2-\frac{3}{2}\xi^2-2\delta(1-\xi)
\right]
\nonumber\\
&&
+(zP_z)^2
\Bigg[
-2\left(\frac{1}{1-\xi}\right)_+
-2\left(\frac{\ln(1-\xi)}{1-\xi}\right)_+
\Bigg]
\Bigg\}
+O(\epsilon),
\nonumber\\[3mm]
g^{ij}F^{(1,\mathrm{sail}),\mathrm{unpolar}}_{zijz,g/g}(z,P_z)
&=&
\frac{g_s^2C_A}{2\pi^2z^2}
\int_0^1d\xi\,
e^{-i\xi zP_z}
\Bigg\{
\left[
-1+\frac{i}{2}(zP_z)
\right]\delta(1-\xi)
\nonumber\\
&&
+(zP_z)^2L_z^{\mathrm{IR}}
\Bigg[
-\left(\frac{1}{1-\xi}\right)_+
+1+\xi+\frac{\xi^2}{2}
-\frac{1}{2}\delta(1-\xi)
\Bigg]
\nonumber\\
&&
+(zP_z)^2
\left[
1-\xi-\frac{\xi^2}{2}
-\frac{3}{2}\delta(1-\xi)
\right]
\nonumber\\
&&
+(zP_z)^2
\Bigg[
-\left(\frac{1}{1-\xi}\right)_+
-2\left(\frac{\ln(1-\xi)}{1-\xi}\right)_+
\Bigg]
\Bigg\}
+O(\epsilon),
\nonumber\\[3mm]
g^{ij}F^{(1,\mathrm{sail}),\mathrm{unpolar}}_{tijz,g/g}(z,P_z)
&=&
\frac{g_s^2 C_A}{2\pi^2z^2}
\int_0^1d\xi\,e^{-i\xi zP_z}
\Bigg\{
-\frac{i}{2}(zP_z)\delta(1-\xi)
\nonumber\\
&&
+(zP_z)^2L_z^{\mathrm{IR}}
\Bigg[
\left(\frac{1}{1-\xi}\right)_+
-1-\xi-\frac{\xi^2}{2}+\frac34\delta(1-\xi)
\Bigg]
\nonumber\\
&&
+\frac{(zP_z)^2}{4}
\left(\frac{1}{\epsilon_{\mathrm{UV}}}
-\frac{1}{\epsilon_{\mathrm{IR}}}\right)\delta(1-\xi)
\nonumber\\
&&
+(zP_z)^2
\Bigg[
\frac32\left(\frac{1}{1-\xi}\right)_+
+2\left(\frac{\ln(1-\xi)}{1-\xi}\right)_+
\nonumber\\
&&-\frac32+\frac{\xi}{2}+\frac{\xi^2}{2}
+\frac74\delta(1-\xi)
\Bigg]
\Bigg\}
+O(\epsilon),
\nonumber\\[3mm]
g^{ij}F^{(1,\mathrm{sail}),\mathrm{unpolar}}_{\perp ij\perp,g/g}(z,P_z)
&=&
\frac{g_s^2C_A}{2\pi^2z^2}
\int_0^1d\xi\,
e^{-i\xi zP_z}
\Bigg\{
-\left[
6+3i(zP_z)
\right]\delta(1-\xi)
+3(zP_z)^2\xi^2
\Bigg\}
+O(\epsilon).\nonumber\\
\end{eqnarray}

Helicity light-cone result:
\begin{eqnarray}
\epsilon^{ij}F^{(1,\mathrm{sail}),\mathrm{helicity}}_{+ij+,g/g}(zn,P)
&=&
\pm i\frac{\alpha_s C_A}{4\pi}\,
4P_+^2
\left[
\frac{1}{\epsilon_{\mathrm{IR}}}
-\frac{1}{\epsilon_{\mathrm{UV}}}
\right]
\int_0^1d\xi\,e^{i\xi zP\cdot n}
\nonumber\\
&&\times
\left[
-2\left(\frac{1}{1-\xi}\right)_+
+\xi^2+2\xi+2-\delta(1-\xi)
\right]
+O(\epsilon).
\end{eqnarray}
Quasi results in momentum space:
\begin{eqnarray}
\epsilon^{ij}\mathcal{F}^{(1,\mathrm{sail}),\mathrm{helicity}}_{tijz,g/g}
&=&
\epsilon^{ij}\mathcal{F}^{(1,\mathrm{sail}),\mathrm{helicity}}_{zijt,g/g}
\nonumber\\
&=&
\mp i\frac{\alpha_s C_A P_z^2}{2\pi(x-1)}
\Bigg\{
\big[\theta(x-1)-\theta(-x)\big]
\left[
2x^2(x+1)\ln\left|\frac{x-1}{x}\right|
+2x(x+1)-1
\right]
\nonumber\\
&&\quad
+\theta(x)\theta(1-x)
\Bigg[
2x^2(x+1)L_{x;1}^{\mathrm{IR}}
+4x^3-2x+1
\Bigg]
\Bigg\}
+O(\epsilon),
\nonumber\\[3mm]
\epsilon^{ij}\mathcal{F}^{(1,\mathrm{sail}),\mathrm{helicity}}_{ijtz,g/g}
&=&
\mp i\frac{2\alpha_s C_A P_z^2}{\pi}
\Big[
-\theta(x-1)+\theta(-x)
+(1-2x)\theta(x)\theta(1-x)
\Big]
+O(\epsilon),
\nonumber\\[3mm]
\epsilon^{ij}\mathcal{F}^{(1,\mathrm{sail}),\mathrm{helicity}}_{tijt,g/g}
&=&
\mp i\frac{\alpha_s C_A P_z^2}{\pi(x-1)}
\Bigg\{
\big[\theta(x-1)-\theta(-x)\big]
\left[
-x^2(x+1)\ln\left|\frac{x-1}{x}\right|
+2x^2-6x+2
\right]
\nonumber\\
&&\quad
+\theta(x)\theta(1-x)
\Bigg[
-x^2(x+1)L_{x;1}^{\mathrm{IR}}
-6x^2+6x-2
\Bigg]
\Bigg\}
+O(\epsilon),
\nonumber\\[3mm]
\epsilon^{ij}\mathcal{F}^{(1,\mathrm{sail}),\mathrm{helicity}}_{zijz,g/g}
&=&
\mp i\frac{\alpha_s C_A P_z^2}{\pi(x-1)}
\Bigg\{
\big[\theta(x-1)-\theta(-x)\big]
\left[
-x^2(x+1)\ln\left|\frac{x-1}{x}\right|
+x-2x^2
\right]
\nonumber\\
&&\quad
+\theta(x)\theta(1-x)
\Bigg[
-x^2(x+1)L_{x;1}^{\mathrm{IR}}
-2x^3+2x^2-x
\Bigg]
\Bigg\}
+O(\epsilon).
\end{eqnarray}

Quasi results in coordinate space:
\begin{eqnarray}
\epsilon^{ij}F^{(1,\mathrm{sail}),\mathrm{helicity}}_{tijz,g/g}(z,P_z)
&=&
\epsilon^{ij}F^{(1,\mathrm{sail}),\mathrm{helicity}}_{zijt,g/g}(z,P_z)
\nonumber\\
&=&
\mp i\frac{g_s^2C_A}{2\pi^2z^2}
\int_0^1d\xi\,
e^{-i\xi zP_z}
\Bigg\{
\frac{i}{2}(zP_z)\delta(1-\xi)
\nonumber\\
&&
+(zP_z)^2L_z^{\mathrm{IR}}
\Bigg[
-\left(\frac{1}{1-\xi}\right)_+
+1+\xi+\frac{\xi^2}{2}
-\frac{3}{4}\delta(1-\xi)
\Bigg]
\nonumber\\
&&
-\frac{(zP_z)^2}{4}
\left[
\frac{1}{\epsilon_{\mathrm{UV}}}
-\frac{1}{\epsilon_{\mathrm{IR}}}
\right]\delta(1-\xi)
+(zP_z)^2
\left[
\frac{3}{2}-\frac{\xi}{2}-\frac{\xi^2}{2}
-\frac{7}{4}\delta(1-\xi)
\right]
\nonumber\\
&&
+(zP_z)^2
\Bigg[
-\frac{3}{2}\left(\frac{1}{1-\xi}\right)_+
-2\left(\frac{\ln(1-\xi)}{1-\xi}\right)_+
\Bigg]
\Bigg\}
+O(\epsilon),
\nonumber\\[3mm]
\epsilon^{ij}F^{(1,\mathrm{sail}),\mathrm{helicity}}_{ijtz,g/g}(z,P_z)
&=&
\mp i\frac{g_s^2C_A}{\pi^2z^2}
\int_0^1d\xi\,
e^{-i\xi zP_z}
\left[
i(zP_z)\delta(1-\xi)
-(zP_z)^2\xi
\right]
+O(\epsilon),
\nonumber\\[3mm]
\epsilon^{ij}F^{(1,\mathrm{sail}),\mathrm{helicity}}_{tijt,g/g}(z,P_z)
&=&
\mp i\frac{g_s^2C_A}{2\pi^2z^2}
\int_0^1d\xi\,
e^{-i\xi zP_z}
\Bigg\{
\left[-3-\frac{3i}{2}(zP_z)\right]\delta(1-\xi)
\nonumber\\
&&
+(zP_z)^2L_z^{\mathrm{IR}}
\Bigg[
\left(\frac{1}{1-\xi}\right)_+
-1-\xi-\frac{\xi^2}{2}
+\delta(1-\xi)
\Bigg]
\nonumber\\
&&
+\frac{(zP_z)^2}{2}
\left[
\frac{1}{\epsilon_{\mathrm{UV}}}
-\frac{1}{\epsilon_{\mathrm{IR}}}
\right]\delta(1-\xi)
+(zP_z)^2
\left[
-2+\frac{3}{2}\xi^2+2\delta(1-\xi)
\right]
\nonumber\\
&&
+(zP_z)^2
\Bigg[
2\left(\frac{1}{1-\xi}\right)_+
+2\left(\frac{\ln(1-\xi)}{1-\xi}\right)_+
\Bigg]
\Bigg\}
+O(\epsilon),
\nonumber\\[3mm]
\epsilon^{ij}F^{(1,\mathrm{sail}),\mathrm{helicity}}_{zijz,g/g}(z,P_z)
&=&
\mp i\frac{g_s^2C_A}{2\pi^2z^2}
\int_0^1d\xi\,
e^{-i\xi zP_z}
\Bigg\{
\left[1-\frac{i}{2}(zP_z)\right]\delta(1-\xi)
\nonumber\\
&&
+(zP_z)^2L_z^{\mathrm{IR}}
\Bigg[
\left(\frac{1}{1-\xi}\right)_+
-1-\xi-\frac{\xi^2}{2}
+\frac{1}{2}\delta(1-\xi)
\Bigg]
\nonumber\\
&&
+(zP_z)^2
\left[
-1+\xi+\frac{\xi^2}{2}
+\frac{3}{2}\delta(1-\xi)
\right]
\nonumber\\
&&
+(zP_z)^2
\Bigg[
\left(\frac{1}{1-\xi}\right)_+
+2\left(\frac{\ln(1-\xi)}{1-\xi}\right)_+
\Bigg]
\Bigg\}
+O(\epsilon).
\end{eqnarray}

Transversity light-cone result:
\begin{eqnarray}
F^{(1,\mathrm{sail}),\mathrm{trans}}_{+ij+,g/g}(zn,P)
&=&
\frac{\alpha_s C_A}{4\pi}\,
2P_+^2s_{ij}
\left[
\frac{1}{\epsilon_{\mathrm{IR}}}
-\frac{1}{\epsilon_{\mathrm{UV}}}
\right]
\int_0^1d\xi\,e^{i\xi zP\cdot n}
\nonumber\\
&&\times
\left[
2\left(\frac{1}{1-\xi}\right)_+
-\xi^2-2\xi-2+\delta(1-\xi)
\right]
+O(\epsilon).
\end{eqnarray}
Quasi results in momentum space:
\begin{eqnarray}
\mathcal{F}^{(1,\mathrm{sail}),\mathrm{trans}}_{tijt,g/g}
&=&
\frac{\alpha_s C_A P_z^2}{2\pi(x-1)}s_{ij}
\Bigg\{
\big[\theta(x-1)-\theta(-x)\big]
\left[
-x^2(x+1)\ln\left|\frac{x-1}{x}\right|
+2x(x-3)+2
\right]
\nonumber\\
&&\quad
-\theta(x)\theta(1-x)
\Bigg[
x^2(x+1)L_{x;1}^{\mathrm{IR}}
+6x(x-1)+2
\Bigg]
\Bigg\}
+O(\epsilon),
\nonumber\\[3mm]
\mathcal{F}^{(1,\mathrm{sail}),\mathrm{trans}}_{zijz,g/g}
&=&
\frac{\alpha_s C_A P_z^2}{2\pi(x-1)}s_{ij}
\Bigg\{
\big[\theta(x-1)-\theta(-x)\big]
\left[
-x^2(x+1)\ln\left|\frac{x-1}{x}\right|
+x-2x^2
\right]
\nonumber\\
&&\quad
+\theta(x)\theta(1-x)
\Bigg[
-x^2(x+1)L_{x;1}^{\mathrm{IR}}
-2x^3+2x^2-x
\Bigg]
\Bigg\}
+O(\epsilon),
\nonumber\\[3mm]
\mathcal{F}^{(1,\mathrm{sail}),\mathrm{trans}}_{tijz,g/g}
&=&
\frac{\alpha_s C_A P_z^2}{4\pi(x-1)}s_{ij}
\Bigg\{
\big[\theta(x-1)-\theta(-x)\big]
\left[
2x^2(x+1)\ln\left|\frac{x-1}{x}\right|
+2x^2+2x-1
\right]
\nonumber\\
&&\quad
+\theta(x)\theta(1-x)
\Bigg[
2x^2(x+1)L_{x;1}^{\mathrm{IR}}
+4x^3-2x+1
\Bigg]
\Bigg\}
+O(\epsilon).
\end{eqnarray}

Quasi results in coordinate space:
\begin{eqnarray}
F^{(1,\mathrm{sail}),\mathrm{trans}}_{tijt,g/g}(z,P_z)
&=&
\frac{g_s^2C_A}{2\pi^2z^2}\,s_{ij}
\int_0^1d\xi\,
e^{-i\xi zP_z}
\Bigg\{
-\left[
\frac{3}{2}+\frac{3i}{4}(zP_z)
\right]\delta(1-\xi)
\nonumber\\
&&
+(zP_z)^2L_z^{\mathrm{IR}}
\Bigg[
\frac{1}{2}\left(\frac{1}{1-\xi}\right)_+
-\frac{1}{2}
-\frac{\xi}{2}
-\frac{\xi^2}{4}
+\frac{1}{2}\delta(1-\xi)
\Bigg]
\nonumber\\
&&
+\frac{(zP_z)^2}{4}
\left(
\frac{1}{\epsilon_{\mathrm{UV}}}
-\frac{1}{\epsilon_{\mathrm{IR}}}
\right)\delta(1-\xi)
+(zP_z)^2
\left[
-1+\frac{3}{4}\xi^2+\delta(1-\xi)
\right]
\nonumber\\
&&
+(zP_z)^2
\Bigg[
\left(\frac{1}{1-\xi}\right)_+
+\left(\frac{\ln(1-\xi)}{1-\xi}\right)_+
\Bigg]
\Bigg\}
+O(\epsilon),
\nonumber\\[3mm]
F^{(1,\mathrm{sail}),\mathrm{trans}}_{zijz,g/g}(z,P_z)
&=&
\frac{g_s^2C_A}{2\pi^2z^2}\,s_{ij}
\int_0^1d\xi\,
e^{-i\xi zP_z}
\Bigg\{
\left[
\frac{1}{2}-\frac{i}{4}(zP_z)
\right]\delta(1-\xi)
\nonumber\\
&&
+(zP_z)^2L_z^{\mathrm{IR}}
\Bigg[
\frac{1}{2}\left(\frac{1}{1-\xi}\right)_+
-\frac{1}{2}
-\frac{\xi}{2}
-\frac{\xi^2}{4}
+\frac{1}{4}\delta(1-\xi)
\Bigg]
\nonumber\\
&&
+(zP_z)^2
\left[
-\frac{1}{2}+\frac{\xi}{2}+\frac{\xi^2}{4}
+\frac{3}{4}\delta(1-\xi)
\right]
\nonumber\\
&&
+(zP_z)^2
\Bigg[
\frac{1}{2}\left(\frac{1}{1-\xi}\right)_+
+\left(\frac{\ln(1-\xi)}{1-\xi}\right)_+
\Bigg]
\Bigg\}
+O(\epsilon),
\nonumber\\[3mm]
F^{(1,\mathrm{sail}),\mathrm{trans}}_{tijz,g/g}(z,P_z)
&=&
\frac{g_s^2C_A}{2\pi^2z^2}\,s_{ij}
\int_0^1d\xi\,
e^{-i\xi zP_z}
\Bigg\{
\frac{i}{4}(zP_z)\delta(1-\xi)
\nonumber\\
&&
+(zP_z)^2L_z^{\mathrm{IR}}
\Bigg[
-\frac{1}{2}\left(\frac{1}{1-\xi}\right)_+
+\frac{1}{2}
+\frac{\xi}{2}
+\frac{\xi^2}{4}
-\frac{3}{8}\delta(1-\xi)
\Bigg]
\nonumber\\
&&
-\frac{(zP_z)^2}{8}
\left(
\frac{1}{\epsilon_{\mathrm{UV}}}
-\frac{1}{\epsilon_{\mathrm{IR}}}
\right)\delta(1-\xi)
+(zP_z)^2
\left[
\frac{3}{4}-\frac{\xi}{4}-\frac{\xi^2}{4}
-\frac{7}{8}\delta(1-\xi)
\right]
\nonumber\\
&&
+(zP_z)^2
\Bigg[
-\frac{3}{4}\left(\frac{1}{1-\xi}\right)_+
-\left(\frac{\ln(1-\xi)}{1-\xi}\right)_+
\Bigg]
\Bigg\}
+O(\epsilon).
\end{eqnarray}

\paragraph{Wilson-Line Self-Energy Diagram.}

The one-loop Wilson-line self-energy contribution is
\begin{eqnarray}
F^{(1,\mathrm{self})}_{\alpha ij\beta,g/g}
&=&
ig_s^2C_A\mu^{2\epsilon}
\int\frac{d^d k}{(2\pi)^d}
e^{ik\cdot z}
\frac{
\epsilon^\lambda_{\mu_1}
\epsilon^{*\lambda}_{\mu_2}
}{
[(P-k)^2+i\epsilon]
[(P-k)\cdot n_w]^2
}
\nonumber\\
&&\times
\Bigg[
(n_\alpha\cdot P)(n_\beta\cdot P)
g_i^{\mu_1}g_j^{\mu_2}n_w^2
\nonumber\\
&&\qquad
-(n_w\cdot(P-k))(n_w\cdot n_\alpha)(n_\beta\cdot P)
g_i^{\mu_1}g_j^{\mu_2}
\nonumber\\
&&\qquad
-(n_\alpha\cdot P)(n_w\cdot(P-k))(n_w\cdot n_\beta)
g_i^{\mu_1}g_j^{\mu_2}
\nonumber\\
&&\qquad
+(n_w\cdot(P-k))^2
\left(
n_\alpha^{\mu_1}g_i^\mu
-g_i^{\mu_1}n_\alpha^\mu
\right)
\left(
g_{\mu j}n_\beta^{\mu_2}
-(n_\beta)_\mu g_j^{\mu_2}
\right)
\Bigg].
\end{eqnarray}

Unpolarized light-cone result:
\begin{eqnarray}
F^{(1,\mathrm{self}),\mathrm{unpolar}}_{+ij+,g/g}(zn,P)
&=&
0 .
\end{eqnarray}
Quasi results in momentum space:
\begin{eqnarray}
g^{ij}\mathcal{F}^{(1,\mathrm{self}),\mathrm{unpolar}}_{tijt,g/g}
&=&
\frac{\alpha_s C_A P_z^2}{\pi}
\frac{x(x-2)}{x-1}
\big[\theta(x-1)-\theta(1-x)\big]
+O(\epsilon),
\nonumber\\[3mm]
g^{ij}\mathcal{F}^{(1,\mathrm{self}),\mathrm{unpolar}}_{zijz,g/g}
&=&
\frac{\alpha_s C_A P_z^2}{\pi}
\frac{x^2}{x-1}
\big[\theta(1-x)-\theta(x-1)\big]
+O(\epsilon),
\nonumber\\[3mm]
g^{ij}\mathcal{F}^{(1,\mathrm{self}),\mathrm{unpolar}}_{tijz,g/g}
&=&
\frac{\alpha_s C_A P_z^2}{\pi}
\frac{x}{|x-1|}
+O(\epsilon),
\nonumber\\[3mm]
g^{ij}\mathcal{F}^{(1,\mathrm{self}),\mathrm{unpolar}}_{\perp ij\perp,g/g}
&=&
-\frac{2\alpha_s C_A P_z^2}{\pi}
(x-1)\big[\theta(x-1)-\theta(1-x)\big]
+O(\epsilon).
\end{eqnarray}

Quasi results in coordinate space:
\begin{eqnarray}
g^{ij}F^{(1,\mathrm{self}),\mathrm{unpolar}}_{tijt,g/g}(z,P_z)
&=&
\frac{g_s^2C_A}{2\pi^2z^2}
\int_0^1d\xi\,
e^{-i\xi zP_z}
\Bigg\{
\frac{1}{2}(zP_z)^2
\left[
L_z^{\mathrm{UV}}+2
\right]
-1
\Bigg\}
\delta(1-\xi)+O(\epsilon),
\nonumber\\[3mm]
g^{ij}F^{(1,\mathrm{self}),\mathrm{unpolar}}_{zijz,g/g}(z,P_z)
&=&
\frac{g_s^2C_A}{2\pi^2z^2}
\int_0^1d\xi\,
e^{-i\xi zP_z}
\Bigg\{
\frac{1}{2}(zP_z)^2
\left[
L_z^{\mathrm{UV}}+2
\right]
+2i(zP_z)+1
\Bigg\}
\delta(1-\xi)\nonumber\\
&&+O(\epsilon),
\nonumber\\[3mm]
g^{ij}F^{(1,\mathrm{self}),\mathrm{unpolar}}_{tijz,g/g}(z,P_z)
&=&
\frac{g_s^2 C_A}{2\pi^2z^2}
e^{-izP_z}
\left[
-\frac12(zP_z)^2\left(L_z^{\mathrm{UV}}+2\right)
-i(zP_z)
\right]+O(\epsilon),
\nonumber\\[3mm]
g^{ij}F^{(1,\mathrm{self}),\mathrm{unpolar}}_{\perp ij\perp,g/g}(z,P_z)
&=&
\frac{g_s^2C_A}{\pi^2z^2}
\int_0^1d\xi\,
e^{-i\xi zP_z}\,
\delta(1-\xi)+O(\epsilon).
\end{eqnarray}

Helicity light-cone result:
\begin{eqnarray}
\epsilon^{ij}F^{(1,\mathrm{self}),\mathrm{helicity}}_{+ij+,g/g}(zn,P)
&=&
0 .
\end{eqnarray}
Quasi results in momentum space:
\begin{eqnarray}
\epsilon^{ij}\mathcal{F}^{(1,\mathrm{self}),\mathrm{helicity}}_{tijz,g/g}
&=&
\epsilon^{ij}\mathcal{F}^{(1,\mathrm{self}),\mathrm{helicity}}_{zijt,g/g}
\nonumber\\
&=&
\mp i\frac{\alpha_s C_A P_z^2}{\pi}
\frac{x}{x-1}
\big[\theta(1-x)-\theta(x-1)\big]
+O(\epsilon),
\nonumber\\[3mm]
\epsilon^{ij}\mathcal{F}^{(1,\mathrm{self}),\mathrm{helicity}}_{ijtz,g/g}
&=&
0,
\nonumber\\[3mm]
\epsilon^{ij}\mathcal{F}^{(1,\mathrm{self}),\mathrm{helicity}}_{tijt,g/g}
&=&
\mp i\frac{\alpha_s C_A P_z^2}{\pi}
\frac{x(x-2)}{x-1}
\big[\theta(1-x)-\theta(x-1)\big]
+O(\epsilon),
\nonumber\\[3mm]
\epsilon^{ij}\mathcal{F}^{(1,\mathrm{self}),\mathrm{helicity}}_{zijz,g/g}
&=&
\mp i\frac{\alpha_s C_A P_z^2}{\pi}
\frac{x^2}{x-1}
\big[\theta(x-1)-\theta(1-x)\big]
+O(\epsilon).
\end{eqnarray}

Quasi results in coordinate space:
\begin{eqnarray}
\epsilon^{ij}F^{(1,\mathrm{self}),\mathrm{helicity}}_{tijz,g/g}(z,P_z)
&=&
\epsilon^{ij}F^{(1,\mathrm{self}),\mathrm{helicity}}_{zijt,g/g}(z,P_z)
\nonumber\\
&=&
\mp i\frac{g_s^2C_A}{2\pi^2z^2}
\int_0^1d\xi\,
e^{-i\xi zP_z}
\Bigg[
\frac{1}{2}(zP_z)^2
\left(
L_z^{\mathrm{UV}}+2
\right)
+i(zP_z)
\Bigg]
\delta(1-\xi)+O(\epsilon),
\nonumber\\[3mm]
\epsilon^{ij}F^{(1,\mathrm{self}),\mathrm{helicity}}_{ijtz,g/g}(z,P_z)
&=&
0,
\nonumber\\[3mm]
\epsilon^{ij}F^{(1,\mathrm{self}),\mathrm{helicity}}_{tijt,g/g}(z,P_z)
&=&
\mp i\frac{g_s^2C_A}{2\pi^2z^2}
\int_0^1d\xi\,
e^{-i\xi zP_z}
\Bigg[
1-\frac{1}{2}(zP_z)^2
\left(
L_z^{\mathrm{UV}}+2
\right)
\Bigg]
\delta(1-\xi)+O(\epsilon),
\nonumber\\[3mm]
\epsilon^{ij}F^{(1,\mathrm{self}),\mathrm{helicity}}_{zijz,g/g}(z,P_z)
&=&
\mp i\frac{g_s^2C_A}{2\pi^2z^2}
\int_0^1d\xi\,
e^{-i\xi zP_z}
\Bigg[
-1-2i(zP_z)-\frac{1}{2}(zP_z)^2
\left(
L_z^{\mathrm{UV}}+2
\right)
\Bigg]
\delta(1-\xi)
\nonumber\\
&&+O(\epsilon).
\end{eqnarray}

Transversity light-cone result:
\begin{eqnarray}
F^{(1,\mathrm{self}),\mathrm{trans}}_{+ij+,g/g}(zn,P)
&=&
0 .
\end{eqnarray}
Quasi results in momentum space:
\begin{eqnarray}
\mathcal{F}^{(1,\mathrm{self}),\mathrm{trans}}_{tijt,g/g}
&=&
\frac{\alpha_s C_A P_z^2}{2\pi}s_{ij}
\frac{x(x-2)}{x-1}
\big[\theta(1-x)-\theta(x-1)\big]
+O(\epsilon),
\nonumber\\[3mm]
\mathcal{F}^{(1,\mathrm{self}),\mathrm{trans}}_{zijz,g/g}
&=&
\frac{\alpha_s C_A P_z^2}{2\pi}s_{ij}
\frac{x^2}{x-1}
\big[\theta(x-1)-\theta(1-x)\big]
+O(\epsilon),
\nonumber\\[3mm]
\mathcal{F}^{(1,\mathrm{self}),\mathrm{trans}}_{tijz,g/g}
&=&
\frac{\alpha_s C_A P_z^2}{2\pi}s_{ij}
\frac{x}{x-1}
\big[\theta(1-x)-\theta(x-1)\big]
+O(\epsilon).
\end{eqnarray}

Quasi results in coordinate space:
\begin{eqnarray}
F^{(1,\mathrm{self}),\mathrm{trans}}_{tijt,g/g}(z,P_z)
&=&
\frac{g_s^2C_A}{2\pi^2z^2}\,
s_{ij}
\int_0^1d\xi\,
e^{-i\xi zP_z}
\Bigg\{
\frac{1}{2}
-\frac{1}{4}(zP_z)^2
\left[
L_z^{\mathrm{UV}}+2
\right]
\Bigg\}
\delta(1-\xi)+O(\epsilon),
\nonumber\\[3mm]
F^{(1,\mathrm{self}),\mathrm{trans}}_{zijz,g/g}(z,P_z)
&=&
\frac{g_s^2C_A}{2\pi^2z^2}\,
s_{ij}
\int_0^1d\xi\,
e^{-i\xi zP_z}
\Bigg\{
-\frac{1}{4}(zP_z)^2
\left[
L_z^{\mathrm{UV}}+2
\right]
-i(zP_z)-\frac{1}{2}
\Bigg\}
\delta(1-\xi)\nonumber\\
&&+O(\epsilon),
\nonumber\\[3mm]
F^{(1,\mathrm{self}),\mathrm{trans}}_{tijz,g/g}(z,P_z)
&=&
\frac{g_s^2C_A}{2\pi^2z^2}\,
s_{ij}
\int_0^1d\xi\,
e^{-i\xi zP_z}
\Bigg[
\frac{1}{4}(zP_z)^2
\left(
L_z^{\mathrm{UV}}+2
\right)
+\frac{i}{2}(zP_z)
\Bigg]
\delta(1-\xi)\nonumber\\
&&+O(\epsilon).
\end{eqnarray}

\paragraph{Four-Gluon Diagram.}

The one-loop four-gluon contribution is
\begin{eqnarray}
F^{(1,4g)}_{\alpha ij\beta,g/g}
&=&
\frac{i}{2}g_s^2C_A\mu^{2\epsilon}
\int\frac{d^d k}{(2\pi)^d}
e^{ik\cdot z}
\frac{
\epsilon^\lambda_{\mu_1}
\epsilon^{*\lambda}_{\mu_2}
}{
(k^2+i\epsilon)^2
}
\nonumber\\
&&\times
\Big[
\left(
g^{\nu_1\nu_2}g^{\mu_1\mu_2}
-g^{\mu_2\nu_1}g^{\mu_1\nu_2}
\right)
+
\left(
g^{\nu_1\nu_2}g^{\mu_1\mu_2}
-g^{\mu_1\nu_1}g^{\mu_2\nu_2}
\right)
\Big]
\nonumber\\
&&\times
\left[
(k\cdot n_\alpha)g_{\nu_2 i}
-(n_\alpha)_{\nu_2}k_i
\right]
\left[
(n_\beta)_{\nu_1}k_j
-(k\cdot n_\beta)g_{\nu_1 j}
\right].
\end{eqnarray}

Unpolarized light-cone result:
\begin{eqnarray}
g^{ij}F^{(1,4g),\mathrm{unpolar}}_{+ij+,g/g}(zn,P)
&=&
0.
\end{eqnarray}
Quasi results in momentum space:
\begin{eqnarray}
g^{ij}\mathcal{F}^{(1,4g),\mathrm{unpolar}}_{tijt,g/g}
&=&
-\frac{3\alpha_s C_A P_z^2}{2\pi}
x\big[\theta(x)-\theta(-x)\big]
+O(\epsilon),
\nonumber\\[3mm]
g^{ij}\mathcal{F}^{(1,4g),\mathrm{unpolar}}_{zijz,g/g}
&=&
\frac{\alpha_s C_A P_z^2}{2\pi}
x\big[\theta(x)-\theta(-x)\big]
+O(\epsilon),
\nonumber\\[3mm]
g^{ij}\mathcal{F}^{(1,4g),\mathrm{unpolar}}_{tijz,g/g}
&=&0,
\nonumber\\[3mm]
g^{ij}\mathcal{F}^{(1,4g),\mathrm{unpolar}}_{\perp ij\perp,g/g}
&=&
\frac{\alpha_s C_A P_z^2}{\pi}
x\big[\theta(x)-\theta(-x)\big]
+O(\epsilon).
\end{eqnarray}

Quasi results in coordinate space:
\begin{eqnarray}
g^{ij}F^{(1,4g),\mathrm{unpolar}}_{tijt,g/g}(z,P_z)
&=&
\frac{g_s^2C_A}{2\pi^2z^2}
\int_0^1d\xi\,
e^{-i\xi zP_z}\,
\frac{3}{2}\delta(\xi)
+O(\epsilon),
\nonumber\\[3mm]
g^{ij}F^{(1,4g),\mathrm{unpolar}}_{zijz,g/g}(z,P_z)
&=&
-\frac{g_s^2C_A}{2\pi^2z^2}
\int_0^1d\xi\,
e^{-i\xi zP_z}\,
\frac{1}{2}\delta(\xi)
+O(\epsilon),
\nonumber\\[3mm]
g^{ij}F^{(1,4g),\mathrm{unpolar}}_{tijz,g/g}(z,P_z)
&=&0,
\nonumber\\[3mm]
g^{ij}F^{(1,4g),\mathrm{unpolar}}_{\perp ij\perp,g/g}(z,P_z)
&=&
-\frac{g_s^2C_A}{2\pi^2z^2}
\int_0^1d\xi\,
e^{-i\xi zP_z}\,
\delta(\xi)
+O(\epsilon).
\end{eqnarray}

Helicity light-cone result:
\begin{eqnarray}
\epsilon^{ij}F^{(1,4g),\mathrm{helicity}}_{+ij+,g/g}(zn,P)
&=&
0.
\end{eqnarray}
Quasi results in momentum space:
\begin{eqnarray}
\epsilon^{ij}\mathcal{F}^{(1,4g),\mathrm{helicity}}_{tijz,g/g}
&=&
\epsilon^{ij}\mathcal{F}^{(1,4g),\mathrm{helicity}}_{zijt,g/g}
=0,
\nonumber\\
\epsilon^{ij}\mathcal{F}^{(1,4g),\mathrm{helicity}}_{ijtz,g/g}
&=&
0,
\nonumber\\
\epsilon^{ij}\mathcal{F}^{(1,4g),\mathrm{helicity}}_{tijt,g/g}
&=&
0,
\nonumber\\
\epsilon^{ij}\mathcal{F}^{(1,4g),\mathrm{helicity}}_{zijz,g/g}
&=&
0.
\end{eqnarray}

Quasi results in coordinate space:
\begin{eqnarray}
\epsilon^{ij}F^{(1,4g),\mathrm{helicity}}_{tijz,g/g}(z,P_z)
&=&
\epsilon^{ij}F^{(1,4g),\mathrm{helicity}}_{zijt,g/g}(z,P_z)
=0,
\nonumber\\
\epsilon^{ij}F^{(1,4g),\mathrm{helicity}}_{ijtz,g/g}(z,P_z)
&=&
0,
\nonumber\\
\epsilon^{ij}F^{(1,4g),\mathrm{helicity}}_{tijt,g/g}(z,P_z)
&=&
0,
\nonumber\\
\epsilon^{ij}F^{(1,4g),\mathrm{helicity}}_{zijz,g/g}(z,P_z)
&=&
0.
\end{eqnarray}

Transversity light-cone result:
\begin{eqnarray}
F^{(1,4g),\mathrm{trans}}_{+ij+,g/g}(zn,P)
&=&
0.
\end{eqnarray}
Quasi results in momentum space:
\begin{eqnarray}
\mathcal{F}^{(1,4g),\mathrm{trans}}_{tijt,g/g}
&=&
-\frac{\alpha_s C_A P_z^2}{4\pi}s_{ij}
x\big[\theta(x)-\theta(-x)\big]
+O(\epsilon),
\nonumber\\[3mm]
\mathcal{F}^{(1,4g),\mathrm{trans}}_{zijz,g/g}
&=&
-\frac{\alpha_s C_A P_z^2}{4\pi}s_{ij}
x\big[\theta(x)-\theta(-x)\big]
+O(\epsilon),
\nonumber\\[3mm]
\mathcal{F}^{(1,4g),\mathrm{trans}}_{tijz,g/g}
&=&
0.
\end{eqnarray}

Quasi results in coordinate space:
\begin{eqnarray}
F^{(1,4g),\mathrm{trans}}_{tijt,g/g}(z,P_z)
&=&
\frac{g_s^2C_A}{2\pi^2z^2}\,
s_{ij}
\int_0^1d\xi\,
e^{-i\xi zP_z}\,
\frac{1}{4}\delta(\xi)
+O(\epsilon),
\nonumber\\[3mm]
F^{(1,4g),\mathrm{trans}}_{zijz,g/g}(z,P_z)
&=&
\frac{g_s^2C_A}{2\pi^2z^2}\,
s_{ij}
\int_0^1d\xi\,
e^{-i\xi zP_z}\,
\frac{1}{4}\delta(\xi)
+O(\epsilon),
\nonumber\\[3mm]
F^{(1,4g),\mathrm{trans}}_{tijz,g/g}(z,P_z)
&=&
0.
\end{eqnarray}

\paragraph{External-Leg Self-Energy.}

For each polarization projection $X$, the external-leg correction is proportional to the corresponding tree-level matrix element:
\begin{eqnarray}
F^{(1,\mathrm{ext}),X}_{\alpha ij\beta,g/g}
&=&
\frac{\alpha_s}{4\pi}
\left(
\frac{5}{3}C_A-\frac{4}{3}T_Fn_f
\right)
\left(
\frac{1}{\epsilon_{\mathrm{UV}}}
-\frac{1}{\epsilon_{\mathrm{IR}}}
\right)
F^{(0),X}_{\alpha ij\beta,g/g}.
\end{eqnarray}
The same relation holds in momentum space and for the crossed contribution.

\subsection{Summed Results and Local Normalization}

For the unpolarized projection, the light-cone coordinate-space result, including the crossed contribution, is
\begin{eqnarray}
g^{ij}F^{(1),\mathrm{unpolar}}_{+ij+,g/g}(zn,P)
&=&
\frac{g_s^2C_A P_+^2}{2\pi^2}
\left[
\frac{1}{\epsilon_{\mathrm{IR}}}
-\frac{1}{\epsilon_{\mathrm{UV}}}
\right]
\int_0^1d\xi\,
\left[
e^{i\xi zP\cdot n}+e^{-i\xi zP\cdot n}
\right]
\nonumber\\
&&\times
\Bigg[
-\left(\frac{1}{1-\xi}\right)_+
+\xi^3-\xi^2+2\xi
-\left(
\frac{11}{12}-\frac{T_Fn_f}{3C_A}
\right)\delta(1-\xi)
\Bigg]
+O(\epsilon).\nonumber\\
\end{eqnarray}
The quasi coordinate-space results, including the crossed contributions, can be written, after integration by parts, as
\begin{eqnarray}
g^{ij}F^{(1),\mathrm{unpolar}}_{tijt,g/g}(z,P_z)
&=&
\frac{g_s^2C_A P_z^2}{2\pi^2}
\int_0^1d\xi\,
\left[
e^{-i\xi zP_z}+e^{+i\xi zP_z}
\right]
\nonumber\\
&&\times
\Bigg\{
L_z^{\mathrm{IR}}
\Bigg[
-\left(\frac{1}{1-\xi}\right)_+
+\xi^3-\xi^2+2\xi
-\frac{1}{2}\delta(1-\xi)
\Bigg]
\nonumber\\
&&
+\left(
\frac{5}{12}-\frac{T_Fn_f}{3C_A}
\right)
\left[
\frac{1}{\epsilon_{\mathrm{UV}}}
-\frac{1}{\epsilon_{\mathrm{IR}}}
\right]\delta(1-\xi)
\nonumber\\
&&-2\xi^3+3\xi^2-3\xi+4
-\delta(1-\xi)
\nonumber\\
&&
-2\left(\frac{1}{1-\xi}\right)_+
-2\left(
\frac{\ln(1-\xi)}{1-\xi}
\right)_+
\Bigg\}+O(\epsilon),
\nonumber\\[3mm]
g^{ij}F^{(1),\mathrm{unpolar}}_{zijz,g/g}(z,P_z)
&=&
\frac{g_s^2C_A P_z^2}{2\pi^2}
\int_0^1d\xi\,
\left[
e^{-i\xi zP_z}+e^{+i\xi zP_z}
\right]
\nonumber\\
&&\times
\Bigg\{
L_z^{\mathrm{IR}}
\Bigg[
-\left(\frac{1}{1-\xi}\right)_+
+\xi^3-\xi^2+2\xi
\Bigg]
\nonumber\\
&&
+\left(
\frac{11}{12}-\frac{T_Fn_f}{3C_A}
\right)
\left[
\frac{1}{\epsilon_{\mathrm{UV}}}
-\frac{1}{\epsilon_{\mathrm{IR}}}
\right]\delta(1-\xi)
\nonumber\\
&&-2\xi^3+3\xi^2-2\xi+3
-\frac{1}{2}\delta(1-\xi)
\nonumber\\
&&
-\left(\frac{1}{1-\xi}\right)_+
-2\left(
\frac{\ln(1-\xi)}{1-\xi}
\right)_+
\Bigg\}+O(\epsilon),
\nonumber\\[3mm]
g^{ij}F^{(1),\mathrm{unpolar}}_{tijz,g/g}(z,P_z)
&=&
\frac{g_s^2 C_A P_z^2}{2\pi^2}
\int_0^1d\xi\,
\left[e^{-i\xi zP_z}+e^{+i\xi zP_z}\right]
\nonumber\\
&&\times
\Bigg\{
L_z^{\mathrm{IR}}
\Bigg[
\left(\frac{1}{1-\xi}\right)_+
-\xi^3+\xi^2-2\xi+\frac14\delta(1-\xi)
\Bigg]
\nonumber\\
&&
-\left(\frac23-\frac{T_Fn_f}{3C_A}\right)
\left(\frac{1}{\epsilon_{\mathrm{UV}}}
-\frac{1}{\epsilon_{\mathrm{IR}}}\right)\delta(1-\xi)
\nonumber\\
&&
+\frac32\left(\frac{1}{1-\xi}\right)_+
+2\left(\frac{\ln(1-\xi)}{1-\xi}\right)_+
\nonumber\\
&&+\frac53\xi^3-2\xi^2+\frac32\xi-\frac{19}{6}
+\frac34\delta(1-\xi)
\Bigg\}+O(\epsilon),
\nonumber\\[3mm]
g^{ij}F^{(1),\mathrm{unpolar}}_{\perp ij\perp,g/g}(z,P_z)
&=&
\frac{g_s^2C_A P_z^2}{2\pi^2}
\int_0^1d\xi\,
\left[
e^{-i\xi zP_z}+e^{+i\xi zP_z}
\right]
\Bigg[
\frac{4}{3}\xi^3-2\xi^2+2\xi-\frac{4}{3}
\Bigg]\nonumber\\
&&+O(\epsilon).
\end{eqnarray}
For the leading-twist combination
\(g^{ij}F^{(1),\mathrm{unpolar}}_{tijt,g/g}
+g^{ij}F^{(1),\mathrm{unpolar}}_{\perp ij\perp,g/g}\),
our finite terms agree with Eq.~(128) of Ref.~\cite{MonahanNeumann2026}.
The difference from Eq.~(4.2) of Ref.~\cite{Balitsky2022Unpolar}
is the finite contribution of an evanescent operator omitted in that calculation,
as identified in Eqs.~(131)--(133) of Ref.~\cite{MonahanNeumann2026}.

For the helicity projection, the crossed contribution enters with a minus sign. The light-cone coordinate-space result is
\begin{eqnarray}
\epsilon^{ij}F^{(1),\mathrm{helicity}}_{+ij+,g/g}(zn,P)
&=&
\pm i\frac{g_s^2C_A P_+^2}{2\pi^2}
\left[
\frac{1}{\epsilon_{\mathrm{IR}}}
-\frac{1}{\epsilon_{\mathrm{UV}}}
\right]
\int_0^1d\xi\,
\left[
e^{i\xi zP\cdot n}-e^{-i\xi zP\cdot n}
\right]
\nonumber\\
&&\times
\Bigg[
-\left(\frac{1}{1-\xi}\right)_+
+1-\xi+2\xi^2
-\left(
\frac{11}{12}-\frac{T_Fn_f}{3C_A}
\right)\delta(1-\xi)
\Bigg]
+O(\epsilon).\nonumber\\
\end{eqnarray}
The quasi coordinate-space results, including the crossed contributions, are
\begin{eqnarray}
\epsilon^{ij}F^{(1),\mathrm{helicity}}_{tijz,g/g}(z,P_z)
&=&
\epsilon^{ij}F^{(1),\mathrm{helicity}}_{zijt,g/g}(z,P_z)
\nonumber\\
&=&
\mp i\frac{g_s^2C_A P_z^2}{2\pi^2}
\int_0^1d\xi\,
\left[
e^{-i\xi zP_z}-e^{+i\xi zP_z}
\right]
\nonumber\\
&&\times
\Bigg\{
L_z^{\mathrm{IR}}
\Bigg[
-\left(\frac{1}{1-\xi}\right)_+
+1-\xi+2\xi^2
-\frac{1}{4}\delta(1-\xi)
\Bigg]
\nonumber\\
&&
+\left(
\frac{2}{3}-\frac{T_Fn_f}{3C_A}
\right)
\left[
\frac{1}{\epsilon_{\mathrm{UV}}}
-\frac{1}{\epsilon_{\mathrm{IR}}}
\right]\delta(1-\xi)
+\frac{3}{2}+\frac{3}{2}\xi-\xi^2
-\frac{3}{4}\delta(1-\xi)
\nonumber\\
&&
-\frac{3}{2}\left(\frac{1}{1-\xi}\right)_+
-2\left(
\frac{\ln(1-\xi)}{1-\xi}
\right)_+
\Bigg\}
+O(\epsilon),
\nonumber\\[3mm]
\epsilon^{ij}F^{(1),\mathrm{helicity}}_{ijtz,g/g}(z,P_z)
&=&
\mp i\frac{g_s^2C_A P_z^2}{\pi^2}
\int_0^1d\xi\,
\left[
e^{-i\xi zP_z}-e^{+i\xi zP_z}
\right]
\xi(1-\xi)
+O(\epsilon),
\nonumber\\[3mm]
\epsilon^{ij}F^{(1),\mathrm{helicity}}_{tijt,g/g}(z,P_z)
&=&
\mp i\frac{g_s^2C_A P_z^2}{2\pi^2}
\int_0^1d\xi\,
\left[
e^{-i\xi zP_z}-e^{+i\xi zP_z}
\right]
\nonumber\\
&&\times
\Bigg\{
L_z^{\mathrm{IR}}
\Bigg[
\left(\frac{1}{1-\xi}\right)_+
-1+\xi-2\xi^2
+\frac{1}{2}\delta(1-\xi)
\Bigg]
\nonumber\\
&&
+\left(
-\frac{5}{12}+\frac{T_Fn_f}{3C_A}
\right)
\left[
\frac{1}{\epsilon_{\mathrm{UV}}}
-\frac{1}{\epsilon_{\mathrm{IR}}}
\right]\delta(1-\xi)
-2-\xi+\xi^2
+\delta(1-\xi)
\nonumber\\
&&
+2\left(\frac{1}{1-\xi}\right)_+
+2\left(
\frac{\ln(1-\xi)}{1-\xi}
\right)_+
\Bigg\}
+O(\epsilon),
\nonumber\\[3mm]
\epsilon^{ij}F^{(1),\mathrm{helicity}}_{zijz,g/g}(z,P_z)
&=&
\mp i\frac{g_s^2C_A P_z^2}{2\pi^2}
\int_0^1d\xi\,
\left[
e^{-i\xi zP_z}-e^{+i\xi zP_z}
\right]
\nonumber\\
&&\times
\Bigg\{
L_z^{\mathrm{IR}}
\Bigg[
\left(\frac{1}{1-\xi}\right)_+
-1+\xi-2\xi^2
\Bigg]
\nonumber\\
&&
+\left(
-\frac{11}{12}+\frac{T_Fn_f}{3C_A}
\right)
\left[
\frac{1}{\epsilon_{\mathrm{UV}}}
-\frac{1}{\epsilon_{\mathrm{IR}}}
\right]\delta(1-\xi)
-1-2\xi+\xi^2
+\frac{1}{2}\delta(1-\xi)
\nonumber\\
&&
+\left(\frac{1}{1-\xi}\right)_+
+2\left(
\frac{\ln(1-\xi)}{1-\xi}
\right)_+
\Bigg\}
+O(\epsilon).
\end{eqnarray}
With the crossed contribution included consistently, the Fourier transform
of the combination
$\epsilon^{ij}(F^{(1),\mathrm{helicity}}_{tijz,g/g}
-F^{(1),\mathrm{helicity}}_{ijtz,g/g})$
agrees with that of the corresponding coordinate-space result in
Ref.~\cite{Balitsky2022Polar}.

For the gluon-transversity projection, the light-cone coordinate-space result, including the crossed contribution, is
\begin{eqnarray}
F^{(1),\mathrm{trans}}_{+ij+,g/g}(zn,P)
&=&
\frac{g_s^2C_A P_+^2}{2\pi^2}\,
s_{ij}
\left[
\frac{1}{\epsilon_{\mathrm{IR}}}
-\frac{1}{\epsilon_{\mathrm{UV}}}
\right]
\int_0^1d\xi\,
\left[
e^{i\xi zP\cdot n}+e^{-i\xi zP\cdot n}
\right]
\nonumber\\
&&\times
\Bigg[
\frac{1}{2}\left(\frac{1}{1-\xi}\right)_+
-\frac{1}{2}-\frac{\xi}{2}
+\left(
\frac{11}{24}-\frac{T_Fn_f}{6C_A}
\right)\delta(1-\xi)
\Bigg]\nonumber\\
&&+O(\epsilon).
\end{eqnarray}
The quasi coordinate-space results, including the crossed contributions, can be written, after integration by parts, as
\begin{eqnarray}
F^{(1),\mathrm{trans}}_{tijt,g/g}(z,P_z)
&=&
\frac{g_s^2C_A P_z^2}{2\pi^2}\,
s_{ij}
\int_0^1d\xi\,
\left[
e^{-i\xi zP_z}+e^{+i\xi zP_z}
\right]
\nonumber\\
&&\times
\Bigg\{
L_z^{\mathrm{IR}}
\Bigg[
\frac{1}{2}\left(\frac{1}{1-\xi}\right)_+
-\frac{1}{2}-\frac{\xi}{2}
+\frac{1}{4}\delta(1-\xi)
\Bigg]
\nonumber\\
&&
+\left(
-\frac{5}{24}+\frac{T_Fn_f}{6C_A}
\right)
\left[
\frac{1}{\epsilon_{\mathrm{UV}}}
-\frac{1}{\epsilon_{\mathrm{IR}}}
\right]\delta(1-\xi)
-\frac{7}{6}+\frac{\xi^3}{6}
+\frac{1}{2}\delta(1-\xi)
\nonumber\\
&&
+\left(\frac{1}{1-\xi}\right)_+
+\left(
\frac{\ln(1-\xi)}{1-\xi}
\right)_+
\Bigg\}
+O(\epsilon),
\nonumber\\[3mm]
F^{(1),\mathrm{trans}}_{zijz,g/g}(z,P_z)
&=&
\frac{g_s^2C_A P_z^2}{2\pi^2}\,
s_{ij}
\int_0^1d\xi\,
\left[
e^{-i\xi zP_z}+e^{+i\xi zP_z}
\right]
\nonumber\\
&&\times
\Bigg\{
L_z^{\mathrm{IR}}
\Bigg[
\frac{1}{2}\left(\frac{1}{1-\xi}\right)_+
-\frac{1}{2}-\frac{\xi}{2}
\Bigg]
\nonumber\\
&&
+\left(
-\frac{11}{24}+\frac{T_Fn_f}{6C_A}
\right)
\left[
\frac{1}{\epsilon_{\mathrm{UV}}}
-\frac{1}{\epsilon_{\mathrm{IR}}}
\right]\delta(1-\xi)
-\frac{4}{3}+\frac{\xi}{2}-\frac{\xi^3}{6}
+\frac{1}{4}\delta(1-\xi)
\nonumber\\
&&
+\frac{1}{2}\left(\frac{1}{1-\xi}\right)_+
+\left(
\frac{\ln(1-\xi)}{1-\xi}
\right)_+
\Bigg\}
+O(\epsilon),
\nonumber\\[3mm]
F^{(1),\mathrm{trans}}_{tijz,g/g}(z,P_z)
&=&
\frac{g_s^2C_A P_z^2}{2\pi^2}\,
s_{ij}
\int_0^1d\xi\,
\left[
e^{-i\xi zP_z}+e^{+i\xi zP_z}
\right]
\nonumber\\
&&\times
\Bigg\{
L_z^{\mathrm{IR}}
\Bigg[
-\frac{1}{2}\left(\frac{1}{1-\xi}\right)_+
+\frac{1}{2}+\frac{\xi}{2}
-\frac{1}{8}\delta(1-\xi)
\Bigg]
\nonumber\\
&&
+\left(
\frac{1}{3}-\frac{T_Fn_f}{6C_A}
\right)
\left[
\frac{1}{\epsilon_{\mathrm{UV}}}
-\frac{1}{\epsilon_{\mathrm{IR}}}
\right]\delta(1-\xi)
+\frac{5}{4}-\frac{\xi}{4}
-\frac{3}{8}\delta(1-\xi)
\nonumber\\
&&
-\frac{3}{4}\left(\frac{1}{1-\xi}\right)_+
-\left(
\frac{\ln(1-\xi)}{1-\xi}
\right)_+
\Bigg\}
+O(\epsilon).
\end{eqnarray}

\paragraph{Renormalization of Locally Normalized Matrix Elements.}

Before applying the double ratio, the diagonal $g/g$ UV factor of $\widetilde h^X_{g/g}(z,P_z)/\widetilde h^X_{g/g}(0,P_z)$ is
\begin{eqnarray}
Z_{\mathrm{norm}}^{X,gg}
&=&
\frac{Z_{\mathrm{nl}}^{X,gg}}{Z_{\mathrm{loc}}^{X,gg}}
=
1+\frac{\alpha_s C_A}{2\pi\epsilon_{\mathrm{UV}}}\,c_X
+O(\alpha_s^2),
\\
c_X
&=&
\left\{
\begin{aligned}
&5/6,  && X=(\mathrm{unpolar},tijt),
\\
&4/3,  && X=(\mathrm{unpolar},tijz),
\\
&17/6, && X=\mathrm{helicity},
\\
&2,    && X=\mathrm{trans}_1,
\\
&5/2,  && X=\mathrm{trans}_2.
\end{aligned}
\right.
\end{eqnarray}
Here $Z_{\mathrm{nl}}$ and $Z_{\mathrm{loc}}$ renormalize the nonlocal and local matrix elements, respectively. With the convention $F_B=ZF_{\overline{\mathrm{MS}}}$ and $\mu\,dF_{\overline{\mathrm{MS}}}/d\mu =\gamma F_{\overline{\mathrm{MS}}}$,
\begin{eqnarray}
\gamma_{\mathrm{norm}}^{X,gg}
&=&
-\mu\frac{d}{d\mu}\ln Z_{\mathrm{norm}}^{X,gg}
=
\frac{\alpha_s C_A}{\pi}\,c_X
+O(\alpha_s^2).
\end{eqnarray}

\subsection{Quark External State}

We use the matrix-element and kernel definitions in Eqs.~\eqref{eq:gq-matrix-element}--\eqref{eq:gq-kernel}. At tree level, $f^{(0),X}_{q/q}(y;x_q)=\delta(y-x_q)$, so Eq.~\eqref{eq:gq-convolution} reduces to
\begin{eqnarray}
\widetilde F^{(1),X}_{g/q}(z,P_z;x_q)
&=&
p_q^+
\widetilde K^{(1),X}_{g/q}(z,x_qP_z).
\end{eqnarray}

For the unpolarized projection, the light-cone coordinate-space result is
\begin{eqnarray}
g^{ij}F^{(1),\mathrm{unpolar}}_{g/q,+ij+}(zn,P;x_q)
&=&
-\frac{g_s^2C_Fx_q^2(P^+)^2}{4\pi^2}
\left[
\frac{1}{\epsilon_{\mathrm{IR}}}
-\frac{1}{\epsilon_{\mathrm{UV}}}
\right]\int_0^1d\xi\,
\left[
e^{i\xi x_qzP\cdot n}+e^{-i\xi x_qzP\cdot n}
\right]
\nonumber\\*
&&\times
\left(\xi^2-2\xi+2\right)+O(\epsilon).
\end{eqnarray}
Here $P^+=\sqrt{2}\,P_z$ for the massless reference momentum.

For $x_q\ne0$, the four quasi momentum-space components are
\begin{eqnarray}
g^{ij}\widetilde{\mathcal F}^{(1),\mathrm{unpolar}}_{g/q,tijt}
&=&
-\frac{g_s^2C_F|x_q|P_z^2}{4\pi^2}
\Bigg\{
\theta\left(|x|-|x_q|\right)
\Bigg[
\frac{x^2-2|xx_q|+2x_q^2}{x_q^2}
\ln\left|\frac{|x|-|x_q|}{x}\right|
\nonumber\\
&&\hspace{18mm}
-\frac{x^2+2|xx_q|+2x_q^2}{x_q^2}
\ln\frac{|x|+|x_q|}{|x|}
+\frac{2|x|}{|x_q|}
\Bigg]
\nonumber\\
&&
+\theta\left(|x_q|-|x|\right)
\Bigg[
\frac{x^2-2|xx_q|+2x_q^2}{x_q^2}
L_{|x|;|x_q|}^{\mathrm{IR}}
\nonumber\\
&&\hspace{18mm}
-\frac{x^2+2|xx_q|+2x_q^2}{x_q^2}
\ln\frac{|x|+|x_q|}{|x|}
+\frac{2|x|}{|x_q|}-1
\Bigg]
\Bigg\}
+O(\epsilon),
\nonumber\\[3mm]
g^{ij}\widetilde{\mathcal F}^{(1),\mathrm{unpolar}}_{g/q,zijz}
&=&
-\frac{g_s^2C_F|x_q|P_z^2}{4\pi^2}
\Bigg\{
\theta\left(|x|-|x_q|\right)
\Bigg[
\frac{x^2-2|xx_q|+2x_q^2}{x_q^2}
\ln\left|\frac{|x|-|x_q|}{x}\right|
\nonumber\\
&&\hspace{18mm}
-\frac{x^2+2|xx_q|+2x_q^2}{x_q^2}
\ln\frac{|x|+|x_q|}{|x|}
+\frac{2|x|}{|x_q|}
\Bigg]
\nonumber\\
&&
+\theta\left(|x_q|-|x|\right)
\Bigg[
\frac{x^2-2|xx_q|+2x_q^2}{x_q^2}
L_{|x|;|x_q|}^{\mathrm{IR}}
\nonumber\\
&&\hspace{18mm}
-\frac{x^2+2|xx_q|+2x_q^2}{x_q^2}
\ln\frac{|x|+|x_q|}{|x|}
+3-\frac{2|x|}{|x_q|}
\Bigg]
\Bigg\}
+O(\epsilon),
\nonumber\\[3mm]
g^{ij}\widetilde{\mathcal F}^{(1),\mathrm{unpolar}}_{g/q,tijz}
&=&
\frac{g_s^2C_F|x_q|P_z^2}{4\pi^2}
\Bigg\{
-\frac{x^2+2|xx_q|+2x_q^2}{x_q^2}
\ln\frac{|x|+|x_q|}{|x|}
\nonumber\\
&&
+\theta\left(|x|-|x_q|\right)
\Bigg[
\frac{x^2-2|xx_q|+2x_q^2}{x_q^2}
\ln\left|\frac{|x|-|x_q|}{x}\right|
+\frac{2|x|}{|x_q|}
\Bigg]
\nonumber\\
&&
+\theta\left(|x_q|-|x|\right)
\frac{x^2-2|xx_q|+2x_q^2}{x_q^2}
\left(L_{|x|;|x_q|}^{\mathrm{IR}}+1\right)
\Bigg\}
+O(\epsilon),
\nonumber\\[3mm]
g^{ij}\widetilde{\mathcal F}^{(1),\mathrm{unpolar}}_{g/q,\perp ij\perp}
&=&
-\frac{g_s^2C_F|x_q|P_z^2}{2\pi^2}
\left(1-\frac{|x|}{|x_q|}\right)^2
\theta\left(|x_q|-|x|\right)
+O(\epsilon).
\end{eqnarray}

Quasi results in coordinate space:
\begin{eqnarray}
g^{ij}\widetilde F^{(1),\mathrm{unpolar}}_{g/q,tijt}(z,P_z;x_q)
&=&
-\frac{g_s^2 C_F x_q^2P_z^2}{4\pi^2}
\int_0^1d\xi\,
\left[
e^{-i\xi x_qzP_z}+e^{+i\xi x_qzP_z}
\right]
\nonumber\\
&&\times
\Big[
\left(\xi^2-2\xi+2\right)L_z^{\mathrm{IR}}
-3\xi^2+6\xi-4
\Big]
+O(\epsilon),
\nonumber\\[3mm]
g^{ij}\widetilde F^{(1),\mathrm{unpolar}}_{g/q,zijz}(z,P_z;x_q)
&=&
-\frac{g_s^2 C_F x_q^2P_z^2}{4\pi^2}
\int_0^1d\xi\,
\left[
e^{-i\xi x_qzP_z}+e^{+i\xi x_qzP_z}
\right]
\nonumber\\
&&\times
\Big[
\left(\xi^2-2\xi+2\right)L_z^{\mathrm{IR}}
-3\xi^2+2\xi
\Big]
+O(\epsilon),
\nonumber\\[3mm]
g^{ij}\widetilde F^{(1),\mathrm{unpolar}}_{g/q,tijz}(z,P_z;x_q)
&=&
\frac{g_s^2C_Fx_q^2P_z^2}{4\pi^2}
\int_0^1d\xi\,
\left[e^{-i\xi x_qzP_z}+e^{+i\xi x_qzP_z}\right]
\nonumber\\
&&\times
\Big[
(\xi^2-2\xi+2)L_z^{\mathrm{IR}}-2\xi^2+2\xi-1
\Big]
+O(\epsilon),
\nonumber\\[3mm]
g^{ij}\widetilde F^{(1),\mathrm{unpolar}}_{g/q,\perp ij\perp}(z,P_z;x_q)
&=&
-\frac{g_s^2 C_F x_q^2P_z^2}{2\pi^2}
\int_0^1d\xi\,
\left[
e^{-i\xi x_qzP_z}+e^{+i\xi x_qzP_z}
\right]
(1-\xi)^2
+O(\epsilon).\nonumber\\
\end{eqnarray}
For the combination
\(g^{ij}\widetilde{F}^{(1),\mathrm{unpolar}}_{g/q,tijt}
+g^{ij}\widetilde{F}^{(1),\mathrm{unpolar}}_{g/q,\perp ij\perp}\),
both the logarithmic and finite terms agree with Ref.~\cite{MonahanNeumann2026}, after including the \(d-2\) transverse contraction multiplying its Eq.~(113) and adopting its standard Dirac-trace normalization. The logarithmic term also agrees with Eq.~(4.10) of Ref.~\cite{Balitsky2022Unpolar}, whereas the finite terms differ.

For the helicity quark projection, the Dirac structure is $\Gamma_q=\pm\gamma_5\gamma^-$.
Using
\[
\operatorname{Tr}
\left[
\gamma^\mu\slashed{k}\gamma^\nu\Gamma_q
\right]
=
\pm 4i\,
\epsilon^{\mu\rho\nu\sigma}
k_\rho\bar n_\sigma,
\]
we obtain the following quasi components after the transverse antisymmetric projection.

The light-cone coordinate-space result is
\begin{eqnarray}
\epsilon^{ij}F^{(1),\mathrm{helicity}}_{g/q,+ij+}(zn,P;x_q)
&=&
\pm i\frac{g_s^2C_Fx_q^2(P^+)^2}{4\pi^2}
\left[
\frac{1}{\epsilon_{\mathrm{IR}}}
-\frac{1}{\epsilon_{\mathrm{UV}}}
\right]
\nonumber\\
&&\times
\int_0^1d\xi\,
\left[
e^{i\xi x_qzP\cdot n}-e^{-i\xi x_qzP\cdot n}
\right]
\xi(\xi-2)
+O(\epsilon).
\end{eqnarray}
The signs correspond to $\Gamma_q^{\mathrm{helicity}}=\pm\gamma_5\gamma^-$.

For $x_q\ne0$, the quasi momentum-space components are
\begin{eqnarray}
\epsilon^{ij}\widetilde{\mathcal F}^{(1),\mathrm{helicity}}_{g/q,tijz}
&=&
\epsilon^{ij}\widetilde{\mathcal F}^{(1),\mathrm{helicity}}_{g/q,zijt}
\nonumber\\
&=&
\mp i\frac{g_s^2C_F|x_q|P_z^2}{4\pi^2}
\operatorname{sgn}\left(\frac{x}{x_q}\right)
\Bigg\{
\theta\left(|x|-|x_q|\right)
\Bigg[
\frac{x^2-2|xx_q|}{x_q^2}
\ln\left|\frac{|x|-|x_q|}{x}\right|
\nonumber\\
&&\hspace{18mm}
+\frac{x^2+2|xx_q|}{x_q^2}
\ln\frac{|x|+|x_q|}{|x|}
-1
\Bigg]
\nonumber\\
&&
+\theta\left(|x_q|-|x|\right)
\Bigg[
\frac{x^2-2|xx_q|}{x_q^2}
L_{|x|;|x_q|}^{\mathrm{IR}}
\nonumber\\
&&\hspace{18mm}
+\frac{x^2+2|xx_q|}{x_q^2}
\ln\frac{|x|+|x_q|}{|x|}
+\frac{3x^2-4|xx_q|}{x_q^2}
\Bigg]
\Bigg\}
+O(\epsilon),
\nonumber\\[3mm]
\epsilon^{ij}\widetilde{\mathcal F}^{(1),\mathrm{helicity}}_{g/q,ijtz}
&=&
\mp i\frac{g_s^2C_F|x_q|P_z^2}{4\pi^2}
\operatorname{sgn}\left(\frac{x}{x_q}\right)
\Bigg[
2\theta\left(|x|-|x_q|\right)
\nonumber\\
&&\hspace{18mm}
+\frac{4|xx_q|-2x^2}{x_q^2}
\theta\left(|x_q|-|x|\right)
\Bigg]
+O(\epsilon),
\nonumber\\[3mm]
\epsilon^{ij}\widetilde{\mathcal F}^{(1),\mathrm{helicity}}_{g/q,tijt}
&=&
\pm i\frac{g_s^2C_F|x_q|P_z^2}{4\pi^2}
\operatorname{sgn}\left(\frac{x}{x_q}\right)
\Bigg\{
\theta\left(|x|-|x_q|\right)
\Bigg[
\frac{x^2-2|xx_q|}{x_q^2}
\ln\left|\frac{|x|-|x_q|}{x}\right|
\nonumber\\
&&\hspace{18mm}
+\frac{x^2+2|xx_q|}{x_q^2}
\ln\frac{|x|+|x_q|}{|x|}
-4
\Bigg]
\nonumber\\
&&
+\theta\left(|x_q|-|x|\right)
\Bigg[
\frac{x^2-2|xx_q|}{x_q^2}
L_{|x|;|x_q|}^{\mathrm{IR}}
\nonumber\\
&&\hspace{18mm}
+\frac{x^2+2|xx_q|}{x_q^2}
\ln\frac{|x|+|x_q|}{|x|}
+\frac{4x^2-8|xx_q|}{x_q^2}
\Bigg]
\Bigg\}
+O(\epsilon),
\nonumber\\[3mm]
\epsilon^{ij}\widetilde{\mathcal F}^{(1),\mathrm{helicity}}_{g/q,zijz}
&=&
\pm i\frac{g_s^2C_F|x_q|P_z^2}{4\pi^2}
\operatorname{sgn}\left(\frac{x}{x_q}\right)
\Bigg\{
\theta\left(|x|-|x_q|\right)
\Bigg[
\frac{x^2-2|xx_q|}{x_q^2}
\ln\left|\frac{|x|-|x_q|}{x}\right|
\nonumber\\
&&\hspace{18mm}
+\frac{x^2+2|xx_q|}{x_q^2}
\ln\frac{|x|+|x_q|}{|x|}
\Bigg]
\nonumber\\
&&
+\theta\left(|x_q|-|x|\right)
\Bigg[
\frac{x^2-2|xx_q|}{x_q^2}
L_{|x|;|x_q|}^{\mathrm{IR}}
\nonumber\\
&&\hspace{18mm}
+\frac{x^2+2|xx_q|}{x_q^2}
\ln\frac{|x|+|x_q|}{|x|}
+\frac{4x^2-4|xx_q|}{x_q^2}
\Bigg]
\Bigg\}
+O(\epsilon).
\end{eqnarray}
The corresponding coordinate-space results are
\begin{eqnarray}
\epsilon^{ij}\widetilde F^{(1),\mathrm{helicity}}_{g/q,tijz}(z,P_z;x_q)
&=&
\epsilon^{ij}\widetilde F^{(1),\mathrm{helicity}}_{g/q,zijt}(z,P_z;x_q)
\nonumber\\
&=&
\mp\frac{i g_s^2 C_F x_q^2 P_z^2}{4\pi^2}
\int_0^1 d\xi\,
\Big[\xi(\xi-2)L_z^{\mathrm{IR}}-2(1-\xi)\Big]
\left[
e^{-i\xi x_qzP_z}-e^{+i\xi x_qzP_z}
\right]
\nonumber\\
&&
\mp\frac{g_s^2 C_F x_q P_z}{\pi^2 z}+O(\epsilon),
\nonumber\\[3mm]
\epsilon^{ij}\widetilde F^{(1),\mathrm{helicity}}_{g/q,ijtz}(z,P_z;x_q)
&=&
\mp\frac{i g_s^2 C_F x_q^2 P_z^2}{4\pi^2}
\int_0^1 d\xi\,
\Big[-2(1-\xi)^2\Big]
\left[
e^{-i\xi x_qzP_z}-e^{+i\xi x_qzP_z}
\right]
\nonumber\\
&&
\mp\frac{g_s^2 C_F x_q P_z}{\pi^2 z}+O(\epsilon),
\nonumber\\[3mm]
\epsilon^{ij}\widetilde F^{(1),\mathrm{helicity}}_{g/q,tijt}(z,P_z;x_q)
&=&
\pm\frac{i g_s^2 C_F x_q^2 P_z^2}{4\pi^2}
\int_0^1 d\xi\,
\Big[\xi(\xi-2)L_z^{\mathrm{IR}}+(1-\xi)^2\Big]
\left[
e^{-i\xi x_qzP_z}-e^{+i\xi x_qzP_z}
\right]
\nonumber\\
&&
\mp\frac{g_s^2 C_F x_q P_z}{2\pi^2 z}+O(\epsilon),
\nonumber\\[3mm]
\epsilon^{ij}\widetilde F^{(1),\mathrm{helicity}}_{g/q,zijz}(z,P_z;x_q)
&=&
\pm\frac{i g_s^2 C_F x_q^2 P_z^2}{4\pi^2}
\int_0^1 d\xi\,
\Big[\xi(\xi-2)L_z^{\mathrm{IR}}-(\xi+3)(1-\xi)\Big]
\nonumber\\
&&\times\left[
e^{-i\xi x_qzP_z}-e^{+i\xi x_qzP_z}
\right]
\pm\frac{3g_s^2 C_F x_q P_z}{2\pi^2 z}+O(\epsilon).
\end{eqnarray}

After accounting for the normalization and dual-tensor conventions, the combination $\epsilon^{ij}\bigl( \widetilde F^{(1),\mathrm{helicity}}_{g/q,tijz} -\widetilde F^{(1),\mathrm{helicity}}_{g/q,ijtz} \bigr)$ reproduces the logarithmic kernel and finite term of the gluon--quark mixing contribution in Eq.~(4.9) of Ref.~\cite{Balitsky2022Polar}.

For the symmetric-traceless transverse projection, the quark contribution vanishes at this order:
\begin{eqnarray}
\left.
\widetilde{F}^{(1),\mathrm{trans}}_{g/q,\alpha ij\beta}
\right|_{\mathrm{ST}}
=
\left.
F^{(1),\mathrm{trans}}_{g/q,\alpha ij\beta}
\right|_{\mathrm{ST}}
=
0.
\end{eqnarray}
Indeed, the unpolarized quark trace is proportional to \(g^{ij}\), whose symmetric-traceless projection vanishes, whereas the helicity quark trace is antisymmetric in the transverse indices.

\section{Calculation of Double Ratios and Matching Kernels for Additional Projections}
\label{app:additional-matching}

For the single-component unpolarized projections, $X=tijt,zijz,tijz$ denotes $g^{ij}\widetilde O_{g,X}$. The $tijt$ results are given in the main text. In the momentum-space formulas below, the superscript $(\mathrm{unpolar},X)$ denotes $X=zijz$ or $tijz$. We define the unpolarized combination by
\begin{eqnarray}
\widetilde O_g^{\mathrm{unpolar}_c}
&\equiv&
g^{ij}
\left(
\widetilde O_{g,tijt}
+
\widetilde O_{g,\perp ij\perp}
\right).
\end{eqnarray}

For helicity, the projection label $X$ takes the values $tijz$, $tijz-ijtz$, $zijt+ijtz$, $zijz$, and $tijt$. The two combinations denote $\epsilon^{ij}(\widetilde O_{g,tijz}-\widetilde O_{g,ijtz})$ and $\epsilon^{ij}(\widetilde O_{g,zijt}+\widetilde O_{g,ijtz})$, respectively; the remaining labels denote the corresponding single components contracted with $\epsilon^{ij}$.

For transversity, we use $X=tijt,zijz$ for the corresponding symmetric-traceless transverse components. The $tijt$ projection is denoted by $\mathrm{trans}_1$ in the main text.

For each projection, we apply the local normalization and double ratio of Eq.~\eqref{eq:gluon-double-ratio}, with $\widetilde h=\widetilde F$ for the unpolarized and transversity channels and $\widetilde h=\widetilde F/z$ for helicity. The operator combinations are formed before normalization. We use $\nu=zP\cdot n_z$ and retain the plus and reflection prescriptions of the main text. The quark-state results below use $x_q=1$, as in Sec.~\ref{sec:matching}.

\subsection{Gluon-in-Gluon Channel}

The matching coefficients are obtained by subtracting the corresponding locally normalized light-cone distributions given in the main text.

\paragraph{Coordinate-Space Double Ratios.}

For the unpolarized combination,
\begin{eqnarray}
\widetilde R^{(1),\mathrm{unpolar}_c}_{g/g}(z,P_z)
&=&
\frac{\alpha_s C_A}{2\pi}
\int_0^1d\xi\,
\left[
e^{-i\xi\nu}+e^{+i\xi\nu}
\right]
\Bigg[
-\frac{(\xi^2-\xi+1)^2}{1-\xi}
L_z^{\mathrm{IR}}
\nonumber\\
&&
-\frac{2[1+\ln(1-\xi)]}{1-\xi}
-\frac{2}{3}\xi^3+\xi^2-\xi+\frac{8}{3}
\Bigg]_{(1-\xi)+}
+O(\epsilon).
\end{eqnarray}
For the unpolarized $tijz$ and $zijz$ projections and the transversity $zijz$ projection,
\begin{eqnarray}
\widetilde R^{(1),\mathrm{unpolar},tijz}_{g/g}(z,P_z)
&=&
\frac{\alpha_s C_A}{2\pi}
\int_0^1d\xi\,
\left[e^{-i\xi\nu}+e^{+i\xi\nu}\right]
\Bigg[
-\frac{(\xi^2-\xi+1)^2}{1-\xi}L_z^{\mathrm{IR}}
\nonumber\\
&&
-\frac{3+4\ln(1-\xi)}{2(1-\xi)}
+\frac{19}{6}-\frac32\xi+2\xi^2-\frac53\xi^3
\Bigg]_{(1-\xi)+}
+O(\epsilon),
\\[3mm]
\widetilde R^{(1),\mathrm{unpolar},zijz}_{g/g}(z,P_z)
&=&
\frac{\alpha_s C_A}{2\pi}
\int_0^1d\xi\,
\left[
e^{-i\xi\nu}+e^{+i\xi\nu}
\right]
\Bigg[
-\frac{(\xi^2-\xi+1)^2}{1-\xi}
L_z^{\mathrm{IR}}
\nonumber\\
&&
-\frac{1+2\ln(1-\xi)}{1-\xi}
-2\xi^3+3\xi^2-2\xi+3
\Bigg]_{(1-\xi)+}
+O(\epsilon),
\\[3mm]
\widetilde R^{(1),\mathrm{trans},zijz}_{g/g}(z,P_z)
&=&
\frac{\alpha_s C_A}{2\pi}
\int_0^1d\xi\,
\left[
e^{-i\xi\nu}+e^{+i\xi\nu}
\right]
\Bigg[
-\frac{\xi^2}{1-\xi}
L_z^{\mathrm{IR}}
\nonumber\\
&&
-\frac{1+2\ln(1-\xi)}{1-\xi}
+\frac{8}{3}-\xi+\frac{\xi^3}{3}
\Bigg]_{(1-\xi)+}
+O(\epsilon).
\end{eqnarray}
For the helicity projections and combinations,
\begin{eqnarray}
\widetilde R^{(1),\mathrm{helicity},X}_{g/g}(z,P_z)
&=&
\frac{\alpha_s C_A}{2\pi}
\int_0^1d\xi\,
\frac{i(e^{-i\xi\nu}-e^{+i\xi\nu})}{\xi\nu}
\Bigg[
-\frac{\xi^2(2\xi^2-3\xi+2)}{1-\xi}
L_z^{\mathrm{IR}}
\nonumber\\
&&
-\frac{2\xi\ln(1-\xi)}{1-\xi}
-\frac{\xi^2r_X(\xi)}{2(1-\xi)}
\Bigg]_{(1-\xi)+}
+O(\epsilon).
\end{eqnarray}
The helicity polynomials $r_X$ and the momentum-space polynomials
$n_X$ used below are
\begin{center}
\begin{tabular}{c|c|c}
$X$ & $r_X(\xi)$ & $n_X(x)$
\\ \hline
$tijz$
& $5\xi-2\xi^2$
& $-30x^3+45x^2-24x+10$
\\
$tijz-ijtz$
& $4-3\xi+2\xi^2$
& $-42x^3+69x^2-36x+10$
\\
$zijt+ijtz$
& $-4+13\xi-6\xi^2$
& $-18x^3+21x^2-12x+10$
\\
$zijz$
& $-2+6\xi-2\xi^2$
& $-30x^3+42x^2-18x+10$
\\
$tijt$
& $2+4\xi-2\xi^2$
& $-30x^3+48x^2-30x+10$
\end{tabular}
\end{center}

\paragraph{Momentum-Space Quasi-Distributions.}

Fourier transformation gives
\begin{eqnarray}
x\widetilde f^{(1),\mathrm{unpolar}_c,\mathrm{ratio}}_{g/g}(x,P_z)
&=&
\frac{\alpha_s C_A}{2\pi}
\left[
\widetilde c^{\mathrm{unpolar}_c}_{g/g}\left(x,\frac{\mu}{P_z}\right)
\right]_{(1-x)+}
+\;(x\to -x)+O(\epsilon),
\nonumber\\
x\widetilde f^{(1),\mathrm{unpolar},X,\mathrm{ratio}}_{g/g}(x,P_z)
&=&
\frac{\alpha_s C_A}{2\pi}
\left[
\widetilde c^{\mathrm{unpolar},X}_{g/g}\left(x,\frac{\mu}{P_z}\right)
\right]_{(1-x)+}
+\;(x\to -x)+O(\epsilon),
\nonumber\\
x\widetilde f^{(1),\mathrm{trans},zijz,\mathrm{ratio}}_{g/g}(x,P_z)
&=&
\frac{\alpha_s C_A}{2\pi}
\left[
\widetilde c^{\mathrm{trans},zijz}_{g/g}\left(x,\frac{\mu}{P_z}\right)
\right]_{(1-x)+}
+\;(x\to -x)+O(\epsilon),
\nonumber\\
x\widetilde f^{(1),\mathrm{helicity},X,\mathrm{ratio}}_{g/g}(x,P_z)
&=&
\frac{\alpha_s C_A}{4\pi x}
\left[
x\widetilde c^{\mathrm{helicity},X}_{g/g}\left(x,\frac{\mu}{P_z}\right)
\right]_{(1-x)+}
-\;(x\to -x)+O(\epsilon).\nonumber\\
\end{eqnarray}
The unpolarized functions are
\begin{eqnarray}
\widetilde c^{\mathrm{unpolar}_c}_{g/g}\left(x,\frac{\mu}{P_z}\right)
&=&
\left\{
\begin{aligned}
&
\frac{(x^2-x+1)^2}{x-1}\ln\frac{x-1}{x}
+\frac{12x^3-18x^2+28x-11}{12(x-1)},
&& x>1,
\\[2mm]
&
-\frac{(x^2-x+1)^2}{1-x}L_{x;1}^{\mathrm{IR}}
\\
&\quad
+\frac{-36x^4+72x^3-78x^2+32x-3}{12(1-x)},
&& 0<x<1,
\\[2mm]
&
\frac{(x^2-x+1)^2}{1-x}\ln\frac{1-x}{-x}
+\frac{12x^3-18x^2+28x-11}{12(1-x)},
&& x<0,
\end{aligned}
\right.
\\[3mm]
\widetilde c^{\mathrm{unpolar},tijz}_{g/g}
\left(x,\frac{\mu}{P_z}\right)
&=&
\left\{
\begin{aligned}
&-\frac{(x^2-x+1)^2}{1-x}L_{x;1}^{\mathrm{IR}}
\\
&\quad
+\frac{-24x^4+48x^3-60x^2+20x+9}{12(1-x)},
&&0<x<1,\\[2mm]
&\widetilde c^{\mathrm{unpolar}_c}_{g/g}
\left(x,\frac{\mu}{P_z}\right),
&&x<0\ \text{or}\ x>1.
\end{aligned}
\right.
\\[3mm]
\widetilde c^{\mathrm{unpolar},zijz}_{g/g}\left(x,\frac{\mu}{P_z}\right)
&=&
\left\{
\begin{aligned}
&
-\frac{(x^2-x+1)^2}{1-x}L_{x;1}^{\mathrm{IR}}
\\
&\quad
+\frac{-20x^4+32x^3-42x^2+16x+13}{12(1-x)},
&& 0<x<1,
\\[2mm]
&
\widetilde c^{\mathrm{unpolar}_c}_{g/g}\left(x,\frac{\mu}{P_z}\right),
&& x<0\ \text{or}\ x>1.
\end{aligned}
\right.
\end{eqnarray}
For transversity,
\begin{eqnarray}
\widetilde c^{\mathrm{trans},zijz}_{g/g}\left(x,\frac{\mu}{P_z}\right)
&=&
\left\{
\begin{aligned}
&
\frac{x^2}{x-1}\ln\frac{x-1}{x}
+\frac{2x+1}{2(x-1)},
&& x>1,
\\[2mm]
&
-\frac{x^2}{1-x}L_{x;1}^{\mathrm{IR}}
\\
&\quad
+\frac{-2x^4+2x^3-6x^2-4x+13}{6(1-x)},
&& 0<x<1,
\\[2mm]
&
\frac{x^2}{1-x}\ln\frac{1-x}{-x}
+\frac{2x+1}{2(1-x)},
&& x<0.
\end{aligned}
\right.
\end{eqnarray}
For helicity,
\begin{eqnarray}
&&\widetilde c^{\mathrm{helicity},X}_{g/g}\left(x,\frac{\mu}{P_z}\right)
\nonumber\\
&&=
\left\{
\begin{aligned}
&
\frac{2x(2x^2-3x+2)}{x-1}\ln\frac{x-1}{x}
+\frac{12x^2-12x+10}{3(x-1)},
&& x>1,
\\[2mm]
&
-\frac{2x(2x^2-3x+2)}{1-x}L_{x;1}^{\mathrm{IR}}
+\frac{n_X(x)}{3(1-x)},
&& 0<x<1,
\\[2mm]
&
\frac{2x(2x^2-3x+2)}{1-x}\ln\frac{1-x}{-x}
+\frac{12x^2-12x+10}{3(1-x)},
&& x<0.
\end{aligned}
\right.
\end{eqnarray}

\subsection{Gluon-in-Quark Channel}

We set $x_q=1$ and use the locally normalized light-cone
distributions given in the main text.

\paragraph{Ratio-Scheme Quasi-Distributions.}

Since the $g/q$ matrix elements vanish at tree level, only
tree-level gluon-state normalization factors enter at one loop.
The quasi-distributions are
\begin{eqnarray}
x\widetilde f^{(1),\mathrm{unpolar}_c,\mathrm{ratio}}_{g/q}(x,P_z)
&=&
\frac{\alpha_s C_F}{8\pi}
\left[
\widetilde c^{\mathrm{unpolar}_c}_{g/q}\left(x,\frac{\mu}{P_z}\right)
+
\widetilde c^{\mathrm{unpolar}_c}_{g/q}\left(-x,\frac{\mu}{P_z}\right)
\right]
+O(\epsilon),
\nonumber\\
x\widetilde f^{(1),\mathrm{unpolar},X,\mathrm{ratio}}_{g/q}(x,P_z)
&=&
\frac{\alpha_s C_F}{8\pi}
\left[
\widetilde c^{\mathrm{unpolar},X}_{g/q}\left(x,\frac{\mu}{P_z}\right)
+
\widetilde c^{\mathrm{unpolar},X}_{g/q}\left(-x,\frac{\mu}{P_z}\right)
\right]
+O(\epsilon),
\nonumber\\
x\widetilde f^{(1),\mathrm{helicity},X,\mathrm{ratio}}_{g/q}(x,P_z)
&=&
\frac{\alpha_s C_F}{8\pi}
\left[
\widetilde c^{\mathrm{helicity},X}_{g/q}\left(x,\frac{\mu}{P_z}\right)
-
\widetilde c^{\mathrm{helicity},X}_{g/q}\left(-x,\frac{\mu}{P_z}\right)
\right]
+O(\epsilon),
\nonumber\\
x\widetilde f^{(1),\mathrm{trans},zijz,\mathrm{ratio}}_{g/q}(x,P_z)
&=&
0.
\end{eqnarray}
The unpolarized functions are
\begin{eqnarray}
\widetilde c^{\mathrm{unpolar}_c}_{g/q}\left(x,\frac{\mu}{P_z}\right)
&=&
\left\{
\begin{aligned}
&
-2(x^2-2x+2)\ln\frac{x-1}{x}
-2x+3,
&& x>1,
\\[2mm]
&
-2(x^2-2x+2)L_{x;1}^{\mathrm{IR}}
-4x^2+6x+1,
&& 0<x<1,
\\[2mm]
&
2(x^2-2x+2)\ln\frac{1-x}{-x}
+2x-3,
&& x<0,
\end{aligned}
\right.
\\[3mm]
\widetilde c^{\mathrm{unpolar},tijz}_{g/q}
\left(x,\frac{\mu}{P_z}\right)
&=&
\left\{
\begin{aligned}
&-2(x^2-2x+2)\ln\frac{x-1}{x}-2x+1,
&&x>1,\\[2mm]
&-2(x^2-2x+2)L_{x;1}^{\mathrm{IR}}-2x^2+6x-3,
&&0<x<1,\\[2mm]
&2(x^2-2x+2)\ln\frac{1-x}{-x}+2x-1,
&&x<0.
\end{aligned}
\right.
\\[3mm]
\widetilde c^{\mathrm{unpolar},zijz}_{g/q}\left(x,\frac{\mu}{P_z}\right)
&=&
\left\{
\begin{aligned}
&
-2(x^2-2x+2)\ln\frac{x-1}{x}
-2x+5,
&& x>1,
\\[2mm]
&
-2(x^2-2x+2)L_{x;1}^{\mathrm{IR}}
+6x-1,
&& 0<x<1,
\\[2mm]
&
2(x^2-2x+2)\ln\frac{1-x}{-x}
+2x-5,
&& x<0.
\end{aligned}
\right.
\end{eqnarray}
For helicity,
\begin{eqnarray}
\widetilde c^{\mathrm{helicity},X}_{g/q}\left(x,\frac{\mu}{P_z}\right)
&=&
\left\{
\begin{aligned}
&
2x(x-2)\ln\frac{x-1}{x}+a_X(x),
&& x>1,
\\[2mm]
&
2x(x-2)L_{x;1}^{\mathrm{IR}}+b_X(x),
&& 0<x<1,
\\[2mm]
&
2x(2-x)\ln\frac{1-x}{-x}-a_X(x),
&& x<0.
\end{aligned}
\right.
\end{eqnarray}
The finite helicity polynomials are
\begin{center}
\begin{tabular}{c|c|c}
$X$ & $a_X(x)$ & $b_X(x)$
\\ \hline
$tijz$
& $2x-1$
& $6x^2-6x+1$
\\
$tijz-ijtz$
& $2x-3$
& $10x^2-14x+3$
\\
$zijt+ijtz$
& $2x+1$
& $2x^2+2x-1$
\\
$zijz$
& $2x$
& $8x^2-6x$
\\
$tijt$
& $2x-4$
& $8x^2-14x+4$
\end{tabular}
\end{center}

\subsection{One-Loop Matching Coefficients}

We give the one-loop partonic matching coefficients for the additional projections in both coordinate and momentum space, using the conventions of Sec.~\ref{sec:matching}. We denote the coordinate-space coefficients by $\mathcal C^{(1)}(u,L_z)$ and the momentum-space coefficients by $C^{(1)}$. The moment-dependent correction from the hadronic double-ratio denominator is treated separately in Sec.~\ref{sec:matching-hadronic-gg} and depends on the projection.

In coordinate space, subtraction of the $\overline{\mathrm{MS}}$ light-cone contribution cancels the infrared pole in $L_z^{\mathrm{IR}}$, leaving $L_z$. In momentum space, the dimensionless functions $c_{g/g}$ and $c_{g/q}$ parametrize the matching coefficients given below. For $x_q=1$, the light-cone subtraction in the physical region amounts to the replacement
\begin{eqnarray}
L_{x;1}^{\mathrm{IR}}
&\longrightarrow&
-\ln\frac{4P_z^2x(1-x)}{\mu^2},
\qquad 0<x<1.
\end{eqnarray}
After this replacement, $c=2\widetilde c$ for the diagonal
unpolarized and transversity channels, and $c=\widetilde c$
for the diagonal helicity and all gluon-in-quark channels.
The factor of two applies to all $x$ and follows from the
full-range convolution convention.

\paragraph{Gluon-in-Gluon Coefficients.}

In coordinate space, the one-loop coefficients for the three additional unpolarized projections are
\begin{eqnarray}
\mathcal C_{g/g}^{(1),\mathrm{unpolar}_c}(u,L_z)
&=&
\frac{\alpha_s C_A}{2\pi}
\Bigg[
-\frac{2(u^2-u+1)^2}{1-u}L_z
-\frac{4[1+\ln(1-u)]}{1-u}
\nonumber\\
&&-\frac{4}{3}u^3+2u^2-2u+\frac{16}{3}
\Bigg]_{(1-u)+},
\nonumber\\
\mathcal C_{g/g}^{(1),\mathrm{unpolar},tijz}(u,L_z)
&=&
\frac{\alpha_s C_A}{2\pi}
\Bigg[
-\frac{2(u^2-u+1)^2}{1-u}L_z
-\frac{3+4\ln(1-u)}{1-u}
\nonumber\\
&&
+\frac{19}{3}-3u+4u^2-\frac{10}{3}u^3
\Bigg]_{(1-u)+},
\nonumber\\
\mathcal C_{g/g}^{(1),\mathrm{unpolar},zijz}(u,L_z)
&=&
\frac{\alpha_s C_A}{2\pi}
\Bigg[
-\frac{2(u^2-u+1)^2}{1-u}L_z
-\frac{2[1+2\ln(1-u)]}{1-u}
\nonumber\\
&&-4u^3+6u^2-4u+6
\Bigg]_{(1-u)+}.
\end{eqnarray}
For the transversity $zijz$ projection, we obtain
\begin{eqnarray}
\mathcal C_{g/g}^{(1),\mathrm{trans},zijz}(u,L_z)
&=&
\frac{\alpha_s C_A}{2\pi}
\Bigg[
-\frac{2u^2}{1-u}L_z
-\frac{2[1+2\ln(1-u)]}{1-u}
+\frac{16}{3}-2u+\frac{2}{3}u^3
\Bigg]_{(1-u)+}.\nonumber\\
\end{eqnarray}
For the helicity projections and operator combinations, the coordinate-space coefficients can be written in terms of the polynomials $r_X$ given above,
\begin{eqnarray}
\mathcal C_{g/g}^{(1),\mathrm{helicity},X}(u,L_z)
&=&
\frac{\alpha_s C_A}{2\pi}\frac{1}{u}
\Bigg[
-\frac{2u^2(2u^2-3u+2)}{1-u}L_z
-\frac{4u\ln(1-u)}{1-u}
-\frac{u^2r_X(u)}{1-u}
\Bigg]_{(1-u)+}.\nonumber\\
\end{eqnarray}
The corresponding one-loop coefficients in momentum space are

\begin{eqnarray}
C^{(1),\mathrm{unpolar}_c}_{g/g}\left(x,\frac{\mu}{P_z}\right)
&=&
\frac{\alpha_s C_A}{2\pi}
\left[
c^{\mathrm{unpolar}_c}_{g/g}\left(x,\frac{\mu}{P_z}\right)
\right]_{(1-x)+},
\nonumber\\
C^{(1),\mathrm{unpolar},X}_{g/g}\left(x,\frac{\mu}{P_z}\right)
&=&
\frac{\alpha_s C_A}{2\pi}
\left[
c^{\mathrm{unpolar},X}_{g/g}\left(x,\frac{\mu}{P_z}\right)
\right]_{(1-x)+},
\nonumber\\
C^{(1),\mathrm{trans},zijz}_{g/g}\left(x,\frac{\mu}{P_z}\right)
&=&
\frac{\alpha_s C_A}{2\pi}
\left[
c^{\mathrm{trans},zijz}_{g/g}\left(x,\frac{\mu}{P_z}\right)
\right]_{(1-x)+},
\nonumber\\
C^{(1),\mathrm{helicity},X}_{g/g}\left(x,\frac{\mu}{P_z}\right)
&=&
\frac{\alpha_s C_A}{2\pi x}
\left[
x\,c^{\mathrm{helicity},X}_{g/g}\left(x,\frac{\mu}{P_z}\right)
\right]_{(1-x)+}.
\end{eqnarray}
The reflected diagonal contribution is supplied by the
negative-$y$ part of the convolution.

\paragraph{Gluon-in-Quark Coefficients.}

In coordinate space, the one-loop gluon-in-quark coefficients for the three additional unpolarized projections are
\begin{eqnarray}
\mathcal C_{g/q}^{(1),\mathrm{unpolar}_c}(u,L_z)
&=&
\frac{\alpha_s C_F}{2\pi}
(u^2-2u+2)(1-L_z),
\\[2mm]
\mathcal C_{g/q}^{(1),\mathrm{unpolar},tijz}(u,L_z)
&=&
\frac{\alpha_s C_F}{2\pi}
\left[-(u^2-2u+2)L_z+2u^2-2u+1\right],
\\[2mm]
\mathcal C_{g/q}^{(1),\mathrm{unpolar},zijz}(u,L_z)
&=&
\frac{\alpha_s C_F}{2\pi}
\left[-(u^2-2u+2)L_z+3u^2-2u\right].
\end{eqnarray}
For helicity, using the same odd-moment convention as in Eq.~\eqref{eq:ope-helicity-gq}, we obtain
\begin{eqnarray}
\mathcal C_{g/q}^{(1),\mathrm{helicity},X}(u,L_z)
&=&
\frac{\alpha_s C_F}{2\pi}
\Bigg[
-u(2-u)L_z+
\begin{cases}
-2(1-u),       & X=tijz,\\
-2u(1-u),      & X=tijz-ijtz,\\
-(4-2u)(1-u),  & X=zijt+ijtz,\\
-(u+3)(1-u),   & X=zijz,\\
(1-u)^2,       & X=tijt
\end{cases}
\Bigg].\nonumber\\
\end{eqnarray}
For the transversity $zijz$ projection, the coordinate-space coefficient vanishes,
\begin{eqnarray}
\mathcal C_{g/q}^{(1),\mathrm{trans},zijz}(u,L_z)
&=&0.
\end{eqnarray}
The corresponding one-loop coefficients in momentum space are

\begin{eqnarray}
C^{(1),\mathrm{unpolar}_c}_{g/q}\left(x,\frac{\mu}{P_z}\right)
&=&
\frac{\alpha_s C_F}{8\pi}
\left[
c^{\mathrm{unpolar}_c}_{g/q}\left(x,\frac{\mu}{P_z}\right)
+
c^{\mathrm{unpolar}_c}_{g/q}\left(-x,\frac{\mu}{P_z}\right)
\right],
\nonumber\\
C^{(1),\mathrm{unpolar},X}_{g/q}\left(x,\frac{\mu}{P_z}\right)
&=&
\frac{\alpha_s C_F}{8\pi}
\left[
c^{\mathrm{unpolar},X}_{g/q}\left(x,\frac{\mu}{P_z}\right)
+
c^{\mathrm{unpolar},X}_{g/q}\left(-x,\frac{\mu}{P_z}\right)
\right],
\nonumber\\
C^{(1),\mathrm{helicity},X}_{g/q}\left(x,\frac{\mu}{P_z}\right)
&=&
\frac{\alpha_s C_F}{8\pi}
\left[
c^{\mathrm{helicity},X}_{g/q}\left(x,\frac{\mu}{P_z}\right)
-
c^{\mathrm{helicity},X}_{g/q}\left(-x,\frac{\mu}{P_z}\right)
\right],
\nonumber\\
C^{(1),\mathrm{trans},zijz}_{g/q}\left(x,\frac{\mu}{P_z}\right)
&=&
0.
\end{eqnarray}


\begin{thebibliography}{}
\bibitem{KumanoSong2020}
S.~Kumano and Q.~T.~Song,
Phys. Rev. D \textbf{101}, 054011 (2020)
doi:10.1103/PhysRevD.101.054011.

\bibitem{HoodbhoyJaffeManohar1989}
P.~Hoodbhoy, R.~L.~Jaffe and A.~Manohar,
Nucl. Phys. B \textbf{312}, 571 (1989)
doi:10.1016/0550-3213(89)90572-5.

\bibitem{Boer2016}
D.~Boer, S.~Cotogno, T.~van Daal, P.~J.~Mulders,
A.~Signori and Y.~J.~Zhou,
JHEP \textbf{10}, 013 (2016)
doi:10.1007/JHEP10(2016)013
[arXiv:1607.01654 [hep-ph]].

\bibitem{Ji2013}
X.~Ji,
Phys. Rev. Lett. \textbf{110}, 262002 (2013)
doi:10.1103/PhysRevLett.110.262002
[arXiv:1305.1539 [hep-ph]].

\bibitem{Ji2014}
X.~Ji,
Sci. China Phys. Mech. Astron. \textbf{57}, 1407 (2014)
doi:10.1007/s11433-014-5492-3
[arXiv:1404.6680 [hep-ph]].

\bibitem{LaMETReview}
X.~Ji, Y.~S.~Liu, Y.~Liu, J.~H.~Zhang and Y.~Zhao,
Rev. Mod. Phys. \textbf{93}, 035005 (2021)
doi:10.1103/RevModPhys.93.035005
[arXiv:2004.03543 [hep-ph]].

\bibitem{Izubuchi2018}
T.~Izubuchi, X.~Ji, L.~Jin, I.~W.~Stewart and Y.~Zhao,
Phys. Rev. D \textbf{98}, 056004 (2018)
doi:10.1103/PhysRevD.98.056004
[arXiv:1801.03917 [hep-ph]].

\bibitem{JiZhangZhao2017}
X.~Ji, J.~H.~Zhang and Y.~Zhao,
Nucl. Phys. B \textbf{924}, 366 (2017)
doi:10.1016/j.nuclphysb.2017.09.001
[arXiv:1706.07416 [hep-ph]].

\bibitem{Deng:2023csv}
Z.~F.~Deng, C.~Han, W.~Wang, J.~Zeng and J.~L.~Zhang,
JHEP \textbf{07}, 191 (2023)
doi:10.1007/JHEP07(2023)191
[arXiv:2304.09004 [hep-ph]].

\bibitem{Bai:2025tzt}
H.~Bai \textit{et al.} [LPC],
Phys. Rev. D \textbf{112}, 114515 (2025)
doi:10.1103/rqmb-x9x8
[arXiv:2508.08971 [hep-lat]].

\bibitem{MaQiu2018Factorization}
Y.~Q.~Ma and J.~W.~Qiu,
Phys. Rev. D \textbf{98}, 074021 (2018)
doi:10.1103/PhysRevD.98.074021
[arXiv:1404.6860 [hep-ph]].

\bibitem{MaQiu2018Lattice}
Y.~Q.~Ma and J.~W.~Qiu,
Phys. Rev. Lett. \textbf{120}, 022003 (2018)
doi:10.1103/PhysRevLett.120.022003
[arXiv:1709.03018 [hep-ph]].

\bibitem{Radyushkin2017}
A.~V.~Radyushkin,
Phys. Rev. D \textbf{96}, 034025 (2017)
doi:10.1103/PhysRevD.96.034025
[arXiv:1705.01488 [hep-ph]].

\bibitem{Orginos2017}
K.~Orginos, A.~Radyushkin, J.~Karpie and S.~Zafeiropoulos,
Phys. Rev. D \textbf{96}, 094503 (2017)
doi:10.1103/PhysRevD.96.094503
[arXiv:1706.05373 [hep-ph]].

\bibitem{Radyushkin2018ShortDistance}
A.~V.~Radyushkin,
Phys. Lett. B \textbf{781}, 433 (2018)
doi:10.1016/j.physletb.2018.04.023
[arXiv:1710.08813 [hep-ph]].

\bibitem{Radyushkin2018Evolution}
A.~V.~Radyushkin,
Phys. Rev. D \textbf{98}, 014019 (2018)
doi:10.1103/PhysRevD.98.014019
[arXiv:1801.02427 [hep-ph]].

\bibitem{ZhangChenMonahan2018}
J.~H.~Zhang, J.~W.~Chen and C.~Monahan,
Phys. Rev. D \textbf{97}, 074508 (2018)
doi:10.1103/PhysRevD.97.074508
[arXiv:1801.03023 [hep-ph]].

\bibitem{Wang2017}
W.~Wang, S.~Zhao and R.~Zhu,
Eur. Phys. J. C \textbf{78}, 147 (2018)
doi:10.1140/epjc/s10052-018-5617-3
[arXiv:1708.02458 [hep-ph]].

\bibitem{WangZhao2018}
W.~Wang and S.~Zhao,
JHEP \textbf{05}, 142 (2018)
doi:10.1007/JHEP05(2018)142
[arXiv:1712.09247 [hep-ph]].

\bibitem{Zhang2018}
J.~H.~Zhang, X.~Ji, A.~Sch\"afer, W.~Wang and S.~Zhao,
Phys. Rev. Lett. \textbf{122}, 142001 (2019)
doi:10.1103/PhysRevLett.122.142001
[arXiv:1808.10824 [hep-ph]].

\bibitem{Wang2019}
W.~Wang, J.~H.~Zhang, S.~Zhao and R.~L.~Zhu,
Phys. Rev. D \textbf{100}, 074509 (2019)
doi:10.1103/PhysRevD.100.074509
[arXiv:1904.00978 [hep-ph]].

\bibitem{LiMaQiu2019}
Z.~Y.~Li, Y.~Q.~Ma and J.~W.~Qiu,
Phys. Rev. Lett. \textbf{122}, 062002 (2019)
doi:10.1103/PhysRevLett.122.062002
[arXiv:1809.01836 [hep-ph]].

\bibitem{ChenJiZhang2017}
J.~W.~Chen, X.~Ji and J.~H.~Zhang,
Nucl. Phys. B \textbf{915}, 1 (2017)
doi:10.1016/j.nuclphysb.2016.12.004
[arXiv:1609.08102 [hep-ph]].

\bibitem{StewartZhao2018}
I.~W.~Stewart and Y.~Zhao,
Phys. Rev. D \textbf{97}, 054512 (2018)
doi:10.1103/PhysRevD.97.054512
[arXiv:1709.04933 [hep-ph]].

\bibitem{Balitsky2020}
I.~Balitsky, W.~Morris and A.~V.~Radyushkin,
Phys. Lett. B \textbf{808}, 135621 (2020)
doi:10.1016/j.physletb.2020.135621
[arXiv:1910.13963 [hep-ph]].

\bibitem{Balitsky2022Unpolar}
I.~Balitsky, W.~Morris and A.~V.~Radyushkin,
Phys. Rev. D \textbf{105}, 014008 (2022)
doi:10.1103/PhysRevD.105.014008
[arXiv:2111.06797 [hep-ph]].

\bibitem{Balitsky2022Polar}
I.~Balitsky, W.~Morris and A.~V.~Radyushkin,
JHEP \textbf{02}, 193 (2022)
doi:10.1007/JHEP02(2022)193
[arXiv:2112.02011 [hep-ph]].

\bibitem{Yao:2022vtp}
F.~Yao, Y.~Ji and J.~H.~Zhang,
JHEP \textbf{11}, 021 (2023)
doi:10.1007/JHEP11(2023)021
[arXiv:2212.14415 [hep-ph]].
\bibitem{Ma:2022gty}
J.~P.~Ma, Z.~Y.~Pang, C.~P.~Zhang and G.~P.~Zhang,
``QCD factorization of quasi generalized gluon distributions,''
JHEP \textbf{04}, 001 (2023)
doi:10.1007/JHEP04(2023)001
[arXiv:2212.08238 [hep-ph]].

\bibitem{Chen:2024jkb}
Y.~X.~Chen and J.~W.~Chen,
Phys. Rev. D \textbf{111}, no.9, 094512 (2025)
doi:10.1103/PhysRevD.111.094512
[arXiv:2412.20461 [hep-lat]].

\bibitem{Ji:2025cbb}
Y.~Ji, Z.~Pang, F.~Yao and J.~H.~Zhang,
Phys. Rev. D \textbf{113}, 014029 (2026)
doi:10.1103/scjd-q4b6
[arXiv:2506.00639 [hep-ph]].

\bibitem{MonahanNeumann2026}
C.~Monahan and T.~Neumann,
[arXiv:2609.40205 [hep-lat]].

\bibitem{Fan2018}
Z.~Y.~Fan, Y.~B.~Yang, A.~Anthony, H.~W.~Lin and K.~F.~Liu,
Phys. Rev. Lett. \textbf{121}, 242001 (2018)
doi:10.1103/PhysRevLett.121.242001
[arXiv:1808.02077 [hep-lat]].

\bibitem{FanZhangLin2021}
Z.~Y.~Fan, R.~Zhang and H.~W.~Lin,
Int. J. Mod. Phys. A \textbf{36}, 2150080 (2021)
doi:10.1142/S0217751X21500809
[arXiv:2007.16113 [hep-lat]].

\bibitem{Khan2021}
T.~Khan, R.~S.~Sufian, J.~Karpie, C.~J.~Monahan, C.~Egerer,
B.~Jo\'o, W.~Morris, K.~Orginos, A.~Radyushkin, D.~G.~Richards,
E.~Romero and S.~Zafeiropoulos,
Phys. Rev. D \textbf{104}, 094516 (2021)
doi:10.1103/PhysRevD.104.094516
[arXiv:2107.08960 [hep-lat]].

\bibitem{Fan2022}
Z.~Y.~Fan, W.~Good and H.~W.~Lin,
Phys. Rev. D \textbf{108}, 014508 (2023)
doi:10.1103/PhysRevD.108.014508
[arXiv:2210.09985 [hep-lat]].

\bibitem{ChenChen:2025amm}
C.~Chen \textit{et al.},
[arXiv:2510.26425 [hep-lat]].

\bibitem{Yang2018}
Y.~B.~Yang, M.~Gong, J.~Liang, H.~W.~Lin, K.~F.~Liu,
D.~Pefkou and P.~Shanahan,
Phys. Rev. D \textbf{98}, 074506 (2018)
doi:10.1103/PhysRevD.98.074506
[arXiv:1805.00531 [hep-lat]].

\bibitem{HadStruc:2022yaw}
C.~Egerer \textit{et al.} [HadStruc],
Phys. Rev. D \textbf{106}, 094511 (2022)
doi:10.1103/PhysRevD.106.094511
[arXiv:2207.08733 [hep-lat]].

\bibitem{Pang:2024sdl}
Z.~Pang, F.~Yao and J.~H.~Zhang,
JHEP \textbf{07}, 222 (2024)
doi:10.1007/JHEP07(2024)222
[arXiv:2404.00693 [hep-ph]].

\bibitem{CLQCD:2025dod}
D.~J.~Zhao \textit{et al.} [CLQCD],
[arXiv:2512.24315 [hep-lat]].

\bibitem{Detmold:2016gpy}
W.~Detmold and P.~E.~Shanahan,
Phys. Rev. D \textbf{94}, 014507 (2016)
[erratum: Phys. Rev. D \textbf{95}, 079902 (2017)]
doi:10.1103/PhysRevD.94.014507
[arXiv:1606.04505 [hep-lat]].

\bibitem{JiHybrid2021}
X.~Ji, Y.~Liu, A.~Sch\"afer, W.~Wang, Y.~B.~Yang,
J.~H.~Zhang and Y.~Zhao,
Nucl. Phys. B \textbf{964}, 115311 (2021)
doi:10.1016/j.nuclphysb.2021.115311
[arXiv:2008.03886 [hep-ph]].

\bibitem{ZhongToAppear}
S.~Zhong \textit{et al.},
to appear.

\bibitem{Su:2022fiu}
Y.~Su, J.~Holligan, X.~Ji, F.~Yao, J.~H.~Zhang and R.~Zhang,
Nucl. Phys. B \textbf{991}, 116201 (2023)
doi:10.1016/j.nuclphysb.2023.116201
[arXiv:2209.01236 [hep-ph]].

\bibitem{Altarelli:1977zs}
G.~Altarelli and G.~Parisi,
Nucl. Phys. B \textbf{126}, 298-318 (1977)
doi:10.1016/0550-3213(77)90384-4.

\bibitem{Hoodbhoy:1998vm}
P.~Hoodbhoy and X.~D.~Ji,
Phys. Rev. D \textbf{58}, 054006 (1998)
doi:10.1103/PhysRevD.58.054006
[arXiv:hep-ph/9801369 [hep-ph]].

\bibitem{Ji:2026gluonGPD}
Y.~Ji, J.~Sch\"onleber, R.~S.~Sufian and S.~Syritsyn,
[arXiv:2612.22533 [hep-ph]].

\end{thebibliography}
\end{document}